\documentclass[letter,11pt]{amsart}

\usepackage{times}
\usepackage[pdftex]{graphicx}
\usepackage{amssymb,amsfonts,amsmath,amsthm}
\usepackage{float}
\usepackage{xcolor}
\usepackage{enumitem}

\newtheorem{theorem}{Theorem}
\newtheorem{proposition}{Proposition}
\newtheorem{lemma}{Lemma}
\newtheorem{ass}{Assumption}
\newtheorem{definition}{Definition}
\newtheorem{remark}{Remark}
\newtheorem{cor}{Corollary}

\newcommand\EE {\mathbb E}
\newcommand\FF {\mathbb F}
\newcommand\NN {\mathbb N}
\newcommand\RR {\mathbb R}
\newcommand\PP {\mathbb P}
\newcommand\QQ {\mathbb Q}

\newcommand\XX {\mathbb X}

\def\bone{\mathbf{1}}

\def\eps{\varepsilon}

\def\sgn{\operatorname{sign}}

\def\qed{\hskip6pt\vrule height6pt width5pt depth1pt}

\def\qed{\hskip 6pt\vrule height6pt width5pt depth1pt}

\newcommand{\ed}{\end{document}}
\newcommand{\be}{\begin{equation}}
\newcommand{\ee}{\end{equation}}
\newcommand{\bq}{\begin{eqnarray}}
\newcommand{\eq}{\end{eqnarray}}

\vspace{4in}

\DeclareMathOperator*{\argmax}{arg\,max}

\providecommand{\bR}{\mathbf{R}}
\providecommand{\bUp}{\overline{U}_p}
\providecommand{\Linf}{L^\infty(\mu)}
\providecommand{\Ltwo}{L^2(\mu)}
\providecommand{\cM}{\mathcal{M}}
\providecommand{\ev}{\mathrm{ev}}
\providecommand{\cT}{\mathcal{T}}

\begin{document}

\title[Optimal contract design without martingale representation]{Optimal contract design without martingale representation} 
\author{Ibrahim Ekren and Sergey Nadtochiy}
\address{Mathematics Department, University of Michigan, Ann Arbor, MI 48109.} 
\email{iekren@umich.edu}
\address{Department of Mathematical Sciences, Carnegie Mellon University, Pittsburgh, PA 15213.}
\email{snadtoch@andrew.cmu.edu}

\begin{abstract}
This paper describes a new methodology for reducing the dynamic optimal contracting problems of the second-best type to the associated single-entity control problems. Such a reduction allows one to study the resulting problems via the dynamic programming principle (DPP). The proposed approach is based on the general idea of extending the state and control spaces of the principal by including the continuation value of the agent. One of the advantages of the proposed method, as compared to other methodologies in the existing mathematical literature, is that it does not require analysis of any globally defined forward and/or backward stochastic differential equations. In particular, it does not rely on the martingale representation property of the state process, which makes it applicable in discrete-time models. 
We implement this approach in a general (finite-horizon) discrete-time dynamic contracting problem of the second-best type, thus, making the aforementioned idea mathematically precise and highlighting the mechanism that leads to the desired reduction. Then, we use the resulting DPP representation of the solutions to investigate their behavior in the families of discrete-time models that approximate a limiting diffusion model.
\end{abstract}

\maketitle

\section{Introduction}

In the second-best (a.k.a. moral hazard) version of optimal contract design, one is given a controlled stochastic state process $X$, referred to as the output process, and two participants -- the agent and the principal. The agent controls $X$, while the principal chooses a measurable payment rule $\xi=\xi(X)$ to maximize their payoff while anticipating the agent's best response:
\[
 \sup_{\xi}J_{\mathrm P}(\xi,a^\star(\xi)),
 \qquad
 a^\star(\xi)\in\argmax_a J_{\mathrm A}(\xi,a),
\]
where $J_{\mathrm P}$ and $J_{\mathrm A}$ denote the principal's and
agent's payoffs, respectively.
Note that $\xi$ may depend on the entire observed output history, but not directly on the unobserved control (action) $a=(a_t)$ of the agent.
The lack of a direct control by the principal over the agent's action leads to a bilevel structure of the principal's optimization problem and creates analytical and computational challenges \cite{GrossmanHart1983,DuettingRoughgardenTalgamCohen2021}.
Indeed, in a multi-period model, the agent's optimal response $a^*(\xi)$ to a given contract $\xi$ does not have an explicit representation through the contract itself, in general. 


\smallskip

Following the earlier papers \cite{HolmstromMilgrom1987,SchattlerSung1993}, an important method for addressing the above challenges was proposed by Sannikov in \cite{sannikov2008continuous}. The main idea of this method is to reduce the associated Stackelberg game to a control problem on an extended state space, which includes the continuation value of the agent as a component of the controlled state process. The contract is then given by the terminal value of the latter process, and the agent's optimal response can be expressed through the characteristics of this process. For illustration, consider the controlled (via $a$) process $dX_t=a_t\,dt+dB_t$, and assume that $J_A$ is given by the expectation of the discounted terminal contract payment $\xi$, with the discount rate $\kappa\ge0$, less the discounted total cost of effort $\int_0^T e^{-\kappa t}c(a_t)\,dt$. The methods of backward stochastic differential equations (BSDEs), then, yield $\xi=Y_T$, where $(Y,Z)$ is defined as a solution to the BSDE
\begin{align}
 dY_t=[\kappa Y_t-H(Z_t)]dt+Z_t\,dX_t,
 \qquad H(z):=\sup_{a\in A}\{az-c(a)\}.\label{eq.OC.intro.ex.BSDE}
\end{align}
In fact, $Y_t$ coincides with the agent's continuation value process at time $t$.
More importantly, the BSDE theory also shows that the agent's optimal action at time $t$ is given by a function of $Z_t$ (in more general models, it becomes a function of $(Z_t,Y_t,X_t)$):
\begin{align}
 (a^\star(\xi))_t=\widehat a(Z_t),\qquad\widehat a(z)\in\argmax_{a\in A}\{az-c(a)\}.\label{eq.OC.intro.ex.optCont.feeback}
\end{align}
In many cases, the above function $\widehat a$ is explicit or has a tractable representation.
Then, if one can show that the above BSDE solution $(Y,Z)$ is well defined for any admissible random variable $\xi$ (or for a dense subset of those), the optimization over $\xi$ in the principal's problem can be replaced by the optimization over $(Z,Y_0=y)$, and the BSDE for $Y$ becomes a regular (forward) stochastic differential equation (SDE), controlled by $Z$. Thus, the principal's problem turns into a standard stochastic control problem, with $\xi=Y^{y,Z_T}$ and $a^*_t(\xi)=\widehat a(Z_t)$, where the principal controls locally the extended state process. The benefit of such a reduction stems from the existence of standard machinery for solving the latter class of problems.
This is exactly the approach taken in \cite{cvitanic2018dynamic}, with a more general model for the state process $X$, whose drift and volatility are both controlled.

The downside of the above approach is that the BSDE theory (more generally, the 2BSDE theory) used therein requires the martingale representation property w.r.t. $X$ to hold for all (or almost all) admissible random variables $\xi$. This is needed in order to ensure that all (or almost all) contracts can be represented as the terminal values of the associated BSDEs, which then implies that there is no loss of optimality for the principal to restrict their optimization to only those contracts. The martingale representation property may fail in many models of interest: in particular, it does not hold in a typical discrete-time model for the state process (which is the reason why the methodology described above has only been used in the continuous-time setting).

\smallskip

The solution approach proposed herein does not rely on martingale representation. In particular, it allows one to analyze the discrete-time models, in which the martingale representation property rarely holds. The proposed approach is based on the general idea of using the continuation value of the agent as a part of the control of the principal, which has long been known in the Economics literature (see \cite{APS86}, \cite{APS90}, \cite{Gre87}, \cite{KP80}, \cite{TW88}). 
Besides the Sannikov's work (formalized and extended mathematically in the subsequent papers, such as \cite{cvitanic2018dynamic}), the results of \cite{SS}, \cite{RS} are the closest to the method developed herein. The latter articles consider a discrete time setting with the infinite time horizon and time-additive utilities, with exponential discounting for both the agent and the principal, and under additional structural assumptions/restrictions. In such a setting, the authors of \cite{SS}, \cite{RS} prove a verification result, which shows that a solution to the associated static (one-step) optimization problem on an extended state space, which includes the continuation value of the agent, solves the original optimal contract problem. The aforementioned static optimization problem is nothing else but a time-homogeneous version of the dynamic programming principle (DPP) stated in \eqref{eq.principal.DPP.1}--\eqref{eq.principal.DPP.2}. Herein, we establish a more revealing connection between a second-best optimal contracting problem and the associated optimal control problem without relying on time-homogeneity, in particular, opening the door to further adaptations.

\smallskip

To see how the proposed approach works, consider a discrete-time framework with $t\in \{0,\ldots,T\}$, with a state process $X$ constructed on its canonical space, and where the agent controls the distribution of $X$. Recall that any admissible contract $\xi$ coincides with $Y_T$, the continuation value of the agent evaluated at the terminal time $T$. Moreover, $Y_t=V_t(X_t)$, where $V_t(x)$ is the continuation value function of the agent at time $t$, given that $X_t=x$ (note that $(V_t(\cdot))$ is an $\mathbb{F}^X$-predictable random field). In addition, the standard DPP in discrete time implies that the optimal control value chosen by the agent at time $t$ is fully determined by their (random) continuation value function $V_{t+1}(\cdot)$ or, equivalently, by the random function $\gamma_t(\cdot):=V_{t+1}(\cdot)-V_t(X_t)$. On the other hand, any admissible contract $\xi$ can be expressed through the continuation value function as $\xi=Y_T=V_T(X_T)$, and, in turn, the continuation value function $(V_t(\cdot))$ is determined by the choice of the random field $(\gamma_t(\cdot))$. Thus, instead of optimizing over the contracts $\xi$, the principal can optimize over the (admissible) adapted random fields $(\gamma_t(\cdot))$, without any loss of optimality. The main benefit of such a change of the optimization variables is that the agent's optimal action at time $t$ obtains a convenient (sometimes explicit) representation through $\gamma_t$ -- similar to how $a^*_t$ is represented via a function of $Z_t$ in \eqref{eq.OC.intro.ex.optCont.feeback}. 

In the (rare cases of) discrete-time models in which the martingale representation w.r.t. $X$ holds, the conditional distribution of $X_{t+1}$ given $\mathcal{F}^X_t$ must be supported on at most two points (otherwise, the martingale representation fails). Then, the functions $V_t(\cdot)$ and $\gamma_t(\cdot)$, which are defined only at those two points, can be represented by linear functions:
\begin{align}
\gamma_t(x)=V_{t+1}(x)-V_t(X_t) = Z_t(x-X_t) + v_t,\label{eq.OC.Z.v}
\end{align}
with some (random) scalars $Z_t$ and $v_t$.
The above recovers the classical solution approach of \cite{sannikov2008continuous} and \cite{cvitanic2018dynamic}. However, the random field $(\gamma_t(\cdot))$ can be used as a replacement of $\xi$ in any model, even when the martingale representation property fails.


\smallskip

The benefits of the solution approach described herein go beyond its ability to cover models without the martingale representation property. More fundamentally, in order to reduce the principal's optimization to a standard stochastic control problem using the proposed approach, one does {\bf not} rely on the existence of a solution to a system of evolution equations stated globally in time, such as BSDEs or forward-backward SDEs (FBSDEs). Instead, the arguments that relate an optimal contracting problem and the associated single-agent control problem rely only on DPP, stated locally in time. This is clearly beneficial in the discrete-time models, where the martingale representation fails, but it also helps in many other modifications of the optimal contracting problem, such as the cases with incomplete observations.

\medskip

The main contribution of this paper is two-fold. First, we establish the equivalence between a general discrete-time optimal contracting problem of the second-best type (with a finite time horizon) and the associated single-agent control problem. Section \ref{se:disc.time.setup} describes the setup, and Section \ref{se:main.results} contains the statements and proofs of the main results: Theorem \ref{thm:main} states the desired equivalence, Proposition \ref{thm:DPP} states the DPP for the resulting single-agent control problem, and Proposition \ref{prop:attain} gives a sufficient condition under which an optimal contract can be constructed via DPP. 

\smallskip

Then, in Section \ref{se:cont.connect}, we investigate the behavior of solutions to optimal contract problems in discrete (tree-based) models that converge to a limiting diffusion-based model. Section \ref{subse:multidim.conv} describes the setting and shows the convergence of the principal's value functions in approximating discrete models to the sub- and super-solutions of the Hamilton--Jacobi--Bellman (HJB) equation corresponding to the optimal contracting problem in the limiting diffusion model. 
The aforementioned convergence is established under a certain set of assumptions. The most remarkable, and the most practically restrictive, assumption in the latter set can be interpreted as a ``minimality" property of the approximating tree. In particular, for any parent node, it requires the set of all children nodes to be small enough, so that any function on this set can be represented by a polynomial of degree two (in the ambient space $\RR^d$).
Section \ref{subse:onedim.example} shows that this condition is sharp by providing two explicit examples. These examples describe two different tree-based approximations of the same diffusion-based model for optimal contracting. The first example uses an approximation that satisfies the aforementioned minimality property, and the optimal contracts, along with the value functions, in this family of approximations are shown to converge to their continuous-time counterparts. The second example uses another tree structure, which violates the minimality property, and its optimal contracts and value functions are shown to converge to a different limit, corresponding to the first-best formulation of the continuous-time problem.

\section{Optimal contracting problem in discrete time}
\label{se:disc.time.setup}
\subsection{Modeling framework}

Consider a discrete-time process $X=(X_t)_{t=0}^T$ with values in a Polish space $\XX$, equipped with its Borel sigma-algebra $\mathcal{B}(\XX)$. We denote by $X=(X_t)_{t=0}^T$ the coordinate process on $\Omega:=\XX^T$, which is also equipped with its Borel sigma-algebra $\mathcal{F}$. We denote by $\mathbb{F}^{X}$ the natural filtration of $X$. We denote by $\mathcal{B}_b(\XX)$ the space of bounded Borel-measurable functions from $\XX$ to $\RR$. In what follows, we often identify $\mathcal{F}^X_t$-measurable random variables with functions of $(x_0,\ldots,x_t)$.

\smallskip

The agent controls the law of $X$ by choosing, at each time $t=0,\ldots,T-1$, a kernel 
\begin{align*}
\XX^{\,t+1}\ni (x_0,\ldots,x_t)\mapsto K_t(x_0,\ldots,x_t;\cdot)\in C_t(x_t), 
\end{align*}
where $C_t(x)\subset \mathcal{P}(\XX)$ is a given set of admissible control values for $(t,x)$ and $\mathcal{P}(\XX)$ stands for the space of probability measures on $(\XX,\mathcal{B}(\XX))$. We endow $\mathcal{P}(\XX)$ with a metric satisfying the following assumption.

\smallskip

\begin{ass}\label{ass:cont}
$\mathcal{P}(\XX)$ is complete, and, for any bounded Borel measurable $\gamma:\,\XX\rightarrow\RR$, the mapping 
\begin{align*}
&\mathcal{P}(\XX)\ni\QQ\mapsto \int_{\XX}\gamma(z)\,\QQ(dz)\in\RR
\end{align*}
is continuous.
\end{ass}

The above assumption is satisfied, e.g., if we choose the total variation distance as a metric on $\mathcal{P}(\XX)$.
Recall that a correspondence
$C_t:\XX\rightrightarrows\mathcal{P}(\XX)$ is weakly measurable if
$C_t^{\ell}(O):=\{x\in\XX:\,C_t(x)\cap O\neq\emptyset\}\in\mathcal{B}(\XX)$
for every open set $O\subset\mathcal{P}(\XX)$, where openness is understood
with respect to the metric topology on $\mathcal{P}(\XX)$.
Next, we make the assumption on $C$.

\smallskip

\begin{ass}\label{ass:comp}
For each $t$, the correspondence $x\mapsto C_t(x)$ is weakly measurable, with non-empty compact values. Moreover, there exists a separable subset of $\mathcal{P}(\XX)$ having each $C_t(x)$ as its subset.
\end{ass}

\smallskip

The above assumptions have important corollaries. In particular, they imply that, w.l.o.g., we can assume that the correspondence $x\mapsto C_t(x)$ takes non-empty compact values in the set of subsets of a complete separable metric space.
Another corollary of Assumptions \ref{ass:cont} and \ref{ass:comp} is the following.

\begin{lemma}\label{lem:dom}
Suppose Assumptions \ref{ass:cont} and \ref{ass:comp} hold. Then there exists
$\mu\in\mathcal{P}(\XX)$ such that $\QQ\ll\mu$ for every
$\QQ\in\bigcup_{t=0}^{T-1}\bigcup_{x\in\XX} C_t(x)$.
\end{lemma}
\begin{proof}
By Assumption \ref{ass:comp}, there is a separable subset
$\mathcal{S}\subset\mathcal{P}(\XX)$ with $C_t(x)\subset\mathcal{S}$ for all
$t$ and $x$; it suffices to show that every $\QQ\in\mathcal{S}$ is dominated by a
single probability measure. Let $\{\QQ_n\}_{n\in\NN}$ be a countable dense subset
of $\mathcal{S}$ and define $\mu:=\sum_{n\in\NN} 2^{-n}\,\QQ_n\in\mathcal{P}(\XX)$.
Fix $\QQ\in\mathcal{S}$ and a Borel set $A\subset\XX$ with $\mu(A)=0$; then
$\QQ_n(A)=0$ for all $n$. By density, there is a subsequence
$(\QQ_{n_k})_{k\in\NN}$ converging to $\QQ$ in the metric on $\mathcal{P}(\XX)$.
Applying Assumption \ref{ass:cont} with the bounded Borel function
$\gamma=\mathbf{1}_A$ yields
\begin{align*}
\QQ(A)=\int_{\XX}\mathbf{1}_A(z)\,\QQ(dz)
=\lim_{k\to\infty}\int_{\XX}\mathbf{1}_A(z)\,\QQ_{n_k}(dz)=0.
\end{align*}
As $A$ was arbitrary, $\QQ\ll\mu$.
\qed
\end{proof}

\smallskip

Next, we denote by $\mathrm{Gr}(C_t)$ the graph of the correspondence $x\mapsto C_t(x)$.
Consider any $t=0,\ldots,T-1$, any $\mathcal{F}'\subset\mathcal{F}$, and any bounded $\mathcal{F}'\otimes\mathcal{B}(\XX)$-measurable function $\gamma:\Omega\times\XX\rightarrow\RR$. 
Then, the mapping
\begin{align*}
&(\omega,x,\QQ)\mapsto \int_{\mathbb{X}} \gamma(\omega,z)\,\QQ(dz)
\end{align*}
is a Caratheodory function (measurable in $(\omega,x)$ and continuous in $\QQ$), and the Measurable Maximum Theorem yields the following lemma (cf. \cite[Theorem 18.19]{AB}). 

\begin{lemma}\label{le:le0}
Let Assumptions \ref{ass:cont} and \ref{ass:comp} hold. Consider arbitrary $t=0,\ldots,T-1$, $\mathcal{F}'\subset\mathcal{F}$, and bounded $\mathcal{F}'\otimes\mathcal{B}(\XX)$-measurable function $\gamma:\Omega\times\XX\rightarrow\RR$. Then, there exists a $\mathcal{F}'\otimes\mathcal{B}(\XX)-\mathcal{B}(\mathcal{P}(\XX))$ measurable function
\begin{align*}
(\omega,x)\mapsto K(\omega,x;\cdot)\in\mathcal{K}^{\gamma(\omega,\cdot),t,x},
\end{align*}
where we define, for any $x\in\XX$ and any $\mathcal{B}(\XX)$-measurable function $\hat{\gamma}$,
\begin{align*}
&\mathcal{K}^{\hat\gamma,t,x}:=\mathrm{argmax}_{\QQ\in C_t(x)}\int_{\mathbb{X}} \hat\gamma(z)\,\QQ(dz).
\end{align*}
Moreover, for every $x\in\XX$, the set $\mathcal{K}^{\hat\gamma,t,x}$ is compact and non-empty for any $\hat\gamma\in \mathcal{B}_b(\XX)$, and the mapping 
\[
(\omega,x)\longmapsto
\max_{\QQ\in C_t(x)}
\int_{\XX}\gamma(\omega,z)\,\QQ(dz)
\]is \(\mathcal F'\otimes\mathcal B(\XX)\)-measurable.
\end{lemma}

\smallskip

\begin{remark}\label{rem:about.ass}
In order to prove Theorem \ref{thm:main}, it suffices to replace Assumptions \ref{ass:cont} and \ref{ass:comp} by any other assumption that yields the statement of Lemma \ref{le:le0}.
\end{remark}

\subsection{Agent's control problem}

We assume that the initial value of $X_0$ is deterministic and known to everyone. The control of the agent is a process $K=(K_t)_{t=0}^{T-1}$, where $K_t$ is measurable w.r.t. $\mathcal{F}^X_t$ and with $K_t(x_0,\ldots,x_t;\cdot)\in C_t(x_t)$, for every $t$ and all $x_0,\ldots,x_t\in\XX$. Here and throughout the paper, we identify any $\mathcal{F}^X_t$-measurable random element with a function of $(X_0,\ldots,X_t)$. We denote the space of all such controls by $\mathcal{K}$.

\smallskip

Any control process $K$ yields the associated probability measure $\PP^K$ on the space $\XX^{T+1}$ of the paths of $X$:
\begin{align*}
\PP^K(dx_0,\ldots,dx_T):= K_{T-1}(x_0,\ldots,x_{T-1};dx_T)\cdots K_0(x_0;dx_1)\,\delta_{X_0}(dx_0).
\end{align*}

\smallskip

As a side remark, we mention that Lemma \ref{lem:dom} yields the following corollary.

\begin{cor}\label{cor:dom}
Suppose Assumptions \ref{ass:cont} and \ref{ass:comp} hold. Then there exists $\mu\in\mathcal{P}(\XX^{T+1})$ such that $\PP^K\ll\mu$ for every $K\in\mathcal{K}$.
\end{cor}

\medskip

The agent is offered a contract $\xi$, which is a random variable measurable w.r.t. $\FF^\XX_T$ and satisfying the integrability assumptions stated below.
The agent uses his control $K\in\mathcal{K}$ to maximize the expected utility of $(X_T,\xi)$:
\begin{align*}
& \sup_{K\in\mathcal{K}}\EE^{\PP^K} U_a(X,\xi),
\end{align*}
where $U_{a}$ is a given (measurable) utility function on $\XX^{T+1}$.

\smallskip

We denote by $R\in\RR$ the reservation value of the agent and assume that $U_a(x,\cdot)$ is invertible in the following sense.

\begin{ass}\label{ass:utility.invert}
There exists a convex set $\mathbf{R}\subset\RR$, with $\mathbf{R}\cap[R,\infty)\neq\emptyset$, and a Borel function $\tilde{U}_a:\,\XX^{T+1}\times\mathbf{R}\rightarrow\RR$, such that the following holds for all $x\in\XX^{T+1}$ and $y,z\in\RR$: $U_a(x,y)=z$ if and only if $z\in\mathbf{R}$ and $\tilde{U}_a(x,z)=y$. 
\end{ass}

\subsection{Principal's control problem}

\begin{definition}[Admissible contracts]\label{def:admissible-contract}
An $\mathcal{F}^{X}_T$-measurable random variable $\xi$ is an admissible contract if the following conditions are satisfied: 
\begin{itemize}
\item[(i)] The random variable $U_a(X,\xi)$ is absolutely bounded.
\item[(ii)] The agent's problem $\sup_{K\in\mathcal{K}}\EE^{\PP^K} U_a(X,\xi)$ admits a maximizer $K^*$ such that
\begin{align*}
& \EE^{\PP^{K^*}} U_a(X,\xi) \geq R,
\end{align*}
\end{itemize}
We denote by $\Xi$ the set of all admissible contracts. For any $\xi\in\Xi$, we denote by $\mathcal{K}(\xi)$ the set of all maximizers $K^*$ of the agent's problem.
\end{definition}

\smallskip

\begin{remark}
In Definition \ref{def:admissible-contract}, one may replace the assumption that $U_a(X_T,\xi)$ is absolutely bounded by the assumption that there exists $p>1$ such that
\begin{align*}
& \sup_{K\in\mathcal{K}}\EE^{\PP^K} |U_a(X_T,\xi)|^p < \infty.
\end{align*}
In such a case, the definition of $\mathcal{G}_t(x)$ in \eqref{eq.Gt.def} needs to be adjusted accordingly.
\end{remark}

\smallskip

The principal's problem is given by
\begin{align*}
&\sup_{\xi\in\Xi} \sup_{K\in\hat{\mathcal{K}}(\xi)} \EE^{\PP^K} U_p(X,\xi),
\end{align*}
where $U_{p}$ is a Borel measurable utility function and
\begin{align*}
& \hat{\mathcal{K}}(\xi):=\{K\in\mathcal{K}(\xi):\,U_p(X,\xi)\text{ is integrable under }\PP^K\}.
\end{align*}

\section{DPP-based solution}
\label{se:main.results}

Recall the notation
\begin{align*}
\mathcal{K}^{\gamma,t,x}=\mathrm{argmax}_{\QQ\in C_t(x)}\int_{\mathbb{X}} \gamma(z)\,\QQ(dz)
\end{align*}
and denote
\begin{align}
& \mathcal{G}_t(x,y):=\{\gamma\in \mathcal{B}_b(\XX):\,\max_{\QQ\in C_t(x)}\int_{\mathbb{X}} \gamma(z)\,\QQ(dz)=0,\,\,\,y+\gamma(z)\in\mathbf{R}\,\,\forall\,z\in\XX\}.
\label{eq.Gt.def}
\end{align}

\medskip

For any $y\in\mathbf{R}$ and any random field $(\gamma_t)_{t=0}^{T-1}$, adapted to $\FF^X$, we define $(Y^{y,\gamma}_t)$ recursively as follows:
\begin{align}
& Y^{y,\gamma}_0 = y,\quad Y^{y,\gamma}_{t+1} = Y^{y,\gamma}_{t} + \gamma_t(X_{t+1}),\quad t=0,\ldots,T-1.
\label{eq.Y.def}
\end{align}

\medskip

The following lemma shows that any admissible contract $\xi$ is in the form $Y^{y,\gamma}_T$, for some admissible $(y,\gamma)$, and represents the agent's optimal response $K^*$ as a function of $\gamma$.

\begin{lemma}\label{le:le1}
Let Assumptions \ref{ass:cont}, \ref{ass:comp} and \ref{ass:utility.invert} hold.
Then, for any $\xi\in\Xi$ and $K^*\in\hat{\mathcal{K}}(\xi)$, there exist $y\in\mathbf{R}\cap[R,\infty)$ and a bounded random field $(\gamma_t(\cdot))_{t=0}^{T-1}$, adapted to $\FF^X$, such that the following holds for all $t$: $\gamma_t(\omega)\in\mathcal{G}_t(X_t(\omega),Y^{y,\gamma}_t(\omega))$ for all $\omega$, and, $\PP^{K^*}$-a.s., $K^*_t\in\mathcal{K}^{\gamma_t,t,X_t}$ and $\xi=\tilde{U}_a(X,Y^{y,\gamma}_T)$.
\end{lemma}
\begin{proof}
Consider an arbitrary $\xi\in\Xi$ and an optimal control $K^*\in\hat{\mathcal{K}}(\xi)$ of the agent. First, we can define the continuation value process $(V^a_t)$ of the agent:
\begin{align*}
& V^a_t := \EE^{\PP^{K^*}} \left[U_a(X,\xi)\,\vert\,\mathcal{F}^X_t\right],\quad t=T,\ldots,0,
\end{align*}
where, for any $K\in\mathcal{K}$, we choose the following version of the conditional expectation (implying our choice of the regular conditional probability):
\begin{align}
& \EE^{\PP^K} \left[U_a(X,\xi)\,\vert\,\mathcal{F}^X_t\right]\label{eq.le1.pf.eq1} \\
&= \int U_a(X_0,\ldots,X_t,x_{t+1},\ldots,x_T,\xi(X_0,\ldots,X_t,x_{t+1},\ldots,x_T))\\
&\qquad\qquad
 K_{T-1}(X_0,\ldots,X_t,x_{t+1},\ldots,x_{T-1};dx_T)\cdots K_t(X_0,\ldots,X_t;dx_{t+1}).\nonumber
\end{align}

\smallskip

Using the above, we deduce the DPP for the agent.\footnote{In principle, it is well known that this non-Markovian version of DPP holds for the control problems analyzed herein. However, in the present case, the proof of the DPP appears simpler than the verification that our setting satisfies the assumptions of a general result.} Namely, we observe
\begin{align*}
& V^a_t = \EE^{\PP^{K^*}} \left[U_a(X,\xi)\,\vert\,\mathcal{F}^X_t\right]\\
&\leq \mathrm{esssup}_{K\in\mathcal{K}}\EE^{\PP^K} \left[\EE^{\PP^{K^*}} \left(U_a(X,\xi)\,\vert\,\mathcal{F}^X_{t+1}\right)\,\vert\,\mathcal{F}^X_t\right]
=\mathrm{esssup}_{K\in\mathcal{K}}\EE^{\PP^K} \left[V^a_{t+1}\,\vert\,\mathcal{F}^X_t\right],
\end{align*}
where the essential supremum is taken under $\PP^{K^*}$, and all conditional expectations are well defined because $U_a(X,\xi)$ is bounded.\footnote{In view of Corollary \ref{cor:dom}, we could consider this essential supremum under the measure $\mu$ appearing in the corollary. However, we design the proof so that it holds even if Assumptions \ref{ass:cont} and \ref{ass:comp} are replaced by any other assumption that yields the statement of Lemma \ref{le:le0} (see Remark \ref{rem:about.ass}).}
If there exists $K\in\mathcal{K}$ s.t. $\EE^{\PP^{K}} \left[V^a_{t+1}\,\vert\,\mathcal{F}^X_{t}\right]>V^a_t$ on an event $A\in\mathcal{F}^X_t$ with $\PP^{K^*}(A)>0$, then, we define 
\begin{align*}
&\bar K := (K^*_0,\ldots,K^*_{t-1},K_t\,\bone_A + K^*_t\,\bone_{A^c},K^*_{t+1},\ldots K^*_{T-1})
\end{align*}
and obtain
\begin{align*}
& \EE^{\PP^{\bar K}}[U_a(X,\xi)] = \EE^{\PP^{\bar K}}\left[\EE^{\PP^{\bar K}} \left(V^a_{t+1}\,\vert\,\mathcal{F}^X_t\right)\right]
= \EE^{\PP^{K^*}}\left[\EE^{\PP^{K}} \left(V^a_{t+1}\,\vert\,\mathcal{F}^X_t\right)\,\bone_A
+ \EE^{\PP^{K^*}} \left(V^a_{t+1}\,\vert\,\mathcal{F}^X_t\right)\,\bone_{A^c}\right]\\
&> \EE^{\PP^{K^*}}\left[V^a_t\,\bone_A
+ \EE^{\PP^{K^*}} \left(\EE^{\PP^{K^*}} \left[U_a(X,\xi)\,\vert\,\mathcal{F}^X_{t+1}\right]\,\vert\,\mathcal{F}^X_t\right)\,\bone_{A^c}\right] = \EE^{\PP^{K^*}}\left[V^a_t\right] = \EE^{\PP^{K^*}}\left[U_a(X,\xi)\right],
\end{align*}
which is a contradiction with the optimality of $K^*$. Thus, we obtain the (non-Markovian) DPP for the agent:
\begin{align}
& V^a_T(X_0,\ldots,X_T)=U_a(X,\xi),\quad V^a_t = \mathrm{esssup}_{K\in\mathcal{K}}\EE^{\PP^K} \left[V^a_{t+1}\,\vert\,\mathcal{F}^X_t\right],
\quad t=T-1,\ldots,0.\label{eq.le1.pf.DPP}
\end{align}

\smallskip

Next, viewing $V^a_t$ as a function of $(X_0,\ldots,X_t)$, we set
\begin{align*}
& \gamma_t(X_0,\ldots,X_t;z):= V^a_{t+1}(X_0,\ldots,X_t,z) - V^a_t(X_0,\ldots,X_t).
\end{align*}
Since $U_a(X,\xi)$ is bounded, so are $V^a_t$ and $\gamma_t$.
We claim that, $\PP^{K^*}$-a.s.,
\begin{align}
&\sup_{\QQ\in C_t(X_t)}\int_{\mathbb{X}} \gamma_t(z)\,\QQ(dz) = \int_{\mathbb{X}} \gamma_t(z)\,K^*_t(X_0,\ldots,X_t;dz) = 0.
\label{eq.le1.pf.eq2}
\end{align}
The second equality in \eqref{eq.le1.pf.eq2} follows easily from \eqref{eq.le1.pf.DPP}:
\begin{align*}
&\int_{\mathbb{X}} \gamma_t(z)\,K^*_t(X_0,\ldots,X_t;dz) = \int_{\mathbb{X}} (V^a_{t+1}(X_0,\ldots,X_t;z) - V^a_t(X_0,\ldots,X_t))\,K^*_t(X_0,\ldots,X_t;dz) \\
&= \EE^{\PP^{K^*}} \left[V^a_{t+1}\,\vert\,\mathcal{F}^X_t\right] - V^a_t(X_0,\ldots,X_t) = 0.
\end{align*}
To prove the first equality in \eqref{eq.le1.pf.eq2}, we first notice that the fact that $K^*_t$ takes values in $C_t(X_t)$) yields, $\PP^{K^*}$-a.s.,
\begin{align*}
&\sup_{\QQ\in C_t(X_t)}\int_{\mathbb{X}} \gamma_t(z)\,\QQ(dz) \geq \int_{\mathbb{X}} \gamma_t(z)\,K^*_t(X_0,\ldots,X_t;dz).
\end{align*}
Thus, we only need to establish the opposite inequality. To this end, we argue by contradiction and assume that
\begin{align*}
&\sup_{\QQ\in C_t(X_t)}\int_{\mathbb{X}} \gamma_t(z)\,\QQ(dz) < \int_{\mathbb{X}} \gamma_t(z)\,K^*_t(X_0,\ldots,X_t;dz),
\end{align*}
with strictly positive probability $\PP^{K^*}$.
Then, Lemma \ref{le:le0} yields the existence of a probability kernel $K_t(x_0,\ldots,x_t;dz)$ s.t.
\begin{align*}
&\PP^{K^*}\left(\int_{\mathbb{X}} \gamma_t(z)\,K_t(X_0,\ldots,X_t;dz) > \int_{\mathbb{X}} \gamma_t(z)\,K^*(X_0,\ldots,X_t;dz)
\right)>0.
\end{align*}
The above and the definition of $\gamma_t$ yield
\begin{align*}
&\PP^{K^*}\left(\EE^{\PP^{\check{K}}} \left[V^a_{t+1}\,\vert\,\mathcal{F}^X_t\right] > \EE^{\PP^{K^*}} \left[V^a_{t+1}\,\vert\,\mathcal{F}^X_t\right] \right)>0,
\end{align*}
where $\check K = (K^*_0,\ldots,K^*_{t-1},K_t,K^*_{t+1},\ldots K^*_{T-1})$, which in turn implies
\begin{align*}
&\mathrm{esssup}_{K\in\mathcal{K}}\EE^{\PP^K} \left[V^a_{t+1}\,\vert\,\mathcal{F}^X_t\right]
> \EE^{\PP^{K^*}} \left[V^a_{t+1}\,\vert\,\mathcal{F}^X_t\right] = V^a_t,
\end{align*}
with strictly positive probability $\PP^{K^*}$. The latter is a contradiction with  \eqref{eq.le1.pf.DPP}, implying that \eqref{eq.le1.pf.eq2} holds.

\smallskip

Next, we claim that, for all $\omega$,
\begin{align}
& V^a_t(\omega) + \gamma_t(\omega;z) \in \mathbf{R}\quad\forall\,z\in\XX.\label{eq.le1.pf.Gt.2nd.cond}
\end{align}
In view of the definition of $\gamma$, the above is equivalent to: for all $\omega$,
\begin{align*}
& V^a_{t+1}(X_0(\omega),\ldots,X_t(\omega),z) \in \mathbf{R}\quad\forall\,z\in\XX.
\end{align*}
To prove the statement in the above display, we first notice that Assumption \ref{ass:utility.invert} implies that the random variable $U_a(X,\xi)$ takes values in $\mathbf{R}$ for all $\omega$. Since the latter set is convex, the representation \eqref{eq.le1.pf.eq1} implies that $V^a_{t+1}$ takes values in $\mathbf{R}$ for all $\omega$, yielding \eqref{eq.le1.pf.Gt.2nd.cond}. In addition, we have shown by induction that
\begin{align}
&  V^a_{t}(\omega)\in \mathbf{R}\quad\forall\,t,\omega.\label{eq.le1.pf.Gt.2nd.cond.bonus}
\end{align}

\smallskip

To ensure that equation \eqref{eq.le1.pf.eq2} holds for all $\omega$, we invoke Lemma \ref{le:le0} again, to deduce that the left hand side of \eqref{eq.le1.pf.eq2} is $\mathcal{F}^X_t$ measurable. Then, on the $\PP^{K^*}$-negligible event that the left hand side of \eqref{eq.le1.pf.eq2} is not equal to zero, we redefine $\gamma_t$ to be equal to zero, which satisfies \eqref{eq.le1.pf.eq2}. Note that \eqref{eq.le1.pf.Gt.2nd.cond} still holds for the modified $\gamma$, due to \eqref{eq.le1.pf.Gt.2nd.cond.bonus}.

\smallskip

Finally, we notice that the definition of $\gamma$ implies that the process $Y^{y,\gamma}:=V^a$ satisfies the desired recursive relation \eqref{eq.Y.def}, with $y:=V^a_0\in\mathbf{R}\cap[R,\infty)$ (the latter inclusion follows from Definition \ref{def:admissible-contract} and \eqref{eq.le1.pf.Gt.2nd.cond.bonus}). The equations \eqref{eq.le1.pf.eq2} and \eqref{eq.le1.pf.Gt.2nd.cond}, then, imply $\gamma_t\in\mathcal{G}_t(X_t,Y^{y,\gamma}_t)$.
In addition, $\PP^{K^*}$-a.s., we have $U_a(X,\xi) = V^a_T = Y^{y,\gamma}_T$. The latter and Assumption \ref{ass:utility.invert} imply the desired $\xi=\tilde{U}_a(X,Y^{y,\gamma}_T)$, $\PP^{K^*}$-a.s.
\qed
\end{proof}

\medskip

The next lemma shows the converse: for any admissible $(y,\gamma)$, the contract $\xi=Y^{y,\gamma}_T$ is admissible.

\begin{lemma}\label{le:le2}
Let Assumptions \ref{ass:cont}, \ref{ass:comp} and \ref{ass:utility.invert} hold.
Then, for any $y\in\mathbf{R}$ and any bounded random field $(\gamma_t)$, adapted to $\FF^X$ and satisfying $\gamma_t(\omega;\cdot)\in\mathcal{G}_t(X_t(\omega),Y^{y,\gamma}_t(\omega))$ for all $(t,\omega)$, there exists $K^*\in\mathcal{K}$ such that $K^*_t(\omega)\in\mathcal{K}^{\gamma_t(\omega;\cdot),t,X_t(\omega)}$ for all $(t,\omega)$.

Moreover, for any such $y$, $(\gamma_t)$ and $K^*$, we have: $K^*\in\mathcal{K}(\xi)$ with $\xi:=\tilde{U}_a(X,Y^{y,\gamma}_T)$. If, in addition, $y\geq R$ and $U_p(X,\tilde{U}_a(X,Y^{y,\gamma}_T))$ is $\PP^{K^*}$-integrable, then $\xi\in\Xi$ and $K^*\in\hat{\mathcal{K}}(\xi)$.
\end{lemma}
\begin{proof}
Recall that
\[
Y^{y,\gamma}_0=y,
\qquad
Y^{y,\gamma}_{t+1}
=
Y^{y,\gamma}_t+\gamma_t(X_{t+1}),
\qquad t=0,\ldots,T-1,
\]
and define
\[
\xi:=\widetilde U_a(X,Y^{y,\gamma}_T).
\]
Since
\[
\gamma_t(\omega;\cdot)
\in
\mathcal G_t\!\left(
X_t(\omega),Y^{y,\gamma}_t(\omega)
\right),
\]
we have
\[
Y^{y,\gamma}_t(\omega)
+\gamma_t(\omega;z)\in\mathbf R
\]
for every $(t,\omega,z)$. Hence, by induction, $Y^{y,\gamma}_t\in\mathbf R$ for every $t$.
Assumption \ref{ass:utility.invert}, therefore, gives
\begin{equation}\label{eq:le2-inverse}
U_a(X,\xi)=Y^{y,\gamma}_T.
\end{equation}

For every $t=0,\ldots,T-1$, we apply Lemma~\ref{le:le0} with
$\mathcal F'=\mathcal F_t^X$ and with the bounded
$\mathcal F_t^X\otimes\mathcal B(\XX)$-measurable function
\[
(\omega,z)\longmapsto\gamma_t(\omega;z).
\]
We obtain a measurable map
\[
(\omega,x)\longmapsto\widehat K_t(\omega,x;\cdot)
\]
such that
\[
\widehat K_t(\omega,x;\cdot)
\in
\mathcal K^{\gamma_t(\omega;\cdot),t,x}
\subseteq C_t(x)
\]
for every $(\omega,x)$. Define
\[
K_t^*(\omega;\cdot)
:=
\widehat K_t\bigl(\omega,X_t(\omega);\cdot\bigr).
\]
Then $K_t^*$ is $\mathcal F_t^X$-measurable and
\[
K_t^*(\omega;\cdot)
\in
\mathcal K^{\gamma_t(\omega;\cdot),t,X_t(\omega)}
\subseteq C_t(X_t(\omega))
\]
for every $\omega$. Thus $K^*:=(K_t^*)_{t=0}^{T-1}$ belongs to
$\mathcal K$ and the associated probability measure $\PP^{K^*}$ is
well-defined.

Next, we prove that any control satisfying the preceding maximizing
condition is optimal for the contract $\xi$. Let $K\in\mathcal K$ be
arbitrary. Since the conditional distribution of $X_{t+1}$ given
$\mathcal F_t^X$ under $\PP^K$ is $K_t$, we have, $\PP^K$-a.s.,
\begin{align}
&\EE^{\PP^K}\left[
Y^{y,\gamma}_{t+1}-Y^{y,\gamma}_t
\,\middle|\,\mathcal F_t^X \right] 
= \int_{\XX}\gamma_t(\omega;z)\,K_t(\omega;dz)
\leq \max_{\QQ\in C_t(X_t(\omega))} \int_{\XX}\gamma_t(\omega;z)\,\QQ(dz) =0.
\label{eq:le2-supermart}
\end{align}
Thus, $Y^{y,\gamma}$ is a $\PP^K$-supermartingale. In particular,
\[
\EE^{\PP^K}\!\left[Y^{y,\gamma}_T\right]
\leq
Y^{y,\gamma}_0=y.
\]

On the other hand, if $K^*$ satisfies
\[
K_t^*(\omega;\cdot)
\in
\mathcal K^{\gamma_t(\omega;\cdot),t,X_t(\omega)},
\]
then,
\begin{align*}
\int_{\XX}\gamma_t(\omega;z)\,K_t^*(\omega;dz)
&=
\max_{\QQ\in C_t(X_t(\omega))}
\int_{\XX}\gamma_t(\omega;z)\,\QQ(dz)=0.
\end{align*}
Consequently, $Y^{y,\gamma}$ is a $\PP^{K^*}$-martingale, and
\[
\EE^{\PP^{K^*}}\!\left[Y^{y,\gamma}_T\right]
=
Y^{y,\gamma}_0=y.
\]
Using \eqref{eq:le2-inverse}, we conclude that, for every
$K\in\mathcal K$,
\[
\EE^{\PP^K}[U_a(X,\xi)]
=
\EE^{\PP^K}[Y^{y,\gamma}_T]
\leq y
=
\EE^{\PP^{K^*}}[Y^{y,\gamma}_T]
=
\EE^{\PP^{K^*}}[U_a(X,\xi)].
\]
Therefore,
\[
K^*\in\mathcal K(\xi).
\]
The same argument applies to every $K^*\in\mathcal K$ satisfying the local 
maximizing condition.

Finally, because $T$ is finite and the random fields $\gamma_t$ are bounded, $Y^{y,\gamma}_T$ is bounded.
Hence, by \eqref{eq:le2-inverse}, $U_a(X,\xi)$ is bounded.
If $y\geq R$, then,
\[
\EE^{\PP^{K^*}}[U_a(X,\xi)]=y\geq R,
\]
so $\xi\in\Xi$. If, in addition,
\[
U_p\!\left(X,\widetilde U_a(X,Y^{y,\gamma}_T)\right)
\]
is $\PP^{K^*}$-integrable, then, by the definition of $\widehat{\mathcal K}(\xi)$,
\[
K^*\in\widehat{\mathcal K}(\xi).
\]
\qed
\end{proof}

\medskip

The following theorem is the main result of this section. To state it, we introduce
\begin{align*}
&\bUp(x,y):=U_p\big(x,\tilde{U}_a(x,y)\big),\quad (x,y)\in\XX^{T+1}\times\bR.
\end{align*}
In addition, we denote by $\mathbb{A}(y)$ the set of all pairs $(\gamma,K)$, where $\gamma$ is a bounded $\FF^{X}$-adapted random field such that $\gamma_s(\omega)\in\mathcal{G}_s(X_s(\omega),Y^{y,\gamma}_s(\omega))$ for all $\omega$ and $s=0,\ldots,T-1$, and where $K$ is an $\FF^{X}$-adapted process such that $K_s\in\mathcal{K}^{\gamma_s,s,X_s}$ holds $\PP^K$-a.s., for all $s=0,\ldots,T-1$, and $\bUp(X,Y^{y,\gamma}_T)$ is $\PP^K$-integrable.

\begin{theorem}\label{thm:main}
Let Assumptions \ref{ass:cont}, \ref{ass:comp}, \ref{ass:utility.invert} hold.
Then, the principal's optimization problem can be rewritten equivalently as a stochastic control problem, in the following sense:
\begin{align}
&\sup_{\xi\in\Xi} \sup_{K\in\hat{\mathcal{K}}(\xi)} \EE^{\PP^K} U_p(X,\xi)\label{eq.thm.main.PrincipalObj.old}\\
&= \sup_{y\in\mathbf{R}\cap[R,\infty)} \sup_{(\gamma,K)\in\mathbb{A}(y)} 
\EE^{\PP^K} \bUp\!\left(X,Y^{y,\gamma}_T\right).\label{eq.thm.main.opt}
\end{align}
Moreover, 
\begin{itemize}
\item for any optimizer $(y^*,\gamma^*,K^*)$ of the right hand side, $(\xi^*:=\tilde{U}_a(X,Y^{y^*,\gamma^*}_T),K^*)$ is an optimizer of the left hand side;
\item for any optimizer $(\xi^*,K^*)$ of the left hand side, there exist $y^*\in\mathbf{R}\cap[R,\infty)$ and $\gamma^*$, such that $(\gamma^*,K^*)\in \mathbb{A}(y^*)$, $(y^*,\gamma^*,K^*)$ is an optimizer of the right hand side, and $\xi^*=\tilde{U}_a(X,Y^{y^*,\gamma^*}_T)$.
\end{itemize}
\end{theorem}
\begin{proof}

Set
\[
A:=\sup_{\xi\in\Xi} \sup_{K\in\hat{\mathcal{K}}(\xi)} \EE^{\PP^K} U_p(X,\xi),\qquad
B:=\sup_{y\in\mathbf{R}\cap[R,\infty)} \sup_{(\gamma,K)\in\mathbb{A}(y)} 
\EE^{\PP^K} \bUp\!\left(X,Y^{y,\gamma}_T\right).
\]

Let us show \emph{$B\le A$.} Fix any $(y,\gamma,K)$ feasible for $B$. By Lemma~\ref{le:le2} (applied to $y$, $\gamma$, and $K$), the random variable $\xi:=\tilde{U}_a(X,Y^{y,\gamma}_T)$ belongs to $\Xi$, and $K\in\hat{\mathcal{K}}(\xi)$. Hence $(\xi,K)$ is feasible for $A$ and
\[
\EE^{\PP^K} \bUp\!\left(X,Y^{y,\gamma}_T\right) = \EE^{\PP^K}U_p(X,\xi)\le A.
\]
Taking the supremum over all feasible $(y,\gamma,K)$ gives $B\le A$.

\smallskip

Next, we show \emph{$A\le B$.} Fix any $\xi\in\Xi$ and $K^*\in\hat{\mathcal{K}}(\xi)$. By Lemma~\ref{le:le1} (applied to $\xi$ and $K^*$), there exist $y\in\mathbf{R}\cap[R,\infty)$ and a bounded $\FF^X$-adapted random field $\gamma=(\gamma_t)$ with $\gamma_t\in\mathcal{G}_t(X_t,Y_t^{y,\gamma})$, such that $K^*_t\in\mathcal{K}^{\gamma_t,t,X_t}$, $\PP^{K^*}$-a.s., and $\xi=\tilde{U}_a(X,Y^{y,\gamma}_T)$. Hence $(y,\gamma,K^*)$ is feasible for $B$ and
\[
\EE^{\PP^{K^*}}U_p(X,\xi)=\EE^{\PP^{K^*}}\bUp\!\left(X,Y^{y,\gamma}_T\right)\le B.
\]
Taking the supremum over all feasible $(\xi,K^*)$ gives $A\le B$. Hence $A=B$.

\smallskip

\emph{Optimizers.} If $(y^*,\gamma^*,K^*)$ attains $B$, then, by the ``$B\le A$" argument, $\xi^*:=\tilde{U}_a(X,Y^{y^*,\gamma^*}_T)\in\Xi$, $K^*\in\hat{\mathcal{K}}(\xi^*)$, and $\EE^{\PP^{K^*}}U_p(X,\xi^*)=B=A$, so $(\xi^*,K^*)$ attains $A$. Conversely, if $(\xi^*,K^*)$ attains $A$, then, by the ``$A\le B$" argument, there exist $(y,\gamma,K^*)$ that are feasible for $B$, with $K^*_t\in\mathcal{K}^{\gamma_t,t,X_t}$, $\xi^*=\tilde{U}_a(X,Y^{y,\gamma}_T)$ and $\EE^{\PP^{K^*}}\bUp\!\left(X,Y^{y,\gamma}_T\right)=A=B$, so it attains $B$.
\qed
\end{proof}

\medskip

To solve the new (equivalent) control problem of the principal, \eqref{eq.thm.main.opt}, one can use DPP.
Recall that, in a discrete-time setting with a finite time horizon, the DPP consists of a system of recursive equations that, in principle, can be solved explicitly or numerically.
In addition, such recursive equations can be used to investigate important qualitative properties of a given optimal contract problem: e.g., whether an optimal contract is attained, whether the principal's value function enjoys special properties, such as concavity in $y$, whether the solution is stable w.r.t. model perturbations, etc..

In order to state and prove the DPP equations for the principal's new control problem, we first drop the integrability constraint by imposing an upper bound on $\bUp$. 

\begin{ass}\label{ass:DPP}
$\bUp(x,y)$ is bounded from above by an affine function $\bar\ell$ of $y$, uniformly over all $x=(x_0,\ldots,x_T)$, and depends only on $(x_T,y)$.
\end{ass}

\begin{remark}
The above assumption effectively excludes path-dependent objectives, such as the ones with running costs. To address this, we note (i) that Assumption \ref{ass:DPP} is not needed for the main result, Theorem \ref{thm:main} (though, admittedly, it is needed if one aims to solve the new problem \eqref{eq.thm.main.opt} via DPP), and (ii) that the present DPP results, \eqref{eq.principal.DPP.0}--\eqref{eq.principal.DPP.2} and Proposition \ref{thm:DPP}, can be extended to cover the case of running costs. 
\end{remark}

Then, we introduce the (Markovian) value function $V^p$ of the principal.
For $t\in\{0,\ldots,T\}$, $x\in\XX$ and $y\in\bR$, we consider the problem that starts at time $t$ with $X_t=x$ and with the initial value $y$ of the process $Y$. This problem is defined exactly as the original one, with the time $t$ in place of the time $0$: the value $X_t=x$ is deterministic, $(X_s)_{s=t+1}^T$ is the canonical process on $\XX^{T-t}$, and $\FF^{X,t}=(\mathcal{F}^{X,t}_s)_{s=t}^T$ is the natural filtration of $(X_s)_{s=t}^T$. The agent's control is $K=(K_s)_{s=t}^{T-1}$, where $K_s$ is $\mathcal{F}^{X,t}_s$-measurable, with $K_s(x_t,\ldots,x_s;\cdot)\in C_s(x_s)$ for all $x_{t+1},\ldots,x_s\in\XX$ (and with $x_t=x$). Such $K$ yields the probability measure
\begin{align*}
\PP^K_{t,x}(dx_t,\ldots,dx_T):= K_{T-1}(x_t,\ldots,x_{T-1};dx_T)\cdots K_t(x_t;dx_{t+1})\,\delta_{x}(dx_t)
\end{align*}
on the space of the paths of $(X_s)_{s=t}^T$. For any random field $\gamma=(\gamma_s)_{s=t}^{T-1}$, adapted to $\FF^{X,t}$, we define
\begin{align*}
&Y^{y,\gamma,t}_t = y,\quad Y^{y,\gamma,t}_{s+1} = Y^{y,\gamma,t}_{s} + \gamma_s(X_{s+1}),\quad s=t,\ldots,T-1.
\end{align*}
Here and below, an adapted random field $\gamma_s$ is understood as an $\mathcal{F}^{X,t}_s\otimes\mathcal{B}(\XX)$-measurable function $(\omega,z)\mapsto\gamma_s(\omega,z)\in\RR$; we write $\gamma_s(\omega)$ for the function $\gamma_s(\omega,\cdot)$, and $\gamma_s(X_{s+1})$ stands for $\gamma_s(\omega,X_{s+1}(\omega))$.
We denote by $\mathbb{A}(t,x,y)$ the set of all pairs $(\gamma,K)$, where $\gamma$ is a bounded $\FF^{X,t}$-adapted random field such that $\gamma_s(\omega)\in\mathcal{G}_s(X_s(\omega),Y^{y,\gamma,t}_s(\omega))$ for all $\omega$ and $s=t,\ldots,T-1$ (in particular, $Y^{y,\gamma,t}$ is $\bR$-valued), and where $K$ is a control as above such that $K_s\in\mathcal{K}^{\gamma_s,s,X_s}$ holds $\PP^K_{t,x}$-a.s., for all $s=t,\ldots,T-1$. Then, we define
\begin{align*}
& V^p(t,x,y):=\sup_{(\gamma,K)\in\mathbb{A}(t,x,y)}\EE^{\PP^K_{t,x}}\,\bUp\big(X_T,Y^{y,\gamma,t}_T\big),\quad x\in\XX,\quad y\in\bR,\quad t=0,\ldots,T.
\end{align*}
By Assumption \ref{ass:DPP}, the above expectation is well defined, with values in $[-\infty,\infty)$. For $t=0$ and $x=X_0$, the above objects are the ones of the original problem: $\PP^K_{0,X_0}=\PP^K$, $Y^{y,\gamma,0}=Y^{y,\gamma}$, and
\begin{align*}
& \mathbb{A}(y)=\mathbb{A}(0,X_0,y)
\end{align*}
is the set of admissible controls in \eqref{eq.thm.main.opt} for a fixed $y\in\mathbf{R}$.
Thus, $V^p(0,X_0,y)$ is the value of the principal's problem with a fixed $y$.

\smallskip

We claim that $V^p$ satisfies the following recursive equations:
\begin{align}
& V^p(T,x,y)=\bUp(x,y),\label{eq.principal.DPP.0}\\
& V^p(t,x,y) = \sup_{\gamma\in\mathcal{G}_t(x,y)} \sup_{\QQ\in\mathcal{K}^{\gamma,t,x}}\int_{\mathbb{X}} V^p(t+1,z,y+\gamma(z))\,\QQ(dz)\label{eq.principal.DPP.1}\\
&= \sup_{\substack{\gamma:\,\langle\gamma,\QQ\rangle\leq0\,\,\forall\QQ\in C_t(x)\\
y+\gamma(\XX)\subset\mathbf{R}}} \sup_{\QQ\in C_t(x):\,\langle\gamma,\QQ\rangle=0}\int_{\mathbb{X}} V^p(t+1,z,y+\gamma(z))\,\QQ(dz),\label{eq.principal.DPP.2}
\end{align}
where the integrals in \eqref{eq.principal.DPP.1}--\eqref{eq.principal.DPP.2} are understood with respect to the completion of $\QQ$ (in \eqref{eq.principal.DPP.2}, $\gamma$ ranges over $\mathcal{B}_b(\XX)$ and $\langle\gamma,\QQ\rangle:=\int_\XX\gamma\,d\QQ$). This claim is proven in the next proposition, along with a verification result for an optimal control $(\gamma,K)$.

\medskip

\begin{proposition}\label{thm:DPP}
Let Assumptions \ref{ass:cont}, \ref{ass:comp}, \ref{ass:utility.invert} and \ref{ass:DPP} hold, and assume that $\EE^{\PP^K_{t,x}}\,\bUp(X_T,\zeta)>-\infty$ for all $t$, $x$ and $K$, and for every bounded $\bR$-valued random variable $\zeta$. Then, the following holds.
\begin{itemize}
\item[(i)] For every $t=0,\ldots,T$, the function $V^p(t,\cdot,\cdot):\XX\times\bR\rightarrow[-\infty,\infty)$ is bounded from above by $\bar\ell(y)$ and is upper semianalytic, hence universally measurable. The equations \eqref{eq.principal.DPP.0}--\eqref{eq.principal.DPP.2} hold for all $t=0,\ldots,T-1$, $x\in\XX$ and $y\in\mathbf{R}$.

\item[(ii)] Assume that the suprema in \eqref{eq.principal.DPP.1}--\eqref{eq.principal.DPP.2} are attained for all $t\in\{0,\ldots,T-1\}$ and $(x,y)\in\XX\times\bR$. Then, for every $y\in\bR$, there exist Borel measurable functions $g_t:\XX\times\bR\times\XX\rightarrow\RR$ and $\kappa_t:\XX\times\bR\rightarrow\mathcal{P}(\XX)$, $t=0,\ldots,T-1$, such that
\begin{align}
& g_t(x',y',\cdot)\in\mathcal{G}_t(x',y'),\quad \kappa_t(x',y')\in\mathcal{K}^{g_t(x',y',\cdot),t,x'},\quad\forall\,(x',y')\in\XX\times\bR,
\label{eq.g.kappa.adm}
\end{align}
and such that the control $(\gamma,K)$, defined recursively as
\begin{align}
& Y_0:=y,\quad \gamma_t:=g_t(X_t,Y_t,\cdot),\quad K_t:=\kappa_t(X_t,Y_t),\quad Y_{t+1}:=Y_t+\gamma_t(X_{t+1}),
\label{eq.Markov.control}
\end{align}
is an optimizer of the principal's problem \eqref{eq.thm.main.opt}, for the given $y$, provided $\gamma$ is bounded. The same holds for any Borel measurable $g_t$ and $\kappa_t$ that satisfy \eqref{eq.g.kappa.adm} and are such that, for all $t$ and $(x',y')$, the pair $(g_t(x',y',\cdot),\kappa_t(x',y'))$ attains the supremum in \eqref{eq.principal.DPP.1} at $(t,x',y')$.
\end{itemize}
\end{proposition}

The proof of Proposition \ref{thm:DPP} is given in Appendix A.

\smallskip

After computing (or approximating numerically) $V^p(0,X_0,y)$, one solves $\sup_{y\in\mathbf{R}\cap[R,\infty)}V^p(0,X_0,y)$ to find a maximizer $y^*$. Then, provided the conditions of Proposition \ref{thm:DPP}.(ii) are satisfied, \eqref{eq.Markov.control} with $y^*$ in place of $y$ yields an optimal contract $\xi^*:=Y_T$.

\medskip

If all measures in $C_t(x)$ (i.e., all admissible control values of the agent at state $x$ at time $t$) are supported on a finite set, then, the optimization in \eqref{eq.principal.DPP.1}--\eqref{eq.principal.DPP.2} is performed over a finite-dimensional space. In such a case, under natural additional assumptions the suprema in \eqref{eq.principal.DPP.1}--\eqref{eq.principal.DPP.2} are attained, and an optimal contract can be constructed via Proposition \ref{thm:DPP}.(ii).

\begin{proposition}\label{prop:attain}
Let Assumptions \ref{ass:cont}, \ref{ass:comp}, \ref{ass:utility.invert} and \ref{ass:DPP} hold. Denote $\underline{r}:=\inf\bR$ and $\overline{r}:=\sup\bR$, and assume that:
\begin{itemize}
\item[(a)] for all $t\in\{0,\ldots,T-1\}$ and $x\in\XX$, there exists a finite set $S_t(x)\subset\XX$ such that every $\QQ\in C_t(x)$ satisfies $\QQ(S_t(x))=1$ and $\QQ(\{z\})>0$ for all $z\in S_t(x)$ (i.e., all the measures in $C_t(x)$ have the same finite support);
\item[(b)] $\underline{r}\in\bR$ or $\underline{r}=-\infty$;
\item[(c)] for every $x\in\XX$, the function $\bUp(x,\cdot)$ is upper semicontinuous on $\bR$, and, if $\overline{r}\notin\bR$ (in particular, if $\bR$ is unbounded from above), we have $\bUp(x,y)-\bar\ell(y)\rightarrow-\infty$ as $y\uparrow\overline{r}$.
\end{itemize}
Then, the suprema in \eqref{eq.principal.DPP.1}--\eqref{eq.principal.DPP.2} are attained for all $t\in\{0,\ldots,T-1\}$ and $(x,y)\in\XX\times\bR$.
\end{proposition}

The proof of Proposition \ref{prop:attain} is given in Appendix A.

\smallskip

\begin{remark}\label{rem:attain}
(1) The condition (a) of Proposition \ref{prop:attain} cannot be dropped, as illustrated by the classical non-existence example of \cite{Mir}.

(2) If $\bR$ is closed and bounded from below, then the supremum in \eqref{eq.principal.DPP.1} is attained for all $t$ and $(x,y)$, and $V^p(t,x,\cdot)$ is upper semicontinuous on $\bR$, without the second part of the condition (c) and with the condition (a) replaced by the weaker requirement that, for all $t$ and $x$, the union of the supports of all measures in $C_t(x)$ is a finite set (these supports do not have to coincide).

(3) Under the assumptions of Proposition \ref{prop:attain}, the supremum of $V^p(0,X_0,y)$ over $y\in\bR\cap[R,\infty)$ is attained as well, provided $\overline{r}<\infty$ or $\bar\ell$ is nonincreasing. 
\end{remark}

\section{Connection to continuous-time models}
\label{se:cont.connect}

In this section, we investigate the convergence of solutions to optimal contracting problems in discrete-time models to the corresponding solutions in limiting diffusion-based models. The motivation for our analysis is two-fold. First, we aim to connect the solution methodology described in Section \ref{se:main.results} to the well-established results available diffusion-based models. Our second motivation is to study the stability of the optimal contracting problem in a diffusion setting w.r.t. model perturbations.

Similar questions have been analyzed in the Economic literature, under strong structural assumptions, and in the settings that reduce the dynamic problem to a static one (which, in particular, occurs in time-homogeneous infinite-horizon models). The list of relevant works includes \cite{Mul00}, \cite{HS02}, \cite{FL09}, \cite{BMPR07}, \cite{SaSk10}, \cite{SaSt15}. Consistent with the findings of the latter articles, we show that, in some cases, the principal's value functions in the approximating discrete-time models converge to the solution of the HJB equation of the analogous diffusion-based contracting problem. In other cases, however, the value functions of second-best contracting problems in discrete time converge to the value function of a diffusion-based contracting problem in which the principal has stronger control over the agent's actions than is allowed by the second-best type: e.g., a first-best problem. In other words, certain discrete-time approximations of a limiting diffusion model may generate ``lasting" informational advantage to the principal, which does not vanish in the limit.

In comparison with the existing literature cited above, the main contribution of the present section is in identifying the precise conditions that are needed for the aforementioned convergence of value functions -- to the value of the analogous diffusion-based problem -- to hold in general. Aside from technical conditions, we introduce the assumption of \emph{minimality} of the approximating discrete-time model, stated in Assumption \ref{ass:multidim.diffusion.conv}.(v), and show in Section \ref{subse:onedim.example} that this assumption is sharp.

\subsection{Multidimensional diffusion with controlled drift and volatility}
\label{subse:multidim.conv}

In the continuous-time model, the state process $X$, with values in $\RR^d$, is given by
\begin{equation}\label{eq.cont.time.X.dyn.multidim}
    dX_t = \mu(\nu_t,X_t)\,dt + \sigma(\nu_t,X_t)\,dB_t,
\end{equation}
where $B$ is a standard Brownian motion in $\RR^q$ and $\mu:\,\mathbf{U}\times\RR^d\rightarrow
\RR^d$, $\sigma:\,\mathbf{U}\times\RR^d\rightarrow
\RR^{d\times q}$ are continuous functions, for a given non-empty compact subset $\mathbf{U}$ of a complete metric space. We assume throughout that $|\mu|$, $|\sigma|$ and $\Sigma^{-1}:=[\sigma\sigma^\top]^{-1}$ are uniformly bounded.

\medskip

Next, we construct a discrete approximation of \eqref{eq.cont.time.X.dyn.multidim}. We begin by fixing arbitrary $\Delta t,\bar\sigma>0$ and an integer $\kappa>0$, and setting
\begin{equation}\label{eq.space-time-mesh}
    \Delta x:=\bar\sigma\sqrt{\Delta t},
    \qquad
    N:=\frac{T}{\Delta t}\in\NN,
    \qquad
    t_n:=n\Delta t,
    \qquad
    x^l_i:=X^l_0+i\Delta x.
\end{equation}

\smallskip

The proposed discrete approximation $\hat{X}$ of $X$ evolves on the grid 
\begin{align*}
\XX:=\{x^1_i\}_{i=-\infty}^{\infty}\times\cdots\times\{x^d_i\}_{i=-\infty}^{\infty}\subset\RR^d 
\end{align*}
as follows. 
For any $x=(x^1_{i_1},\ldots,x^d_{i_d})\in\XX$, we denote by $\mathbf{Z}(x)$ the set of all possible jumps from $x$. 
Assume that $x$ represent the value of $\hat{X}_{t_n}$.
Then, the value of $\hat{X}_{t_{n+1}}$ is sampled from $\mathbf{Z}(x)$ according to the transition probabilities $\{p_{z}(u,x)\}_{z\in\mathbf{Z}(x)}$, which satisfy:
\begin{align}
& p_{z}(u,x)\geq0\,\quad\forall\,z,
\quad \sum_{z\in\mathbf{Z}(x)} p_{z}(u,x)=1,\label{eq.ex.multidim.genCase.trans.prob.0}\\
&\sum_{z\in\mathbf{Z}(x)} p_{z}(u,x)\,(z-x)
= \mu(u,x)\Delta t,\label{eq.ex.multidim.genCase.trans.prob.2}\\
&\sum_{z\in\mathbf{Z}(x)} p_{z}(u,x)\,(z-x)(z-x)^\top
= \Sigma(u,x)\,\Delta t,\label{eq.ex.multidim.genCase.trans.prob.6}
\end{align}
where we suppress the dependence of the transition probabilities on $\Delta t$, to ease the notation.

\smallskip

\begin{ass}\label{ass:multidim.diffusion.conv}
There exist $\Delta t_0,\,\bar\sigma,\,\delta>0$, such that, for any $\Delta t\in(0,\Delta t_0)$, there exists a family 
\begin{align*}
&\{\mathbf{Z}(x),\{p_z(u,x)\}_{z\in\mathbf{Z}(x),\,u\in\mathbf{U}}\}_{x\in\XX}, 
\end{align*}
satisfying the following:
\begin{itemize}
\item[(i)] \eqref{eq.ex.multidim.genCase.trans.prob.0}--\eqref{eq.ex.multidim.genCase.trans.prob.6} hold,
\item[(ii)] the mapping $u\mapsto p_z(u,x)$ is Borel-measurable,
\item[(iii)] $\inf_{u,z,x}p_z(u,x)\geq\delta$ and $\sup_{x,z\in\mathbf{Z}(x)}|z-x|\leq \Delta t^{1/2}/\delta$,
\item[(iv)] $2x-\mathbf{Z}(x)=\mathbf{Z}(x)$,
\item[(v)] for any $x\in\XX$ and $\gamma:\,\mathbf{Z}(x)\rightarrow\RR$, there exist $Z\in\RR^d$ and $\Gamma\in\RR^{d\times d}$ such that
\begin{align*}
& \gamma(z)-\gamma(x) = Z^\top(z-x) + \frac{1}{2}(z-x)^\top \Gamma (z-x),\quad \forall z\in\mathbf{Z}(x). 
\end{align*}
\end{itemize}
\end{ass}

\smallskip

For general $(\mu,\Sigma)$ satisfying the assumptions stated at the beginning of this subsection, it is not hard to find $\{\mathbf{Z}(x),\{p_z(u,x)\}_{z\in\mathbf{Z}(x),\,u\in\mathbf{U}}\}_{x\in\XX}$ satisfying items (i)--(iv) of Assumption \ref{ass:multidim.diffusion.conv}.
In fact, item (i) is a minimal assumption on any model that approximates the controlled diffusion $X$, item (ii) is purely technical, and items (iii)--(iv) are easily achieved.
However, the combination of (i) and (v) imposes a structural restriction, which is not satisfied by many natural tree-based approximations of the controlled diffusion $X$ (e.g., for $d=1$, consider the model where each node of the tree has five children, symmetrically located around the parent).

For $d=1$, the classical trinomial tree model satisfies items (i)--(v), with explicitly chosen transition probabilities. However, for $d\geq 2$, we can only verify Assumption \ref{ass:multidim.diffusion.conv} if the range of $\mathrm{det}\Sigma(u,x)/\mathrm{det}\Sigma^{-1}(u',x)$, over all $u,u'\in\mathbf{U}$, is sufficiently small.

The intuition behind Assumption \ref{ass:multidim.diffusion.conv}.(v) is quite simple. Notice that the convergence of discrete-time models to a limiting diffusion model is determined by the convergence of the associated (controlled) generators of $X$ acting on quadratic functions only, which is reflected by Assumption \ref{ass:multidim.diffusion.conv}.(i). On the other hand, the principal's control problem \eqref{eq.thm.main.opt} involves functions $\gamma_t(\cdot)$, which may not be quadratic and whose limiting values, therefore, become unclear. Assumption \ref{ass:multidim.diffusion.conv}.(v) ensures that every $\gamma_t(\cdot)$ can be represented by a quadratic function.

Section \ref{subse:onedim.example} shows that Assumption \ref{ass:multidim.diffusion.conv}.(v) is sharp by constructing two different approximations of the same diffusion model -- one satisfying the latter assumption and one that does not -- and showing that the principal's value functions in the discrete-time second-best formulations of the optimal contracting problem converge to two different limits, corresponding, respectively, to the second- and first-best formulations in continuous time. The example of Section \ref{subse:onedim.example} also illustrates what exactly goes wrong when Assumption \ref{ass:multidim.diffusion.conv}.(v) fails: having access to a larger class of control functions $\gamma_t(\cdot)$, beyond the class of quadratic ones, the principal gains additional leverage for steering the agent in the direction that is beneficial for the principal, and this additional benefit persists even as $\Delta t$ vanishes.

\smallskip

\begin{remark}
An interesting topic for further investigation is to identify the diffusions-based models that do not admit any discrete-time approximation along which the solutions of optimal contract problems would converge. Such models can be viewed as inherently unstable for the optimal contract problems.
\end{remark}

\medskip

Next, we describe a general optimal contracting problem in the discrete-time models defined above, using the setting and the notation of Section \ref{se:disc.time.setup}. To this end, we let $\QQ^{u,x}$ be the probability measure given by
\begin{align*}
&\QQ^{u,x}(dz') := \sum_{z\in\mathbf{Z}(x)} p_z(u,x)\,\delta_z(dz')
\end{align*}
and set
\begin{equation*}
    C_{t}(x)=C(x):=\{\QQ^{u,x}:u\in\mathbf U\}.
\end{equation*}

\smallskip

Recall that the agent's problem is
\begin{equation*}
    \sup_{K\in\mathcal K}\EE^{\PP^K}[U_a(X_T,\xi)],
\end{equation*}
whereas the principal's problem is
\begin{equation*}
    \sup_{\xi\in\Xi}
    \sup_{K\in\mathcal K(\xi)}
    \EE^{\PP^K}[U_p(X_T,\xi)].
\end{equation*}

\smallskip

We assume that $U_a$ satisfies Assumption \ref{ass:utility.invert}, with $\mathbf{R}=\RR$, and that $U_p$ is a Borel function bounded from above.
It is easy to see that $C(x)$ is a compact subset of a finite-dimensional probability simplex, hence, Assumptions \ref{ass:cont} and \ref{ass:comp} are satisfied.
Moreover, as every $\mathbf{Z}(x)$ is a finite set, the process $X$, started from any point at any time, takes finitely many values under every control of the agent; hence, the last assumption of Proposition \ref{thm:DPP} is satisfied as well.

\smallskip

According to Theorem \ref{thm:main}, it suffices to solve the associated control problem \eqref{eq.thm.main.opt}.
Proposition \ref{thm:DPP} yields the corresponding DPP equation:
\begin{align}
    V_{\Delta t}^p(t_n,x,y)
    ={}&
    \sup_{\substack{\gamma:\,\mathbf{Z}(x)\rightarrow\RR:\\
    \sum_{z\in\mathbf{Z}(x)} p_z(v,x)\gamma(z)\leq0
    \ \text{for every }v\in\mathbf U}}
    \ 
    \sup_{\substack{u\in\mathbf U:\\
    \sum_{z\in\mathbf{Z}(x)} p_z(u,x)\gamma(z)=0}}
    \sum_{z\in\mathbf{Z}(x)}p_z(u,x)V_{\Delta t}^p (t_{n+1},z,y+\gamma(z)),
    \label{eq.dpp-gamma}
\end{align}
with the terminal condition
\begin{equation*}
    V_{\Delta t}^p(T,x,y)=\bUp(x,y)=U_p\big(x,\widetilde U_a(x,y)\big).
\end{equation*}

\smallskip

By item~(v) of Assumption~\ref{ass:multidim.diffusion.conv},
for every $x\in\XX$ and every $\gamma:\mathbf{Z}(x)\to\RR$,
there exist $Z\in\RR^d$ and $\Gamma\in\RR^{d\times d}$ such that
\begin{equation}\label{eq.gamma-c-Z-Gamma}
\gamma(z)=\gamma(x)+Z^\top(z-x)+\frac12(z-x)^\top\Gamma(z-x),
\qquad z\in\mathbf{Z}(x).
\end{equation}
Using \eqref{eq.ex.multidim.genCase.trans.prob.0}--\eqref{eq.ex.multidim.genCase.trans.prob.6}, we establish
\begin{equation}\label{eq.expected-gamma}
\sum_{z\in\mathbf{Z}(x)}p_z(u,x)\,\gamma(z)
 = \gamma(x)+\Delta t\,Z^\top\mu(u,x) + \frac12\Delta t\,\mathrm{Tr}[\Gamma\,\Sigma(u,x)].
\end{equation}
Define
\begin{equation}\label{eq.discrete-agent-Hamiltonian}
    H(x,Z,\Gamma)
    :=
    \sup_{u\in\mathbf U}
    \left\{
    Z^\top\mu(u,x)
    +
    \frac12\,\mathrm{Tr}[\Gamma\,\Sigma(u,x)]
    \right\}.
\end{equation}
Then the constraints on $u$ and $\gamma$ in \eqref{eq.dpp-gamma} can be equivalently written as
\begin{equation*}
    \gamma(x)=-\Delta t H(x,Z,\Gamma),\,    u\in\mathcal A(x,Z,\Gamma)
\end{equation*}
where \[
\mathcal A(x,Z,\Gamma)
:=
\operatorname*{argmax}_{v\in\mathbf U}
\left\{
Z^\top\mu(v,x) + \frac12\,\mathrm{Tr}[\Gamma\,\Sigma(v,x)]
\right\}.
\]
Thus, every admissible control $\gamma$ has the form
\begin{equation}\label{eq.normalized-gamma-Z-Gamma}
    {
    \gamma(z)
    =Z^\top(z-x) + \frac{1}{2}(z-x)^\top \Gamma (z-x) 
    - \Delta t H(x,Z,\Gamma).
    }
\end{equation}

\smallskip

Noticing that $\mathcal A(x,Z,\Gamma)$ is always nonempty because of continuity and compactness, we rewrite the DPP as
\begin{align}
    V_{\Delta t}^p(t_n,x,y)
    =
    \sup_{Z,\Gamma}
    \sup_{u\in\mathcal A(x,Z,\Gamma)}
    \sum_{z\in\mathbf{Z}(x)}p_z(u,x) V_{\Delta t}^p(t_{n+1},z,y+\gamma(z)),
    \label{eq.dpp-Z-Gamma}
\end{align}
where $\gamma$ is given by \eqref{eq.normalized-gamma-Z-Gamma}.

Given the DPP \eqref{eq.dpp-Z-Gamma}, we introduce the principal's
Hamiltonian $\bar{\mathcal H}$ as follows.
Let $\mathbb S^k$ denote the space of symmetric $k\times k$
matrices. For $M\in\mathbb S^{d+1}$ and $\pi\in\RR^{d+1}$, write
\[
M=\begin{pmatrix}M_{xx}&M_{xy}\\M_{xy}^{\top}&M_{yy}\end{pmatrix},
\qquad \pi=(\pi_x,\pi_y),
\]
where $M_{xy},\pi_x\in\RR^d$. Then, we define
\begin{align}
\bar{\mathcal H}(M,\pi,x)
:={}&\sup_{\substack{Z\in\RR^d\\\Gamma\in\mathbb S^d}}
\ \sup_{u\in\mathcal A(x,Z,\Gamma)}
\mathcal H(M,\pi,x;Z,u),
\label{eq.multidim.principal.hamiltonian}\\
\mathcal H(M,\pi,x;Z,u)
:={}&\mu(u,x)^{\top}\pi_x
+\frac12\mathrm{Tr}\big[M_{xx}\Sigma(u,x)\big]
+M_{xy}^{\top}\Sigma(u,x)Z
+\frac12M_{yy}Z^{\top}\Sigma(u,x)Z.
\label{eq.multidim.hamiltonian.Zu}
\end{align}

\smallskip

We expect that, as $\Delta t\downarrow0$, the value functions
$V_{\Delta t}^p$ converge to the solution of the HJB equation
\begin{equation}
\label{eq.ex.multidim.targetHJB}
\partial_t V+\bar{\mathcal H}(\nabla^2V,\nabla V,x)=0
\qquad\text{on}\quad\mathcal D_0:=[0,T)\times\RR^d\times\RR,
\end{equation}
with the terminal condition $V(T,x,y)=\bUp(x,y)$, where $\nabla$ and
$\nabla^2$ denote the gradient and the Hessian in $(x,y)$.
We also denote $\mathcal D:=[0,T]\times\RR^d\times\RR$.
Theorem~\ref{thm:multidim.convergence} makes this
convergence statement precise, and the rest of this subsection is devoted to its proof.

\subsubsection{Properties of the limiting PDE}
\label{subse:multidim.hamiltonian.continuity}

For $x,Z\in\RR^d$ and $\Gamma\in\mathbb S^d$, let
\[
\mathcal I(x,Z,\Gamma):=
\bigl\{(\mu(u,x),\Sigma(u,x)):u\in\mathcal A(x,Z,\Gamma)\bigr\}.
\]
These sets are nonempty and compact. We denote by $d_H$ the
Hausdorff distance induced by the norm
$|(\beta,A)|=|\beta|+\|A\|_F$ on $\RR^d\times\mathbb S^d$,
where $\|\cdot\|_F$ is the Frobenius norm.
The principal's objective in \eqref{eq.multidim.hamiltonian.Zu}
depends on $\Gamma$ only through the agent's best response.
We, therefore, consider the compact sets
\[
\mathcal J(x,Z):=
\overline{\bigcup_{\Gamma\in\mathbb S^d}\mathcal I(x,Z,\Gamma)}.
\]

\begin{ass}
\label{ass:multidim.lipschitz}
For every compact $K\subset\RR^d$, there exists $L_K<\infty$ such that
\begin{equation}\label{eq.multidim.lipschitz.projected}
d_H\bigl(\mathcal J(x,Z),\mathcal J(x',Z)\bigr)\le L_K|x-x'|,
\end{equation}
for all $x,x'\in K$ and $Z\in\RR^d$.
\end{ass}

A sufficient condition for Assumption \ref{ass:multidim.lipschitz} is given by the following stronger, but more explicit, property:
\begin{equation}\label{eq.multidim.lipschitz}
d_H\bigl(\mathcal I(x,Z,\Gamma),\mathcal I(x',Z,\Gamma)\bigr)
\le L_K|x-x'|.
\end{equation}
Since $\mathcal A(x,rZ,r\Gamma)=\mathcal A(x,Z,\Gamma)$ for $r>0$,
it suffices to check \eqref{eq.multidim.lipschitz.projected} for
$Z=0$ and $|Z|=1$.

\medskip

Next, we turn to the Hamiltonian $\bar{\mathcal H}$, defined in
\eqref{eq.multidim.principal.hamiltonian}. It takes values in
$\RR\cup\{+\infty\}$ and need not be continuous. We define its
upper and lower semicontinuous envelopes by
\begin{align}
\bar{\mathcal H}^{*}(M,\pi,x)
&:=\limsup_{(M',\pi',x')\to(M,\pi,x)}
       \bar{\mathcal H}(M',\pi',x'),
\label{eq.multidim.hamiltonian.usc}\\
\bar{\mathcal H}_{*}(M,\pi,x)
&:=\liminf_{(M',\pi',x')\to(M,\pi,x)}
       \bar{\mathcal H}(M',\pi',x'),
\label{eq.multidim.hamiltonian.lsc}
\end{align}
where $(M',\pi',x')$ ranges over
$\mathbb S^{d+1}\times\RR^{d+1}\times\RR^d$ and the limits are
understood in the extended-real sense. In particular,
\[
\bar{\mathcal H}_{*}\le\bar{\mathcal H}
\le\bar{\mathcal H}^{*}.
\]
Since the best-response set $\mathcal A(x,Z,\Gamma)$ depends on
$x$, identifying either envelope with $\bar{\mathcal H}$ requires
a separate regularity argument.

\begin{proposition}
\label{thm:multidim.comparison}
Let the standing coefficient assumptions and
Assumption~\ref{ass:multidim.lipschitz} hold. Then
$\bar{\mathcal H}_*=\bar{\mathcal H}$ everywhere and
$\bar{\mathcal H}^{*}=+\infty$ on $\{M_{yy}\ge0\}$.
On $\mathcal O_-:=\{(M,\pi,x):M_{yy}<0\}$, the Hamiltonian is
finite and locally Lipschitz, and
\begin{equation}\label{eq.multidim.hamiltonian.envelopes.equal}
\bar{\mathcal H}_*=\bar{\mathcal H}=\bar{\mathcal H}^{*}
\qquad\text{on}\quad\mathcal O_-.
\end{equation}
Moreover, let $g:\RR\to\RR$ be finite, concave and nonaffine, and let
$\mathfrak G_g$ be the class of functions $w:\mathcal D\to\RR$ such that, for some $C_w\ge0$,
\[
g(y)-C_w(1+|x|^2)\le w(t,x,y)\le g(y)+C_w
\qquad\text{on}\quad\mathcal D.
\]
Then the following hold.
\begin{enumerate}[label=\textup{(\roman*)}]
\item
Let $a,b:\mathcal D\to\RR$ be upper and lower semicontinuous,
respectively. Suppose that $a$ is a viscosity subsolution and $b$
a viscosity supersolution of
\eqref{eq.ex.multidim.targetHJB}, and that
\[
a(t,x,y)\le g(y)+C_a,\qquad
b(t,x,y)\ge g(y)-C_b(1+|x|^2)
\qquad\text{on}\quad\mathcal D
\]
for some $C_a,C_b\ge0$. Then
\begin{equation}\label{eq.multidim.comparison}
a(T,\cdot)\le b(T,\cdot)
\quad\Longrightarrow\quad a\le b\quad\text{on}\quad\mathcal D.
\end{equation}
 
\item
Suppose that $\bUp$ is continuous, that $\bUp(x,\cdot)$ is concave
for every $x$, and that $\bUp\in\mathfrak{G}_g$.
Then, \eqref{eq.ex.multidim.targetHJB} equipped with the terminal condition
$V(T,\cdot)=\bUp$ admits a unique continuous viscosity solution
$V\in\mathfrak G_g$.
\end{enumerate}
\end{proposition}

The proof of Proposition \ref{thm:multidim.comparison} is given in Appendix B.

\smallskip
 
Let $V$ denote the unique viscosity solution of
\eqref{eq.ex.multidim.targetHJB} given by
Proposition~\ref{thm:multidim.comparison}.\textup{(ii)}. In what follows, we consider the half-relaxed limits of $\{V^p_{\Delta t}\}$, as $\Delta t\downarrow0$, and denote them by $V_*$ and $V^*$.
Given the comparison result of Proposition~\ref{thm:multidim.comparison}.\textup{(i)}, it is then a standard exercise to show that $V\le V_*$, and this is done in Section \ref{subse:multidim.semilimits} (see Proposition \ref{prop:multidim.supersolution}).
Then, since $V_*\le V^*$, in order to prove that $V^p_{\Delta t}$ converges to
$V$ as $\Delta t\downarrow0$, it suffices to show that $V^*\le V$.
Unfortunately, in the present setting, one cannot obtain the latter inequality in the standard way: i.e., by proving directly that $V^*$ is a viscosity subsolution of \eqref{eq.ex.multidim.targetHJB} and applying the comparison result once
more. The reason is that the dynamic programming equation
\eqref{eq.dpp-Z-Gamma} is non-local in $y$: the increment $\gamma(z)$ of the
variable $y$ over a single time step need not be small even as $\Delta t$ vanishes. This challenge is further discussed and addressed in Section \ref{subse:multidim.upper.consistency}.
At this stage, we simply mention that, in order to obtain the desired $V^*\le V$, we need to use a family of smooth strictly concave supersolutions of the principal's HJB equation, whose existence is ensured by Proposition \ref{thm:multidim.smooth.construction} below. 
The existence of such smooth supersolutions is due to the convexity of
the Hamiltonian, and their construction is related to the regularization
arguments used to derive error bounds for approximation schemes of
Hamilton--Jacobi--Bellman equations in
\cite{Krylov00,BarlesJakobsen02,FTW}.

To state the desired result, we introduce, for $f:\RR\to\RR$ and $r>0$,
\[
\Delta^2_rf(y):=2f(y)-f(y+r)-f(y-r),\qquad y\in\RR,
\]
which is nonnegative if $f$ is concave.
 
\begin{ass}
\label{ass:multidim.growth}
The following conditions are satisfied:
\begin{enumerate}[label=\textup{(\alph*)}]
\item there exists a finite, concave and nonaffine function $g$, such that $\bUp\in\mathfrak{G}_g$ and 
\begin{equation}\label{eq.multidim.construction.g}
\kappa_g:=\sup_{y\in\RR,\ 0<r\le1}\Delta^2_rg(y)<\infty;
\end{equation}
\item
$\bUp$ is jointly continuous, $\bUp(x,\cdot)$ is concave for every
$x\in\RR^d$, and there exist $k_U\ge0$ and a nondecreasing function
$\omega:(0,1]\to[0,\infty)$, with $\omega(r)\to0$ as $r\downarrow0$,
such that, for all $x,x'\in\RR^d$, $y\in\RR$ and $r\in(0,1]$,
\begin{equation}\label{eq.multidim.construction.U}
|\bUp(x,y)-\bUp(x',y)|\le k_U|x-x'|,
\qquad
\Delta^2_r\bUp(x,\cdot)(y)\le\omega(r).
\end{equation}
\end{enumerate}
\end{ass}

\begin{proposition}
\label{thm:multidim.smooth.construction}
Let the standing coefficient assumptions and Assumptions~\ref{ass:multidim.lipschitz} and \ref{ass:multidim.growth} hold.
Then the assumptions of Proposition~\ref{thm:multidim.comparison}.\textup{(ii)} are satisfied and, hence,
\eqref{eq.ex.multidim.targetHJB} equipped with the terminal condition
$V(T,\cdot)=\bUp$ has a unique continuous viscosity solution
$V\in\mathfrak G_g$. Moreover, there exist a sequence
$\eta_n\downarrow0$, a constant $C_W\ge0$ and functions
$W_n\in C^\infty(\mathcal D)$ such that, for every $n$,
\begin{align}
\partial_{yy}W_n(t,x,y)&<0
&&\text{on }\mathcal D,
\label{eq.multidim.smooth.curvature}\\
\partial_tW_n+\bar{\mathcal H}(\nabla^2W_n,\nabla W_n,x)
&\le0
&&\text{on }\mathcal D_0,
\label{eq.multidim.smooth.pde}\\
W_n(T,x,y)&\ge\bUp(x,y)-\eta_n
&&\text{for all }(x,y)\in\RR^d\times\RR,
\label{eq.multidim.smooth.terminal}\\
g(y)-W_n(t,x,y)&\le C_W(1+|x|^2)
&&\text{on }\mathcal D_0,
\label{eq.multidim.smooth.growth}
\end{align}
and
\begin{equation}\label{eq.multidim.smooth.limit}
W_n\longrightarrow V
\qquad\text{locally uniformly on }\mathcal D.
\end{equation}
\end{proposition}
 
\begin{remark}\label{rem:multidim.smooth.construction}
(i) Condition \eqref{eq.multidim.construction.g} holds if $g$ is
Lipschitz, with $\kappa_g\le2\,\mathrm{Lip}(g)$, and if
$y\mapsto g(y)+\frac k2y^2$ is convex for some $k\ge0$, with
$\kappa_g\le k$. The second condition in
\eqref{eq.multidim.construction.U} holds with $\omega(r)=kr^2$ if
$y\mapsto\bUp(x,y)+\frac k2y^2$ is convex for every $x$, and with
$\omega=2\bar\omega$ if $|\bUp(x,y)-\bUp(x,y')|\le\bar\omega(|y-y'|)$
for a modulus of continuity $\bar\omega$.
 
(ii) For example, the following $\bUp$ satisfies Assumption~\ref{ass:multidim.growth}:
\begin{equation*}
\bUp(x,y)=b(x)+h\bigl(y-a(x)\bigr),
\end{equation*}
where $a,b:\RR^d\to\RR$ are bounded and Lipschitz, and $h:\RR\to\RR$ is
concave, Lipschitz, bounded from above and nonconstant (e.g.,
$h(y)=-|y|$ or $h(y)=-y-\sqrt{1+y^2}$). Such a payoff arises, for
instance, in the problem of a risk-neutral principal and a risk-averse
agent who receives positive payments: $U_p(x,\xi)=b(x)-\xi$ and
$U_a(x,\xi)=v(\xi)+a(x)$ for $\xi>0$, where $v:(0,\infty)\to\RR$ is an
increasing concave bijection with a Lipschitz inverse (e.g.,
$v(\xi)=(\xi-\xi^{-1})/2$).
\end{remark}
 
The proof of Proposition \ref{thm:multidim.smooth.construction} is given in Appendix B.

\subsubsection{Half-relaxed limits and the supersolution property}
\label{subse:multidim.semilimits}

For each admissible mesh size $\Delta t$, with $T/\Delta t\in\NN$,
denote the spatial grid by $\XX_{\Delta t}$ to make its dependence
on $\Delta t$ explicit. Set
\[
\mathcal D_{\Delta t}:=\{0,\Delta t,\ldots,T\}\times\XX_{\Delta t}\times\RR.
\]
The upper and lower half-relaxed limits of the discrete values are
defined by
\begin{align}
V^*(t,x,y)
&:=\limsup_{\substack{\Delta t\downarrow0,\ (s,z,w)\to(t,x,y)\\
                      (s,z,w)\in\mathcal D_{\Delta t}}}
       V_{\Delta t}^p(s,z,w),\label{eq.multidim.upper.semilimit}\\
V_*(t,x,y)
&:=\liminf_{\substack{\Delta t\downarrow0,\ (s,z,w)\to(t,x,y)\\
                      (s,z,w)\in\mathcal D_{\Delta t}}}
       V_{\Delta t}^p(s,z,w).
\label{eq.multidim.lower.semilimit}
\end{align}
All limits in $\Delta t$ are taken through the admissible mesh sizes.

\begin{lemma}
\label{lem:multidim.growth}
Let the standing coefficient assumptions and
Assumption~\ref{ass:multidim.diffusion.conv} hold. Then,
Assumption~\ref{ass:multidim.growth}.\textup{(a)} implies that $V_{\Delta t}^p$ belongs to the projection of $\mathfrak{G}_g$ on $\mathcal D_{\Delta t}$: i.e., there exists a constant
$C\ge0$ such that, for every sufficiently small admissible $\Delta t$,
\begin{equation}\label{eq.multidim.discrete.envelope}
g(y)-C(1+|x|^2)\le V_{\Delta t}^p(t,x,y)\le g(y)+C
\qquad\text{on}\quad\mathcal D_{\Delta t}.
\end{equation}
\end{lemma}

\begin{proof}
The standing assumption that $|\sigma|$ and $\Sigma^{-1}$ are uniformly
bounded allows us to fix $0<\lambda\le\Lambda$ such that
$\lambda I_d\le\Sigma(u,x)\le\Lambda I_d$ for all $(u,x)$.
Start at a grid point $(t,x,y)$. Under any admissible control,
the equality constraint in \eqref{eq.dpp-gamma} makes $Y$ a
martingale with $\EE Y_T=y$, and boundedness of the coefficients and
\eqref{eq.ex.multidim.genCase.trans.prob.2}--\eqref{eq.ex.multidim.genCase.trans.prob.6}
give
\begin{equation}\label{eq.multidim.terminal.moment}
\EE|X_T-x|^2\le C\bigl((T-t)+(T-t)^2\bigr).
\end{equation}
Indeed, the total drift is bounded by $\|\mu\|_\infty(T-t)$
and the martingale increments have conditional second moments
bounded by $d\Lambda\Delta t$.
By Assumption~\ref{ass:multidim.growth}.\textup{(a)}, there exists
$C_0\ge0$ such that $w=\bUp$ satisfies the bounds in the definition
of $\mathfrak G_g$ with $C_w=C_0$. Under any admissible
control, Jensen's inequality yields
$\EE\,\bUp(X_T,Y_T)\le\EE\,g(Y_T)+C_0\le g(y)+C_0$, which proves the
upper bound in \eqref{eq.multidim.discrete.envelope}. On the other
hand, the admissible choice $\gamma=0$ keeps $Y$ equal to $y$, and
\eqref{eq.multidim.terminal.moment} gives
\[
V_{\Delta t}^p(t,x,y)\ge\EE\,\bUp(X_T,y)
\ge g(y)-C_0\bigl(1+\EE|X_T|^2\bigr)\ge g(y)-C(1+|x|^2),
\]
with a constant $C\ge C_0$ that depends neither on $\Delta t$ nor on
$(t,x,y)$.
\qed
\end{proof}

Since $g$ is continuous, \eqref{eq.multidim.discrete.envelope} implies
local uniform boundedness of the discrete values. Thus both half-relaxed
limits are finite, $V^*$ is upper semicontinuous, $V_*$ is lower
semicontinuous and $V_*\le V^*$ on $\mathcal D$.
The bounds in \eqref{eq.multidim.discrete.envelope} pass to both limits
with the same constant $C$. In particular, $V_*,V^*\in\mathfrak G_g$,
the growth class used in Proposition~\ref{thm:multidim.comparison}.

\begin{proposition}
\label{prop:multidim.supersolution}
Under the standing coefficient assumptions and
Assumptions~\ref{ass:multidim.diffusion.conv},
\ref{ass:multidim.growth}, $V_*$
is a viscosity supersolution of
\eqref{eq.ex.multidim.targetHJB}.
More precisely, whenever $\varphi\in C^{1,2}$ touches $V_*$ from
below at $q_0=(t_0,x_0,y_0)\in\mathcal D_0$, one has
\begin{equation}\label{eq.multidim.supersolution.strong}
\partial_t\varphi(q_0)
+\bar{\mathcal H}\bigl(\nabla^2\varphi(q_0),\nabla\varphi(q_0),x_0\bigr)
\le0.
\end{equation}
Moreover, $V_*(t,x,\cdot)$ is concave for every
$(t,x)\in[0,T)\times\RR^d$.
Finally, $V_*(T,\cdot)\ge\bUp$.
\end{proposition}

\begin{remark}\label{rem:effort.cost.concavity}
The agent incurs no running cost of effort in our model. The presence of such a cost would modify the expected concavity properties of the value function. For example, in the
one-dimensional model studied in Section~6.2 of \cite{cvitanic2018dynamic},
the running cost is $cu^2/2$ with $c>0$. The principal's value
$\widehat V$ in that model satisfies
\begin{equation}\label{eq.cost.comparison.quadratic}
0=\partial_t\widehat V+\frac{\sigma^2}{2}\partial_{xx}\widehat V
+\sigma^2\sup_{Z\in\RR}\left\{
Z\left(\partial_{xy}\widehat V+\frac1c\partial_x\widehat V\right)
+\frac{Z^2}{2}\left(\partial_{yy}\widehat V+\frac1c\partial_y\widehat V\right)
\right\}.
\end{equation}
In \eqref{eq.ex.multidim.targetHJB} and
\eqref{eq.cost.comparison.quadratic}, the supersolution property
requires the quadratic term in $Z$ to be nonpositive on smooth
lower tests. The respective second derivative restrictions are
\begin{equation}\label{eq.cost.comparison.curvature}
\partial_{yy}V\le0\quad\text{(our no effort cost case)},\qquad
\partial_{yy}\widehat V+\frac1c\partial_y\widehat V\le0
\quad\text{(quadratic effort cost of \cite{cvitanic2018dynamic})}.
\end{equation}
\end{remark}

\begin{proof}
Normalize the contact so that $V_*(q_0)=\varphi(q_0)$.
Subtracting
$(t-t_0)^2+(|x-x_0|^2+|y-y_0|^2)^2$ from $\varphi$ if necessary,
we may assume that the contact is strict without changing its
time derivative, spatial gradient, or spatial Hessian at $q_0$.
Choose a compact neighborhood $K\subset\mathcal D_0$ of $q_0$
on which this strict minimum holds. Neighborhoods and minima
are relative to $\mathcal D_0$ when $t_0=0$.

Choose a sequence of mesh sizes $\Delta t_j\downarrow0$ realizing
the lower half-relaxed limit at $q_0$, and put
\[
m_j:=\inf_{q\in K\cap\mathcal D_{\Delta t_j}}
       \bigl(V_{\Delta t_j}^p(q)-\varphi(q)\bigr).
\]
The bound \eqref{eq.multidim.discrete.envelope} makes these infima
finite for all sufficiently large $j$.
Compactness, the definition of $V_*$, and strictness of the
contact show that $m_j\to0$ and that $(\Delta t_j)^2$-minimizers
$q_j=(t_j,x_j,y_j)$ satisfy
\[
q_j\to q_0,
\qquad V_{\Delta t_j}^p(q_j)\to V_*(q_0).
\]
In particular,
\begin{equation}\label{eq.multidim.supersolution.contact}
\begin{aligned}
V_{\Delta t_j}^p(q_j)&\le\varphi(q_j)+m_j+(\Delta t_j)^2,\\
V_{\Delta t_j}^p(q)&\ge\varphi(q)+m_j
\qquad(q\in K\cap\mathcal D_{\Delta t_j}).
\end{aligned}
\end{equation}

Fix $Z\in\RR^d$ and $\Gamma\in\mathbb S^d$. For
$z\in\mathbf Z(x_j)$, write $\zeta_z=z-x_j$ and set
\[
\gamma_j(z)
=Z^\top\zeta_z+\frac12\zeta_z^\top\Gamma\zeta_z
-\Delta t_j H(x_j,Z,\Gamma).
\]
The moment identities and the definition of $H$ imply
\[
\sum_z p_z(v,x_j)\gamma_j(z)\le0
\quad(v\in\mathbf U),
\qquad
\sum_z p_z(u,x_j)\gamma_j(z)=0
\quad(u\in\mathcal A(x_j,Z,\Gamma)).
\]
Thus $\gamma_j$ is admissible in \eqref{eq.dpp-gamma}.
Boundedness of the coefficients and the jump bound give
\[
\gamma_j(z)=Z^\top\zeta_z+O(\Delta t_j),
\qquad
\max_z\bigl(|\zeta_z|+|\gamma_j(z)|\bigr)=O(\sqrt{\Delta t_j}),
\]
uniformly when $(Z,\Gamma)$ ranges over a bounded set.
Consequently, for large $j$, every successor of $q_j$ under
$\gamma_j$ belongs to $K$.

Combining the DPP with
\eqref{eq.multidim.supersolution.contact}, we obtain, for every
$u\in\mathcal A(x_j,Z,\Gamma)$,
\begin{equation}\label{eq.multidim.supersolution.dpp}
\sum_z p_z(u,x_j)
\varphi(t_j+\Delta t_j,z,y_j+\gamma_j(z))
-\varphi(q_j)\le (\Delta t_j)^2.
\end{equation}
Let $\EE_{j,u}$ denote expectation with weights
$p_z(u,x_j)$. The moment identities imply
\begin{align*}
\EE_{j,u}\gamma_j&=0,\\
\EE_{j,u}[\zeta\gamma_j]
&=\Delta t_j\Sigma(u,x_j)Z+O((\Delta t_j)^{3/2}),\\
\EE_{j,u}\gamma_j^2
&=\Delta t_j Z^\top\Sigma(u,x_j)Z+O((\Delta t_j)^{3/2}).
\end{align*}
For $M\in\mathbb S^{d+1}$, define
\[
B_Z(M):=M_{xx}+M_{xy}Z^\top+ZM_{xy}^\top+M_{yy}ZZ^\top.
\]
Taylor expansion in \eqref{eq.multidim.supersolution.dpp}
therefore yields
\begin{equation}\label{eq.multidim.supersolution.bounded}
\partial_t\varphi(q_j)
+\mu(u,x_j)^\top \nabla_x\varphi(q_j)
+\frac12\mathrm{Tr}
 \bigl[\Sigma(u,x_j)B_Z(\nabla^2\varphi(q_j))\bigr]
\le o(1).
\end{equation}
The remainder is uniform over bounded $(Z,\Gamma)$ and all
$u\in\mathcal A(x_j,Z,\Gamma)$.

It remains to handle the dependence of the best-response set
on $x_j$. Write
\[
M=\nabla^2\varphi(q_0),\qquad \pi=\nabla\varphi(q_0),\qquad
a=\partial_t\varphi(q_0).
\]
Fix arbitrary $Z\in\RR^d$, $\Gamma\in\mathbb S^d$, and
$u_0\in\mathcal A(x_0,Z,\Gamma)$, and define
\begin{align*}
f(u)&:=Z^\top\mu(u,x_0)
       +\frac12\mathrm{Tr}[\Gamma\Sigma(u,x_0)],\\
g(u)&:=\pi_x^\top\mu(u,x_0)
       +\frac12\mathrm{Tr}[B_Z(M)\Sigma(u,x_0)].
\end{align*}
For $\varepsilon\in(0,1)$, set
\[
Z^\varepsilon=Z+\varepsilon \pi_x,
\qquad
\Gamma^\varepsilon=\Gamma+\varepsilon B_Z(M).
\]
The agent's objective at $x_0$ for these parameters is exactly
$f+\varepsilon g$. Choose
$u_j^\varepsilon\in
\mathcal A(x_j,Z^\varepsilon,\Gamma^\varepsilon)$.
Compactness of $\mathbf U$ and continuity of the coefficients
give, along a subsequence,
\[
u_j^\varepsilon\to u_\varepsilon
\in\operatorname*{argmax}_{u\in\mathbf U}
      \{f(u)+\varepsilon g(u)\}.
\]
Since $u_0$ maximizes $f$, we have
\[
f(u_\varepsilon)+\varepsilon g(u_\varepsilon)
\ge f(u_0)+\varepsilon g(u_0),
\qquad f(u_\varepsilon)\le f(u_0),
\]
and hence $g(u_\varepsilon)\ge g(u_0)$.

Apply \eqref{eq.multidim.supersolution.bounded} with
$(Z^\varepsilon,\Gamma^\varepsilon,u_j^\varepsilon)$ and let
$j\to\infty$. This gives
\[
a+\pi_x^\top\mu(u_\varepsilon,x_0)
+\frac12\mathrm{Tr}
 \bigl[\Sigma(u_\varepsilon,x_0)B_{Z^\varepsilon}(M)\bigr]
\le0.
\]
Since $B_{Z^\varepsilon}(M)=B_Z(M)+O(\varepsilon)$ and the
coefficients are bounded, it follows that
\[
a+g(u_0)\le a+g(u_\varepsilon)\le C\varepsilon,
\]
where $C$ is independent of $\varepsilon\in(0,1)$.
Letting $\varepsilon\downarrow0$ and taking the supremum over
$(Z,\Gamma,u_0)$ proves
\eqref{eq.multidim.supersolution.strong}.
Since $\bar{\mathcal H}_*\le\bar{\mathcal H}$, this implies
the viscosity supersolution property.

We next prove concavity in $y$. Recall that $\lambda>0$ satisfies
$\Sigma(u,x)\ge\lambda I_d$.
Fix $(M,\pi,x)$ with $M_{yy}>0$. Boundedness of the coefficients
implies
\[
\mu(u,x)^\top \pi_x
+\frac12\mathrm{Tr}[\Sigma(u,x)B_Z(M)]
\ge\frac{\lambda M_{yy}}2|Z|^2-C(1+|Z|),
\]
where $C$ is independent of $u\in\mathbf U$ and $Z\in\RR^d$.
Since $\mathcal A(x,Z,0)$ is nonempty for every $Z$, letting
$|Z|\to\infty$ gives $\bar{\mathcal H}(M,\pi,x)=+\infty$.
Consequently, by \eqref{eq.multidim.supersolution.strong}, no
$C^{1,2}$ function with positive $yy$ derivative can touch
$V_*$ from below at a point of $\mathcal D_0$.

Fix $(t_0,x_0)\in[0,T)\times\RR^d$, write
$w(y):=V_*(t_0,x_0,y)$, and suppose that $w$ is not concave.
Then there are $y_1<y_2$ and $\theta\in(0,1)$ such that, with
$y_0:=\theta y_1+(1-\theta)y_2$,
\[
w(y_0)<\theta w(y_1)+(1-\theta)w(y_2).
\]
Let
\[
q(y):=\frac{\alpha}{2}(y-y_0)^2+\beta(y-y_0)+w(y_0)
\]
be the parabola interpolating $w$ at $y_1,y_0,y_2$. Since
\[
\theta w(y_1)+(1-\theta)w(y_2)-w(y_0)
=\frac{\alpha}{2}
\bigl[\theta(y_1-y_0)^2+(1-\theta)(y_2-y_0)^2\bigr]>0,
\]
we have $\alpha>0$. Fix $\delta\in(0,\alpha)$ and set
\[
q_\delta(y):=q(y)-\frac{\delta}{2}(y-y_0)^2.
\]
Then $q_\delta(y_0)=w(y_0)$ and $q_\delta(y_i)<w(y_i)$ for
$i=1,2$. Lower semicontinuity of $V_*$ gives a sufficiently
small $r\in(0,T-t_0)$ such that, with
\[
B_r:=\bigl\{(t,x)\in[0,T)\times\RR^d:
(t-t_0)^2+|x-x_0|^2\le r^2\bigr\},
\]
one has
\[
V_*(t,x,y)>q_\delta(y)
\quad\text{if }(t,x)\in B_r
\text{ and }
\bigl(|y-y_1|\le r\text{ or }|y-y_2|\le r\bigr).
\]
Consider the compact cylinder
$\mathcal C:=B_r\times[y_1-r,y_2+r]
\subset\mathcal D_0$. The upper semicontinuous function
$q_\delta-V_*$ attains a finite maximum
$K_0:=\max_{\mathcal C}(q_\delta-V_*)\ge0$. Define
\[
\psi(t,x,y):=q_\delta(y)
-\frac{K_0+1}{r^2}
\bigl((t-t_0)^2+|x-x_0|^2\bigr).
\]
Then $\partial_{yy}\psi=\alpha-\delta>0$ and
$(V_*-\psi)(t_0,x_0,y_0)=0$. On the boundary of $\mathcal C$
relative to $\mathcal D_0$, we have $V_*-\psi>0$: this follows
from the preceding strict inequalities on the two end caps,
and from $\psi=q_\delta-K_0-1\le V_*-1$ on the lateral boundary.
Thus $V_*-\psi$ attains its minimum $m\le0$ at an interior point
$\widehat q$ of $\mathcal C$, relative to $\mathcal D_0$.
The smooth function $\psi+m$ touches $V_*$ from below at
$\widehat q$ and has positive $yy$ derivative there, a
contradiction. Hence $w$ is concave.

It remains to prove the last statement of the proposition.
Fix $(x_0,y_0)\in\RR^d\times\RR$, and
start at a grid point $(t,x,y)$.
As $(t,x,y)\to(T,x_0,y_0)$ along the grids,
\eqref{eq.multidim.terminal.moment} gives
$\EE|X_T-x_0|^2\to0$ uniformly over controls.
The admissible choice $\gamma=0$ keeps $Y$ equal to $y$.
For this control, the variables $\bUp(X_T,y)$ are uniformly
integrable along any such sequence by
\eqref{eq.multidim.discrete.envelope} at $t=T$ and convergence of
$|X_T-x_0|^2$ to zero in $L^1$. The continuity of $\bUp$ therefore gives
$V_*(T,x_0,y_0)\ge\bUp(x_0,y_0)$.
\qed
\end{proof}

\subsubsection{Upper consistency and convergence}
\label{subse:multidim.upper.consistency}

In this part of the paper, we establish a partial subsolution property of the half-relaxed limits (referred to as upper consistency, stated in Lemma \ref{lem:multidim.upper.consistency}) and complete the proof of convergence (Theorem \ref{thm:multidim.convergence}).
Recall that the dynamic programming equation
\eqref{eq.dpp-Z-Gamma} is non-local in $y$: the increment $\gamma(z)$ of the
variable $y$ over a single time step need not be small even as $\Delta t$ vanishes.
As a consequence, a test function would have to be compared with the discrete
value functions globally in $y$, and not only in a neighborhood of the
contact point, as in the classical viscosity theory.
Lemma~\ref{lem:multidim.upper.consistency} shows that this difficulty of non-locality
disappears for smooth functions that are strictly concave in $y$: for
such functions, the nearly optimal controls in \eqref{eq.dpp-Z-Gamma}
produce small increments, and the scheme is consistent from above.
{Therefore, in order to establish the desired convergence of $V^p_{\Delta t}$ to $V$, in the proof of Theorem \ref{thm:multidim.convergence}, we show that $V^*$ is dominated by a sequence of
smooth supersolutions of \eqref{eq.ex.multidim.targetHJB} that are
strictly concave in $y$, whose existence is shown in Proposition \ref{thm:multidim.smooth.construction}, and apply the comparison principle to deduce $V^*\le V$ (which suffices, as we have already established $V\leq V_*$, from Proposition \ref{prop:multidim.supersolution} and the comparison principle of Proposition \ref{thm:multidim.comparison}.\textup{(i)}).
This approach is similar to the
partial comparison results of \cite{EKTZ,ETZ1,ETZ2}: $V^*$ is
compared with smooth supersolutions}
only, and not with a general viscosity supersolution such as $V$.

\smallskip

To state and prove the desired results, we introduce new notation.
First, we recall that
$\mathcal D=[0,T]\times\RR^d\times\RR$ and
$\mathcal D_0=[0,T)\times\RR^d\times\RR$. Define
\[
\mathcal C_d:=
\left\{\varphi\in C^{1,2}(\mathcal D):
\partial_{yy}\varphi<0\text{ on }\mathcal D_0\right\}.
\]
For $t<T$ on the time grid, set
\[
\mathcal S_{\Delta t}[\varphi](t,x,y)
:=
\sup_{\substack{Z\in\RR^d\\\Gamma\in\mathbb S^d}}
\ \sup_{u\in\mathcal A(x,Z,\Gamma)}
\sum_{z\in\mathbf Z(x)}p_z(u,x)
\varphi(t+\Delta t,z,y+\gamma^{Z,\Gamma}(z)),
\]
where
\[
\gamma^{Z,\Gamma}(z)
=Z^\top(z-x)+\frac12(z-x)^\top\Gamma(z-x)
-\Delta t H(x,Z,\Gamma).
\]
Write
$\bar{\mathcal H}[\varphi](t,x,y)
:=\bar{\mathcal H}(\nabla^2\varphi(t,x,y),\nabla\varphi(t,x,y),x)$.

\begin{lemma}
\label{lem:multidim.upper.consistency}
Let the standing coefficient assumptions and
Assumption~\ref{ass:multidim.diffusion.conv} hold, and let
$\varphi\in\mathcal C_d$.
For every compact $K\subset\mathcal D_0$, there exists
$C_K<\infty$ such that, for all sufficiently small $\Delta t>0$, at any grid point $(t,x,y)$ of $K$,
every $(\Delta t)^2$-optimal triple $(Z,\Gamma,u)$ for
$\mathcal S_{\Delta t}[\varphi]$ satisfies
\begin{equation}\label{eq.multidim.upper.gamma.bound}
\max_{z\in\mathbf Z(x)}|\gamma^{Z,\Gamma}(z)|
\le C_K\sqrt{\Delta t}.
\end{equation}
The supremum defining $\mathcal S_{\Delta t}[\varphi]$ is
unchanged if this constraint is imposed. Moreover,
\begin{equation}\label{eq.multidim.upper.consistency}
\mathcal S_{\Delta t}[\varphi]
\le\varphi+\Delta t
\bigl(\partial_t\varphi+\bar{\mathcal H}[\varphi]\bigr)
+\Delta t\,a_K(\Delta t),
\qquad a_K(\Delta t)\longrightarrow0,
\end{equation}
uniformly over the grid points of $K$.

If $\partial_{yy}\varphi<0$ on all of $\mathcal D$, the same
conclusions hold for every compact $K\subset\mathcal D$,
uniformly over the grid points with $t<T$.
\end{lemma}

\begin{proof}
Recall that $\lambda>0$ satisfies $\Sigma(u,x)\ge\lambda I_d$, and let
$\delta>0$ be the lower bound on transition probabilities in
Assumption~\ref{ass:multidim.diffusion.conv}.

\emph{Step 1: localization of near-optimal controls.}
Fix a compact $K\subset\mathcal D_0$.
For sufficiently small $\Delta t$, choose a fixed compact
$\widehat K\subset\mathcal D_0$ containing the required
space--time neighborhoods of $K$, including all points
$(t+\Delta t,z,y+a)$ with $(t,x,y)\in K$,
$z\in\mathbf Z(x)$ and $|a|\le1$, and the segments used below.
Set
\[
\varepsilon_K:=\frac12
\min_{\widehat K}(-\partial_{yy}\varphi)>0.
\]
Fix a grid point $(t,x,y)\in K$ and an admissible triple
$(Z,\Gamma,u)$. Let $\EE$ denote expectation with
weights $p_z(u,x)$ and write $\gamma=\gamma^{Z,\Gamma}(z)$.
The moment identities and $u\in\mathcal A(x,Z,\Gamma)$ give
\[
\EE[z-x]=\mu(u,x)\Delta t,\qquad
\EE[(z-x)(z-x)^\top]=\Sigma(u,x)\Delta t,\qquad
\EE\gamma=0.
\]
Global concavity in $y$, together with the curvature bound on
the interval $[y-1,y+1]$, yields
\[
\varphi(t+\Delta t,z,y+\gamma)
\le\varphi(t+\Delta t,z,y)
+\partial_y\varphi(t+\Delta t,z,y)\gamma
-\varepsilon_K\min\{\gamma^2,|\gamma|\}.
\]
A spatial Taylor estimate and the moment identities give
\[
\left|
\EE\varphi(t+\Delta t,z,y)
-\varphi(t+\Delta t,x,y)
\right|\le C_0\Delta t.
\]
Using $\EE\gamma=0$ and the jump bound, we also have
\begin{align*}
\EE[\partial_y\varphi(t+\Delta t,z,y)\gamma]
&=\EE[
(\partial_y\varphi(t+\Delta t,z,y)
-\partial_y\varphi(t+\Delta t,x,y))\gamma]\\
&\le L_K\sqrt{\Delta t}\,\EE|\gamma|.
\end{align*}
For sufficiently small $\Delta t$, Young's inequality on
$|\gamma|<1$ and direct absorption on $|\gamma|\ge1$ give
\[
L_K\sqrt{\Delta t}\,|\gamma|
\le\frac{\varepsilon_K}{2}
\min\{\gamma^2,|\gamma|\}+C\Delta t.
\]
Consequently,
\begin{equation}\label{eq.multidim.upper.penalty}
\EE\varphi(t+\Delta t,z,y+\gamma)
\le\varphi(t+\Delta t,x,y)+C\Delta t
-\frac{\varepsilon_K}{2}
\EE\min\{\gamma^2,|\gamma|\}.
\end{equation}
In particular, the scheme supremum is finite.
The choice $(Z,\Gamma)=(0,0)$ is admissible and gives
a payoff at least $\varphi(t+\Delta t,x,y)-C_0\Delta t$.
Thus every $(\Delta t)^2$-optimal triple satisfies
\[
\EE\min\{\gamma^2,|\gamma|\}\le C\Delta t.
\]
Since each probability is at least $\delta$, all values of $\gamma$
have absolute value less than $1$ for small $\Delta t$, and
then
\[
\max_z|\gamma(z)|^2\le C\Delta t/\delta.
\]
This proves \eqref{eq.multidim.upper.gamma.bound}.
For each fixed sufficiently small $\Delta t$, a maximizing
sequence is eventually $(\Delta t)^2$-optimal. Therefore
restricting the supremum by this bound does not change it.

\emph{Step 2: a quantitative symmetry estimate.}
We claim that
\begin{equation}\label{eq.multidim.upper.symmetry}
\sup_{u,x}\sum_{z\in\mathbf Z(x)}
|p_z(u,x)-p_{2x-z}(u,x)|
\le C\sqrt{\Delta t}.
\end{equation}
Write the nonzero jumps as
$\pm\zeta_1,\ldots,\pm\zeta_m$. Item~(v), applied to arbitrary
odd data on these pairs, implies that the linear map
\[
Z\longmapsto(Z^\top\zeta_1,\ldots,Z^\top\zeta_m)
\]
is onto $\RR^m$. Hence $m\le d$.
Positive definiteness of the second moment implies that
the jumps span $\RR^d$, so $m\ge d$. Therefore $m=d$ and
the matrix
\[
F:=\left[
\frac{\zeta_1}{\sqrt{\Delta t}}\ \cdots\
\frac{\zeta_d}{\sqrt{\Delta t}}
\right]
\]
is invertible. Set
\[
p_\ell^\pm:=p_{x\pm\zeta_\ell}(u,x),\qquad
P:=\mathrm{diag}(p_\ell^++p_\ell^-),\qquad
e:=(p_\ell^+-p_\ell^-)_{\ell=1}^d.
\]
The moment identities give
\[
\Sigma(u,x)=FPF^\top,\qquad
Fe=\sqrt{\Delta t}\,\mu(u,x).
\]
Since $P\le I_d$, we have
$\lambda I_d\le\Sigma(u,x)\le FF^\top$, and therefore
$\|F^{-1}\|\le\lambda^{-1/2}$. Thus $|e|\le C\sqrt{\Delta t}$
uniformly in $u,x$, which proves
\eqref{eq.multidim.upper.symmetry}. A possible zero jump
does not affect these identities.

\emph{Step 3: the centered quadratic expansion.}
Restrict to triples satisfying
\eqref{eq.multidim.upper.gamma.bound}, write $\zeta:=z-x$ for the
jumps $z\in\mathbf Z(x)$, and define
\[
L(\zeta):=Z^\top\zeta,\qquad
Q(\zeta):=\frac12\zeta^\top\Gamma\zeta,\qquad
R(\zeta):=Q(\zeta)-\EE Q(\zeta).
\]
The identity $\EE\gamma=0$ gives
\[
\gamma=L-\EE L+R.
\]
Symmetry of the support implies
\[
L(\zeta)=\frac{\gamma(x+\zeta)-\gamma(x-\zeta)}2.
\]
Hence $\max|L|\le C_K\sqrt{\Delta t}$, and
\[
\lambda\Delta t\,|Z|^2
\le\EE L^2
=\Delta t\,Z^\top\Sigma(u,x)Z
\le C_K^2\Delta t.
\]
In particular, $Z$ is uniformly bounded. Since
$\EE L=\Delta t\,Z^\top\mu(u,x)=O(\Delta t)$,
the centered quadratic part also satisfies
$\max|R|=O(\sqrt{\Delta t})$.
We do not need a bound on the full matrix $\Gamma$.

The functions $\zeta R(\zeta)$ and $L(\zeta)R(\zeta)$ are odd.
Together with \eqref{eq.multidim.upper.symmetry} and the
bounds just proved, this yields
\[
\EE[\zeta R]=O((\Delta t)^{3/2}),
\qquad
\EE[LR]=O((\Delta t)^{3/2}).
\]
Consequently,
\begin{align}
\EE[\zeta\gamma]
&=\Delta t\,\Sigma(u,x)Z
  +O((\Delta t)^{3/2}),\label{eq.multidim.upper.cross}\\
\EE\gamma^2
&=\Delta t\,Z^\top\Sigma(u,x)Z
  +\mathrm{Var}_{u,x}(Q)
  +O((\Delta t)^{3/2}).\label{eq.multidim.upper.variance}
\end{align}
Indeed, the first identity follows from
$\EE[\zeta L]-\EE\zeta\,\EE L+\EE[\zeta R]$.
For the second, use
\[
\EE\gamma^2
=\EE L^2-(\EE L)^2
+2\EE[LR]+\EE R^2.
\]
All remainders are uniform over the restricted triples and
grid points of $K$.

\emph{Step 4: Taylor expansion and the sign of the correction.}
Recall the function $\mathcal H(M,\pi,x;Z,u)$ defined in
\eqref{eq.multidim.hamiltonian.Zu}.
Since $|\zeta|+|\gamma|=O(\sqrt{\Delta t})$, a second-order
spatial expansion followed by the time expansion gives
\begin{align}
&\EE\varphi(t+\Delta t,x+\zeta,y+\gamma)
-\varphi(t,x,y)\nonumber\\
&\quad=\Delta t\left[
\partial_t\varphi+
\mathcal H(\nabla^2\varphi,\nabla\varphi,x;Z,u)\right]
+\frac12\partial_{yy}\varphi\,
  \mathrm{Var}_{u,x}(Q)
+o(\Delta t),\label{eq.multidim.upper.taylor}
\end{align}
where the derivatives on the right are evaluated at $(t,x,y)$.
Uniform continuity of the derivatives on a compact
neighborhood makes the remainder uniform.
The additional term is
\[
\frac18\partial_{yy}\varphi
\left(
\EE[(\zeta^\top\Gamma\zeta)^2]
-(\EE[\zeta^\top\Gamma\zeta])^2
\right)\le0.
\]
Discarding this nonpositive term and taking the supremum
over the restricted triples proves
\eqref{eq.multidim.upper.consistency}.

Finally, if $\partial_{yy}\varphi<0$ on $\mathcal D$, the
compact neighborhood $\widehat K$ may include $t=T$.
Its curvature bound remains strictly positive, and all
derivatives remain uniformly continuous there.
The same argument is therefore uniform for grid times
$t<T$, including $t=T-\Delta t$.
\qed
\end{proof}

\medskip
 
The next theorem is the main result of this subsection: it shows the convergence of $V^p_{\Delta t}$ to $V$.
 
\begin{theorem}
\label{thm:multidim.convergence}
Let the standing coefficient assumptions and
Assumptions~\ref{ass:multidim.diffusion.conv}, \ref{ass:multidim.lipschitz}
and \ref{ass:multidim.growth} hold.
Then
\[
\boxed{V_*=V^*=V\quad\text{on }\mathcal D,}
\]
where $V$ is the unique continuous viscosity solution of
\eqref{eq.ex.multidim.targetHJB} in $\mathfrak G_g$ with terminal
payoff $\bUp$. Consequently, $V_{\Delta t}^p$ converges to $V$ locally
uniformly along the grids as $\Delta t\downarrow0$.
\end{theorem}
 
\begin{proof}
Let $V$, $\eta_n$, $C_W$ and $W_n$ be as in
Proposition~\ref{thm:multidim.smooth.construction}, and recall that
$\bUp\in\mathfrak G_g$ by Assumption~\ref{ass:multidim.growth}.\textup{(a)}.
 
\emph{Step 1. The terminal condition.}
By Proposition~\ref{prop:multidim.supersolution},
$V_*(T,\cdot)\ge\bUp$. For the reverse bound, start at a grid
point $(t,x,y)$. Under any admissible control,
the equality constraint in \eqref{eq.dpp-gamma} makes $Y$ a
martingale with $\EE Y_T=y$.
As $(t,x,y)\to(T,x_0,y_0)$ along the grids,
\eqref{eq.multidim.terminal.moment} gives
$\EE|X_T-x_0|^2\to0$ uniformly over controls.
Take the affine function $\ell_\theta$ and
constant $K$ in \eqref{eq.multidim.terminal.affine}, for a fixed
$\varepsilon>0$. Under any admissible control,
\[
\EE\bUp(X_T,Y_T)\le
\ell_\theta(y)+\varepsilon+K\EE|X_T-x_0|^2 .
\]
Taking the upper limit and using
$\ell_\theta(y_0)\le\bUp(x_0,y_0)+\varepsilon$ gives
$V^*(T,x_0,y_0)\le\bUp(x_0,y_0)+2\varepsilon$.
Letting $\varepsilon\downarrow0$ proves
\begin{equation}\label{eq.multidim.terminal.lower}
V_*(T,\cdot)=V^*(T,\cdot)=\bUp.
\end{equation}
 
\emph{Step 2. The lower bound.}
By Proposition~\ref{prop:multidim.supersolution}, $V_*$ is a
viscosity supersolution. Lemma~\ref{lem:multidim.growth}
gives $V_*\in\mathfrak G_g$, and $V$ is a subsolution in the
same class. By \eqref{eq.multidim.terminal.lower} and
Proposition~\ref{thm:multidim.comparison}.\textup{(i)},
\begin{equation}\label{eq.multidim.comparison.lower}
V\le V_*\le V^*\qquad\text{on }\mathcal D.
\end{equation}
 
\emph{Step 3. Moment estimates for nearly optimal controls.}
Fix $n$. We will prove
\begin{equation}\label{eq.multidim.smooth.upper.bound}
V^*(t,x,y)\le W_n(t,x,y)+\eta_n(1+T-t)
\qquad\text{on }\mathcal D.
\end{equation}
Take arbitrary admissible meshes $h_j=\Delta t_j\downarrow0$
and grid points $q_j=(s_j,x_j,y_j)\to q=(t,x,y)\in\mathcal D$.
On the finitely branching tree starting at $q_j$, choose a control
with associated processes $(X^j,Y^j)$ such that
\[
V_{h_j}^p(q_j)-h_j\le J_j:=
\EE\bigl[\bUp(X_T^j,Y_T^j)\bigr].
\]
Expectations and probabilities below are taken under the laws
induced by these controls. All variables are integrable for each
fixed $j$, and \eqref{eq.multidim.discrete.envelope} bounds $J_j$
from below uniformly in $j$.
 
Write $X_j^\#=\max_{s_j\le s\le T}|X_s^j|$ and
$Y_j^\#=\max_{s_j\le s\le T}|Y_s^j|$, with maxima over grid times.
Denote the constant in \eqref{eq.multidim.discrete.envelope} by $C_g$.
By \eqref{eq.multidim.discrete.envelope} at $t=T$,
\eqref{eq.multidim.comparison.envelope} and the martingale property of $Y^j$,
\[
J_j\le\EE g(Y_T^j)+C_g\le\ell(y_j)+C_g-2c\,\EE|Y_T^j|.
\]
Hence $\sup_j\EE|Y_T^j|<\infty$, and the maximal inequality
for the submartingale $|Y^j|$ implies
\begin{equation}\label{eq.multidim.smooth.Y.bound}
\PP(Y_j^\#\ge R)\le C/R .
\end{equation}
The martingale part of $X^j$ has increments bounded by
$C\sqrt{h_j}$, so its sum of squared increments is bounded
by $CT$ on each path. The discrete Burkholder--Davis--Gundy
inequality, bounded drift and bounded initial states give
\begin{equation}\label{eq.multidim.smooth.X.bound}
\EE[(X_j^\#)^4]\le C .
\end{equation}
 
\emph{Step 4. The upper bound up to an exit time.}
Fix $R>1$ large enough that $|x_j|\vee|y_j|<R$ for all large $j$.
Let $\tau_j$ be the first grid time $s\ge s_j$ at which
$|X_s^j|\vee|Y_s^j|\ge R$, with $\tau_j=T$ if no such time exists.
Lemma~\ref{lem:multidim.upper.consistency} and
\eqref{eq.multidim.smooth.curvature}--\eqref{eq.multidim.smooth.pde}
give
\[
\mathcal S_{h_j}[W_n](s,x',y')
\le W_n(s,x',y')+h_j\bigl(\eta_n+a_{n,R}(h_j)\bigr),
\]
uniformly for $s<T$ and $|x'|\vee|y'|\le R$, where
$a_{n,R}(h_j)\ge0$ tends to zero as $j\to\infty$.
Strict negativity of $\partial_{yy}W_n$ up to $T$ allows us to
include the last time step. Before $\tau_j$, the conditional
expectation of the next value of $W_n$ is bounded by the scheme
supremum at the current state. Summing the stopped inequalities
gives
\begin{equation}\label{eq.multidim.smooth.stopped}
\EE W_n(\tau_j,X_{\tau_j}^j,Y_{\tau_j}^j)
\le W_n(q_j)+(T-s_j)\bigl(\eta_n+a_{n,R}(h_j)\bigr).
\end{equation}
On $\{\tau_j<T\}$, the bound
\eqref{eq.multidim.discrete.envelope} at $t=T$, conditional Jensen's inequality
and \eqref{eq.multidim.smooth.growth} give
\begin{align*}
\EE\bigl[\bUp(X_T^j,Y_T^j)\mid\mathcal F^X_{\tau_j}\bigr]
&\le g(Y_{\tau_j}^j)+C_g\\
&\le W_n(\tau_j,X_{\tau_j}^j,Y_{\tau_j}^j)
 +(C_W+C_g)(1+|X_{\tau_j}^j|^2).
\end{align*}
On $\{\tau_j=T\}$ use \eqref{eq.multidim.smooth.terminal}.
Combining these inequalities with \eqref{eq.multidim.smooth.stopped}
gives
\begin{align}
J_j
&\le W_n(q_j)+\eta_n(1+T-s_j)+T a_{n,R}(h_j)\nonumber\\
&\quad+(C_W+C_g)\EE\left[(1+|X_{\tau_j}^j|^2)
                    \bone_{\{\tau_j<T\}}\right].
\label{eq.multidim.smooth.stopping.error}
\end{align}
 
\emph{Step 5. Removal of the stopping time.}
By \eqref{eq.multidim.smooth.Y.bound} and
\eqref{eq.multidim.smooth.X.bound},
$\PP(\tau_j<T)\le C(R^{-1}+R^{-4})$.
Cauchy--Schwarz therefore gives, uniformly in $j$,
\[
\EE\left[(1+|X_{\tau_j}^j|^2)\bone_{\{\tau_j<T\}}\right]
\le \Bigl(\EE\bigl[(1+(X_j^\#)^2)^2\bigr]\Bigr)^{1/2}
       \PP(\tau_j<T)^{1/2}
\le C R^{-1/2}.
\]
Using $V_{h_j}^p(q_j)\le J_j+h_j$ in
\eqref{eq.multidim.smooth.stopping.error} and sending $j\to\infty$
for fixed $n,R$, we obtain
\[
\limsup_{j\to\infty}V_{h_j}^p(q_j)
\le W_n(q)+\eta_n(1+T-t)+C(C_W+C_g)R^{-1/2}.
\]
Let $R\to\infty$ with $n$ fixed. Since the sequence of grid points
was arbitrary, this proves \eqref{eq.multidim.smooth.upper.bound}.
Letting $n\to\infty$ and using \eqref{eq.multidim.smooth.limit}
now gives $V^*\le V$. Together with
\eqref{eq.multidim.comparison.lower} this proves
$V_*=V^*=V$. If convergence failed on a compact set, a subsequence
of grid points converging to some $q$ in that set would satisfy
$|V_{h_j}^p(q_j)-V(q_j)|\ge\varepsilon$ for some $\varepsilon>0$.
This contradicts the equality of the two half-relaxed limits at
$q$ and the continuity of $V$.
\qed
\end{proof}

\subsection{One-dimensional example}
\label{subse:onedim.example}

In this section, we describe a one-dimensional controlled diffusion model and two sequences of its discrete-time approximations: a trinomial tree model and a model based on a tree of degree five. The former family satisfies Assumption \ref{ass:multidim.diffusion.conv}.(v), while the latter does not, since the space of all functions defined on five points on a real line is not fully described by the polynomials of degree two. We fix two utility functions -- one for the agent and one for the principal -- and use them to formulate the optimal contract problems in every model we consider. The utility functions are chosen so that the resulting optimal contract problems have explicit solutions (including the optimal contracts). We show that the solutions of the trinomial tree approximations converge to their continuous-time counterpart, whereas the solutions of the other family of models converge to a different limit, corresponding to the first-best version of the continuous-time contracting problem. Thus, we illustrate the phenomenon mentioned in the paragraph following Assumption \ref{ass:multidim.diffusion.conv}: having access to a larger class of control functions $\gamma_t(\cdot)$, beyond the class of quadratic ones, the principal gains additional leverage for steering the agent in the direction that is beneficial for the principal, and this additional benefit persists even as $\Delta t$ vanishes.

\smallskip

In the continuous-time version of the model, the state process $X$ is given by the diffusion process
\begin{align*}
&dX_t = \mu(u_t)\,dt + \sigma(u_t)\,dB_t,\quad X_0=0,
\end{align*} 
where $X_t$ takes values in $\RR$, $B$ is a standard Brownian motion in $\RR$, and $(u_t)$ is the agent's control taking arbitrary values in $\mathbf{U}:=\{-1,0,1\}$. We assume that
\[
\mu(u) = u,\quad \sigma(u) = \sqrt{2}.
\]

\smallskip

For simplicity, we assume that 
\begin{align*}
& U_a(x,\xi)=\xi.
\end{align*}

\smallskip

To better illustrate the benefits of the proposed method, we also assume that the principal's utility is given by
\begin{align*}
& U_p(x,\xi) = -e^{ax}\xi^{2}-\xi,
\end{align*}
with a given constant $a>1$. We assume that the agent's reservation value is strictly negative: $R<0$.

\smallskip

We fix a time step size $\Delta t>0$, assume that $N:=T/\Delta t$ is an integer, define $\overline\sigma:=\sqrt{3}$, and consider two discrete approximations of the above controlled diffusion model, both designed on the state space
\begin{align*}
&\XX:=\{x_i\}_{i=-\infty}^\infty,\quad x_i:=X_0+i\,\overline\sigma\,\sqrt{\Delta t} =: X_0+i\,\Delta x.
\end{align*}

\subsubsection{Trinomial approximation}
\label{subsubse:1dEx.trinomial}

Let us describe an approximation of the above controlled diffusion via a trinomial model, where the minimality assumption (Assumption \ref{ass:multidim.diffusion.conv}.(v)) is satisfied.
Namely, for any $t=0,\ldots,N-1$ and any $x_i\in\XX$, we define
\begin{align*}
& C_t(x_i) = C(x_i) := \{\QQ\in\mathcal{P}(\XX):\,\exists\,u\in \mathbf{U}\,\,\text{s.t.}\,\,\QQ(\{x_{i-1}\})=p^{-1}(u),
\,\,\QQ(\{x_{i}\})=p^{0}(u),\,\,\QQ(\{x_{i+1}\})=p^{1}(u)\},
\end{align*}
where
\begin{align*}
p^{0}(u)=\frac13,\qquad
p^{\pm1}(u)=\frac13\pm\kappa u,\qquad \kappa:=\frac{\sqrt{\Delta t}}{2\sqrt3}=\frac{\Delta x}{6}.
\end{align*}

It is easy to see that, for any $u\in\mathbf{U}$, we have $\sum_k p^k(u)=1$, $p^k(u)\geq0$ provided $\Delta t>0$ is small enough, and
\begin{align*}
&\Delta x\,p^1(u)-\Delta x\,p^{-1}(u) = \mu(u)\,\Delta t = u\,\Delta t,
\quad \Delta x^2\,p^1(u) + \Delta x^2\,p^{-1}(u)=\sigma^2(u)\,\Delta t = 2\,\Delta t.
\end{align*}

\smallskip

Note that, for any $y\geq R$, any $\FF^X$-adapted $\gamma=(\gamma_t)$ with $\gamma_t\in\mathcal{G}_t(X_t,Y^{y,\gamma}_t)$, and any $K=(K_t)$ satisfying $K_t\in\mathcal{K}^{\gamma_t,t,X_t}$ $\PP^K$-a.s. for all $t$, we have: $|Y^{y,\gamma}_N|$ is bounded $\PP^K$-a.s. The latter implies that $U_p(X_N,\,Y^{y,\gamma}_N)$ is $\PP^K$-integrable.
Then, according to Theorem \ref{thm:main}, in order to find an optimal contract, it suffices to solve the associated control problem
\begin{align*}
&\sup_{y\in\mathbf{R}\cap[R,\infty)} \sup_{(\gamma,K)\in\mathbb{A}(y)} 
\EE^{\PP^K} \bUp\!\left(X,Y^{y,\gamma}_N\right).
\end{align*}

Proposition \ref{thm:DPP} states that an optimal contract can be constructed via the value function $V^p$ of the principal, which satisfies:
\begin{align}
& V^p(N,x,y)=U_p(x,y),\nonumber\\
& V^p(t,x_i,y) = \sup_{\gamma:\,\langle\gamma,\QQ\rangle\leq0\,\,\forall\QQ\in C(x_i)} \sup_{\QQ\in C(x_i):\,\langle\gamma,\QQ\rangle=0}\int_{\mathbb{X}} V^p(t+1,z,y+\gamma(z))\,\QQ(dz)\nonumber\\
& = \sup_{\gamma_{-1},\gamma_0,\gamma_1\in\RR}
\sup_{u\in\mathrm{argmax} \sum_k \gamma_k\,p^k(\cdot)}
\sum_{k=-1}^1 V^p(t+1,x_{i+k},y+\gamma_k-\hat H(\gamma))\,p^k(u)\nonumber\\
& = \sup_{Z,\Gamma\in\RR}
\sup_{u\in\mathcal{A}(Z)}
\sum_{k=-1}^1 V^p(t+1,x_{i+k},y+\gamma_k(Z,\Gamma))\,p^k(u),\label{eq.rec}
\end{align}
where
\begin{align*}
&\hat H(\gamma):=\sup_{u\in\mathbf{U}}\sum_k \gamma_k\,p^k(u),\\
& \gamma_k(Z,\Gamma) := Z\,k\,\Delta x + \frac{1}{2}\,k^2\,\Delta x^2\,\Gamma - \Delta t\,H(Z,\Gamma),\\
&H(Z,\Gamma):=\sup_{u\in\mathbf{U}} Z\,\mu(u) +\Gamma,
\quad \mathcal{A}(Z):=\operatorname{argmax}_{u\in\mathbf{U}} Z\,\mu(u).
\end{align*}

\medskip

Throughout this subsection we assume
\begin{equation}\label{eq.assume}
 \Delta t\le\tfrac43\Big(1-\tfrac1a\Big).
\end{equation}
The above condition implies $\kappa<\frac13$, $p^{k}(u)>0$ for all $k,u$, and
$\Delta x<2$.
Notice that
\begin{equation}\label{eq.gamma}
\begin{aligned}
&H(Z,\Gamma)=\sup_{u\in\mathbf U}\big[Z\mu(u)+\tfrac12\Gamma\sigma^{2}(u)\big]=|Z|+\Gamma,\\
&\mathcal A(Z)=\arg\max_{u\in\mathbf U}Zu
    =\begin{cases}\{\sgn Z\},&Z\ne0,\\ \mathbf U,&Z=0,\end{cases}
\end{aligned}
\end{equation}
and, with $\Delta x^{2}=3\Delta t$,
\begin{equation}\label{eq.gammaZ}
    \gamma_{\pm1}(Z,\Gamma)=\pm Z\Delta x-\Delta t|Z|+\tfrac12\Delta t\,\Gamma,\qquad
    \gamma_{0}(Z,\Gamma)=-\Delta t|Z|-\Delta t\,\Gamma .
\end{equation}
In addition, we define $h:=a\Delta x$ and
\begin{equation}\label{eq.c}
    c^{\pm}:=\tfrac13+\tfrac23\cosh h\pm\tfrac{\Delta x}{3}\sinh h
    =\tfrac13+\big(\tfrac13\pm\kappa\big)e^{h}+\big(\tfrac13\mp\kappa\big)e^{-h}.
\end{equation}

\medskip

\begin{proposition}\label{prop.lattice}
For all $t\in\{0,\dots,N\}$, $i\in\mathbb Z$ and $y\in\RR$,
\begin{equation}\label{eq.V}
    V^{p}(t,x_i,y)=-y^{2}\,e^{ax_i}\,\rho(y)^{N-t}-y,\qquad
    \rho(y):=\begin{cases}1/c^{+},&y\ge0,\\ 1/c^{-},&y<0.\end{cases}
\end{equation}
For $t<N$ and $y\ne0$ the suprema in \eqref{eq.rec} are attained at a unique $(Z^{*},\Gamma^{*},u^{*})$ given by
\begin{equation}\label{eq.opt}
    Z^{*}_t=Z^*=-\frac{y\sinh h}{\Delta x\,c},\qquad
    \Gamma^{*}_t=\Gamma^*=\frac{y\,(c-1)}{c\,\Delta t}-|Z^{*}_t|,\qquad
    u^{*}_t=u^*=\sgn Z^{*}=-\sgn y,
\end{equation}
where we use $c:=c^{+}$ if $y>0$ and $c:=c^{-}$ if $y<0$ (recall \eqref{eq.c}).

Consequently, for any $y\in\RR$, the optimization problem
\begin{align*}
&\sup_{(\gamma,K)\in\mathbb{A}(y)} 
\EE^{\PP^K} \bUp\!\left(X,Y^{y,\gamma}_N\right)
\end{align*}
admits a maximizer $(\gamma^*_t)$, given by
\begin{align}
& \gamma^*_t(x) = \bar\gamma^*(X_t,x) := \sum_{k=-1}^1 [Z^*\,k\,\Delta x + \frac{1}{2}\,k^2\,\Delta x^2\,\Gamma^* - \Delta t\,H(Z^*,\Gamma^*)]\,\bone_{x=X_t+\Delta x\,k},\label{eq.1dEx.prop1.opt.gamma}
\end{align}
where $(Z^*,\Gamma^*)$ are given by \eqref{eq.opt} with $Y^{y,\gamma^*}_t$ in place of $y$, and the associated process $Y^{y,\gamma^*}$ follows
\begin{equation}\label{eq.Ypath}
Y^{y,\gamma^*}_t=y\,e^{-a\,X_t}\,c^{-t},\quad t\in\{0,\dots,N\}.
\end{equation}
\end{proposition}

The proof of Proposition \ref{prop.lattice} is given in Appendix C.

\medskip

Let us complete the solution of the principal's problem by maximizing $V^p(0,0,y)$ over $y\geq R$.
Proposition \ref{prop.lattice} yields 
\begin{equation}\label{eq.V0}
    V^{p}(0,0,y)=\begin{cases}-y^{2}(c^{+})^{-N}-y,&y\ge0,\\ -y^{2}(c^{-})^{-N}-y,&y<0.\end{cases}
\end{equation}
By direct computation, we verify that the maximum of $V^{p}(0,0,\cdot)$ over $[R,\infty)$ is attained at the unique point $y^{*}(R)$:
\begin{equation}\label{eq.ystar}
    y^{*}(R)=\begin{cases}-\tfrac12(c^{-})^{N},& R\le-\tfrac12(c^{-})^{N},\\[2pt] R,& R>-\tfrac12(c^{-})^{N},\end{cases}
    \qquad
    \max_{y\ge R}V^{p}(0,0,y)=\begin{cases}\tfrac14(c^{-})^{N},& R\le-\tfrac12(c^{-})^{N},\\[2pt] -R^{2}(c^{-})^{-N}-R,& -\tfrac12(c^{-})^{N}<R<0,\\[2pt] -R^{2}(c^{+})^{-N}-R,& R\ge0.\end{cases}
\end{equation}
In particular, the maximizer $y^{*}(R)$ is negative, since $R<0$.

Then, by Theorem \ref{thm:main}, an optimal contract is given by
\begin{equation}\label{eq.contract}
    \xi=y^{*}(R)\,e^{-aX_N}(c^{-})^{-N}.
\end{equation}

\medskip

Next, we analyze the limit as $N\rightarrow\infty$.
Let $\Delta t=T/N\to0$.
Using \eqref{eq.c} and recalling that $h=a\,\Delta x$, we notice
$c^{\pm}=1+(a^{2}\pm a)\Delta t+O(\Delta t^{2})$, and deduce that 
\begin{align*}
(c^{\pm})^{-(N-t)}\to e^{-(a^{2}\pm a)(T-s)},
\end{align*}
as $t\Delta t\to s$. Then, Proposition \ref{prop.lattice} yields, for grid points $x_i\to x$,
\begin{equation}\label{eq.Vlim}
    V^{p}(t,x_i,y)\ \longrightarrow\ V(s,x,y):=-y^{2}e^{ax-\eta(y)(T-s)}-y,\qquad
    \eta(y):=\begin{cases}a^{2}+a,&y\ge0,\\ a^{2}-a,&y<0,\end{cases}
\end{equation}
with $Z^{*}_t\to-ay$, $\Gamma^{*}_t\to a^{2}y$, $u^{*}=-\sgn y$, and $Y_t\to y\,e^{-a\,X_s-\eta(y)s}$.
The limit $V$ is the value function of the continuous-time problem.

\smallskip

To prove the above, we first define the continuous-time problem.
Following the standard methodology for the optimal contract design in controlled diffusion models (cf. \cite{cvitanic2018dynamic}), we consider the canonical space $C([0,T];\RR)$ of the paths of $X$ and define the agent's problem as
\begin{align}
\sup_{U\in\mathcal{U}}\EE^{\PP^U} \xi,\label{eq.1dEx.cont.prob.agent.obj}
\end{align}
where $\mathcal{U}$ is the space of all progressively measurable processes with values in $\mathbf{U}$, $\PP^U$ is the probability measure given by its Radon-Nikodym derivative w.r.t. the measure $\mathbb{W}$ under which $X/\sqrt{2}$ is a standard Brownian motion:
\begin{align*}
\frac{d\PP^U}{d\mathbb{W}} = \mathcal{E}_T\left(\int_0^\cdot U_s\,dX_s/2\right),
\end{align*}
with $\mathcal{E}$ being the stochastic exponential, and $\xi$ is a given random variable satisfying, for some $p>1$,
\begin{align*}
\sup_{U\in\mathcal{U}}\EE^{\PP^U} |\xi|^p<\infty.
\end{align*}
We denote by $\hat\Xi$ the space of all such random variables, and refer to it as the space of admissible contracts.

The principal's problem is given by
\begin{align*}
\sup_{\xi\in\hat\Xi} \sup_{U\in \hat{\mathcal{U}}(\xi)}\EE^{\PP^U} U_p(X_T,\xi),
\end{align*}
where $\hat{\mathcal{U}}(\xi)$ is the set of all $U$ that attain the supremum in \eqref{eq.1dEx.cont.prob.agent.obj} and satisfy $\EE^{\PP^U} \xi \geq R$.

\smallskip

It is shown in \cite{cvitanic2018dynamic} that the principal's problem is equivalent to the following control problem:
\begin{align}
& \sup_{y\geq R}\,\sup_{Z}\sup_{U\in\mathcal{U}:\,U_t\in \mathcal{A}(Z_t)\,\,\PP^{U}\otimes dt\text{-a.e.}}
\EE^{\PP^U} U_p(X_T,Y^Z_T),\label{eq.1dEx.cont.prob.princip.obj.control}
\end{align}
where $Z$ ranges over all locally square integrable processes adapted to the completed natural filtration of $X$ and such that, for some $p>1$,
\begin{align*}
& \sup_{U\in\mathcal{U}}\left(\EE^{\PP^U}[\sup_{t\in[0,T]}|Y^Z_t|^p] + \EE^{\PP^U}[(\int_0^T Z^2_t\,dt)^{p/2}]\right)<\infty,
\end{align*}
where
\begin{align*}
&Y^Z_t:=y+\int_0^tZ_r\,dX_r-\int_0^t|Z_r|\,dr.
\end{align*}
In general, the aforementioned equivalence is only shown in the sense of the value functions. However, in the present case, the standard BSDE arguments can be used to show that, for any $(y^*,Z^*,U^*)$ that attain the suprema in \eqref{eq.1dEx.cont.prob.princip.obj.control}, we have $U^*\in \hat{\mathcal{U}}(Y^{Z^*}_T)$ and, hence, $\xi=Y^{Z^*}_T$ (with $y=y^*$) is an optimal contract. It remains to solve the inner optimization problem in \eqref{eq.1dEx.cont.prob.princip.obj.control}, for any given $y$. The latter is accomplished by the following lemma.

\smallskip

\begin{lemma}\label{prop.cont}
For any $y\in\RR$, 
\begin{align*}
& \sup_{Z}\sup_{U\in\mathcal{U}:\,U_t\in \mathcal{A}(Z_t)\,\,\PP^{U}\otimes dt\text{-a.e.}}
\EE^{\PP^U} U_p(X_T,Y^Z_T)=V(0,0,y),
\end{align*}
with $V$ given in \eqref{eq.Vlim}. Moreover, the above suprema are attained by
\begin{align*}
&Z^*_t=-aY^*_t,\quad U^*_t=-\sgn Y^*_t=-\sgn y,\quad Y^*_t=y\,e^{-a\,X_t-\eta(y)t}.
\end{align*}
\end{lemma}

The proof of Lemma \ref{prop.cont} is given in Appendix C.

\subsubsection{Five-point approximation}

Let us consider a different discrete-time approximation of the same continuous-time model, in which the minimality assumption fails. In this approximation, the state process can jump to one of its five nearest neighbors.
Namely, for any $t=0,\ldots,N-1$ and any $x_i\in\XX$, we define
\begin{align*}
& C_t(x_i) = C(x_i) := \{\QQ\in\mathcal{P}(\XX):\,\exists\,u\in \mathbf{U}\,\,\text{s.t.}\,\,\QQ(\{x_{i+k}\})=p^{k}(u),\,\,k=-2,-1,0,1,2\},
\end{align*}
where
\begin{align*}
p^{0}(u)=\frac{1}{3},\qquad p^{\pm1}(u)=\frac{1}{3}\pm\kappa u,
\qquad p^{k}(u)=0,\,\,\,k=-2,2,
\end{align*}
for $u\in\{0,1\}$. For $u=-1$, we define
\begin{align*}
p^{0}(-1):=\frac{5}{6},\qquad p^{\pm2}(-1):=\frac{1}{12}\pm\kappa\cdot(-1/2),
\qquad p^{k}(-1)=0,\,\,\,k=-1,1.
\end{align*}

It is easy to see that, for any $u\in\mathbf{U}$, we have $\sum_k p^k(u)=1$, $p^k(u)\geq0$ provided $\Delta t>0$ is small enough, and
\begin{align*}
&\sum_{k=-2}^2\Delta x\,k\,p^k(u) = \mu(u)\,\Delta t = u\,\Delta t,
\quad \sum_{k=-2}^2\Delta x^2\,k^2\,p^k(u) =\sigma^2(u)\,\Delta t = 2\,\Delta t.
\end{align*}

\medskip

As in Section \ref{subsubse:1dEx.trinomial}, we make use of Theorem \ref{thm:main} to reduce the principal's original problem to an equivalent control problem and apply Proposition \ref{thm:DPP} to conclude that an optimal contract can be constructed via the following system of equations (DPP):
\begin{align}
& V^p(N,x,y)=U_p(x,y),\nonumber\\
& V^p(t,x_i,y) = \sup_{\gamma\in\RR^5}
\sup_{u\in\mathrm{argmax} \sum_k \gamma_k\,p^k(\cdot)}
\sum_{k=-2}^2 V^p(t+1,x_{i+k},y+\gamma_k-\hat H(\gamma))\,p^k(u)\nonumber\\
& = \sup_{Z,\Gamma\in\RR^2}
\sup_{u\in\mathcal{A}(Z,\Gamma)}
\sum_{k=-2}^2 V^p(t+1,x_{i+k},y+\gamma_k(Z,\Gamma))\,p^k(u),\label{eq.rec5}
\end{align}
where
\begin{align*}
&\hat H(\gamma):=\sup_{u\in\mathbf{U}}\sum_k \gamma_k\,p^k(u),\nonumber\\
& \gamma_k(Z,\Gamma) := Z^1\,k\,\Delta x + \frac{1}{2}\,k^2\,\Delta x^2\,\Gamma^1 - \Delta t\,H(Z,\Gamma),
\quad k=-1,0,1,\\
& \gamma_k(Z,\Gamma) := Z^2\,k\,\Delta x + \frac{1}{2}\,k^2\,\Delta x^2\,\Gamma^2 - \Delta t\,H(Z,\Gamma),
\quad k=-2,2,\\
&H(Z,\Gamma):=\sup_{u\in\mathbf{U}} [(Z^1\,\mu(u) + \Gamma^1)\bone_{\{0,1\}}(u) + (Z^2\,\mu(u) + \Gamma^2)\bone_{\{-1\}}(u)],\nonumber\\
&\mathcal{A}(Z,\Gamma):=\operatorname{argmax}_{u\in\mathbf{U}} [(Z^1\,\mu(u) + \Gamma^1)\bone_{\{0,1\}}(u) + (Z^2\,\mu(u) + \Gamma^2)\bone_{\{-1\}}(u)].\nonumber
\end{align*}

\medskip

Throughout this subsection we assume $\Delta t<\tfrac13$, so that $\kappa<\frac16$ and all the probabilities above are positive on their supports, and keep $h=a\Delta x$ and $c^{\pm}$ from \eqref{eq.c}.
Notice that (compare this to \eqref{eq.gamma})
\begin{equation}\label{eq.H5}
\begin{aligned}
    &H(Z,\Gamma)=\max\Big\{\max_{u\in\{0,1\}}(Z^1u+\Gamma^1),\ \Gamma^2-Z^2\Big\}=\max\big\{\max\{Z^1,0\}+\Gamma^1,\ \Gamma^2-Z^2\big\},\\
    &\mathcal A(Z,\Gamma)=\big\{u\in\{0,1\}:\ Z^1u+\Gamma^1=H(Z,\Gamma)\big\}\cup\big\{-1:\ \Gamma^2-Z^2=H(Z,\Gamma)\big\},
\end{aligned}
\end{equation}
and with $\Delta x^{2}=3\Delta t$,
\begin{equation}\label{eq.gammaZ5}
    \gamma_0=-\Delta t\,H,\qquad
    \gamma_{\pm1}=\pm Z^1\Delta x+\tfrac32\Delta t\,\Gamma^1-\Delta t\,H,\qquad
    \gamma_{\pm2}=\pm2Z^2\Delta x+6\Delta t\,\Gamma^2-\Delta t\,H .
\end{equation}
In addition, we define
\begin{equation}\label{eq.ctilde}
    \tilde c:=\tfrac56+\tfrac16\cosh2h+\kappa\sinh2h
    =\tfrac56+\big(\tfrac1{12}+\tfrac\kappa2\big)e^{2h}+\big(\tfrac1{12}-\tfrac\kappa2\big)e^{-2h}.
\end{equation}

\smallskip

\begin{proposition}\label{prop.lattice5}
For all $t\in\{0,\dots,N\}$, $i\in\mathbb Z$ and $y\in\RR$,
\begin{equation}\label{eq.V5}
    V^{p}(t,x_i,y)=-y^{2}\,e^{ax_i}\,\tilde c^{\,-(N-t)}-y .
\end{equation}
For $t<N$ and $y\ne0$, the suprema in \eqref{eq.rec5} are attained at $(Z^*,\Gamma^*,u^*)$ given by
\begin{align}
&u^*_t=u^*=-1,\qquad
    Z^{*,2}_t=Z^{*,2}:=-\frac{y\sinh2h}{2\Delta x\,\tilde c},\qquad
    \Gamma^{*,2}_t=\Gamma^{*,2}:=\frac{y\,(\tilde c-1)}{\tilde c\,\Delta t}+Z^{*,2},\label{eq.opt5}\\
&Z^{*,1}_t=Z^{*,1}:=0,\qquad \Gamma^{*,1}_t=\Gamma^{*,1}:=\Gamma^{*,2}-Z^{*,2}-1,\label{eq.opt5.choice}
\end{align}
where $\tilde c$ is given by \eqref{eq.ctilde}.

Consequently, for any $y\in\RR$, the optimization problem
\begin{align*}
&\sup_{(\gamma,K)\in\mathbb{A}(y)} 
\EE^{\PP^K} \bUp\!\left(X,Y^{y,\gamma}_N\right)
\end{align*}
admits a maximizer $(\gamma^*_t)$, given by
\begin{align}
& \gamma^*_t(x) = \bar\gamma^*\big(X_t,x\big):=\sum_{k=-2}^{2}\gamma_k\big(Z^{*},\Gamma^{*}\big)\,\bone_{x=X_t+\Delta x\,k},
\label{eq.1dEx.prop2.opt.gamma}
\end{align}
where $\gamma_k\big(Z,\Gamma\big)$ is given by \eqref{eq.gammaZ5}, and $(Z^*,\Gamma^*)$ by \eqref{eq.opt5}--\eqref{eq.opt5.choice} with $Y^{y,\gamma^*}_t$ in place of $y$.
Almost surely under the agent's control $u^*\equiv-1$, the associated process $Y^{y,\gamma^*}$ follows
\begin{equation}\label{eq.Ypath5}
    Y^{y,\gamma^*}_t=y\,e^{-a\,X_t}\,\tilde c^{\,-t},\quad t\in\{0,\dots,N\}.
\end{equation}
\end{proposition}

The proof of Proposition \ref{prop.lattice5} is given in Appendix C.

\medskip

Let us complete the solution of the principal's problem by maximizing $V^p(0,0,y)$ over $y\geq R$.
Proposition \ref{prop.lattice5} states that $V^p(0,0,y)$ is given by \eqref{eq.V5}.
By direct computation, we verify that the maximum of $V^{p}(0,0,\cdot)$ over $[R,\infty)$ is attained at the unique point $y^{*}(R)$:
\begin{equation}\label{eq.ystar5}
    y^{*}(R)=\begin{cases}-\tfrac12\tilde c^{\,N},& R\le-\tfrac12\tilde c^{\,N},\\[2pt] R,& R>-\tfrac12\tilde c^{\,N},\end{cases}
    \qquad
    \max_{y\ge R}V^{p}(0,0,y)=\begin{cases}\tfrac14\tilde c^{\,N},& R\le-\tfrac12\tilde c^{\,N},\\[2pt] -R^{2}\tilde c^{\,-N}-R,& R>-\tfrac12\tilde c^{\,N}.\end{cases}
\end{equation}
In particular, the maximizer $y^{*}(R)$ is negative, since $R<0$.

Then, by Theorem \ref{thm:main}, an optimal contract is given by $\xi=Y^{y^{*}(R),\gamma^*}_N$, with $\gamma^*$ defined in \eqref{eq.1dEx.prop2.opt.gamma}. By \eqref{eq.Ypath5}, almost surely under the agent's control $u^*\equiv-1$, we have
\[
\xi=y^{*}(R)\,e^{-aX_N}\,\tilde c^{\,-N}.
\]

\smallskip

Moreover, we claim that the principal attains the first best: 
\begin{align*}
& \max_{y\ge R}V^{p}(0,0,y)=
\sup_{K\in\mathcal{K}}\sup_{\xi:\,\EE^{\PP^{K}}\xi\geq R}\EE^{\PP^K}U_p(X_N,\xi),
\end{align*}
where $\mathcal{K}$ is the space of all $\mathbb{F}^X$-adapted measure-valued control processes, such that $K_t$ takes values in $C(X_t)$. To verify this claim, we first notice that there is a natural bijection between $\mathcal{K}$ and the set of all $\mathbb{F}^X$-adapted $\mathbf{U}$-valued processes $(U_t)$. Using the latter observation and Lemma \ref{lem.facts5},  we deduce
\[
\EE^{\PP^K}[e^{-aX_{t+1}}\mid\mathcal{F}^X_t]\le e^{-aX_t}\,\tilde c,
\]
for every $K\in\mathcal{K}$. Hence, by induction $\EE^{\PP^K}[e^{-aX_N}]\le\tilde c^{\,N}$, with the equality for $K$ corresponding to $U\equiv-1$. For any $(K,\xi)$ with $\EE^{\PP^K}\xi=m$, Cauchy--Schwarz gives
\[
\EE^{\PP^K}[e^{aX_N}\xi^{2}]\ge m^{2}/\EE^{\PP^K}[e^{-aX_N}]\ge m^{2}\tilde c^{\,-N}, 
\]
so that 
\[
\sup_{K\in\mathcal{K}}\sup_{\xi:\,\EE^{\PP^{K}}\xi\geq R}\EE^{\PP^K}U_p(X_N,\xi)\le\sup_{m\ge R}(-m^{2}\tilde c^{\,-N}-m)=\max_{y\ge R}V^{p}(0,0,y),
\]
and the reverse inequality holds because the optimal contract $\xi$, together with the agent's optimal control, is feasible for the first-best problem.

\medskip

Next, we analyze the limit as $N\rightarrow\infty$.
Let $\Delta t=T/N\to0$. 
By Lemma \ref{lem.facts5}.(iii), $\tilde c^{\,-(N-t)}\to e^{-(a^{2}+a)(T-s)}$ as
$t\Delta t\to s$. Thus, for the grid points $x_i\to x$,
\begin{equation}\label{eq.Vlim5}
    V^{p}(t,x_i,y)\ \longrightarrow\ \tilde V(s,x,y):=-y^{2}e^{ax-(a^{2}+a)(T-s)}-y\qquad\text{for all }y\in\RR,
\end{equation}
with $Z^{*,2}\to-ay$, $\Gamma^{*,2}\to a^{2}y$, $u^{*}\equiv-1$ and $Y_t\to y\,e^{-a\,X_s-(a^{2}+a)s}$.

It is easy to see that, for $y<0$ and $s<T$, $\tilde V(s,x,y)$ does not coincide with $V(s,x,y)$, given by \eqref{eq.Vlim}:
\begin{equation}\label{eq.compare}
    \tilde V(s,x,y)-V(s,x,y)=y^{2}e^{ax}\Big(e^{-(a^{2}-a)(T-s)}-e^{-(a^{2}+a)(T-s)}\Big)>0.
\end{equation}
By Lemma \ref{prop.cont}, $V$ is the value function of the continuous-time principal--agent
problem, so the five-point approximation does \emph{not} converge to it. 
In fact, one can show (though we do not do it here, for brevity) that $\tilde V$ is the value of the first-best problem in the continuous-time model.

\section{Appendix A}
\subsection{Proof of Proposition \ref{thm:DPP}}
\label{subse:appendixA.pf1}

We prove Proposition \ref{thm:DPP}, following the dynamic programming arguments of \cite[Section 8.2]{BS}. These arguments rely on the stability of semianalytic functions with respect to integration and partial minimization and on the selection theorem (\cite[Propositions 7.48, 7.47 and 7.50]{BS}), which require the controls to take values in a Borel space. The space $\mathcal{B}_b(\XX)$, with the supremum norm, is not a Borel space (unless $\XX$ is finite). However, by Lemma \ref{lem:dom}, all admissible measures are dominated by a single probability measure $\mu$, which allows us to replace the control $\gamma\in\mathcal{B}_b(\XX)$ by its $\mu$-equivalence class, viewed as an element of $\Linf\subset\Ltwo$.

\smallskip

We use the terminology of \cite[Chapter 7]{BS}: Borel spaces, analytic sets, lower semianalytic functions, universally measurable functions and stochastic kernels. A function is upper semianalytic if its negative is lower semianalytic. The integrals of universally measurable functions which are bounded from above are taken with respect to the completions of the measures, and the almost sure relations are understood accordingly.

\smallskip

We fix a probability measure $\mu$ as in Lemma \ref{lem:dom}, and we denote by $[\gamma]\in\Linf$ the $\mu$-equivalence class of $\gamma\in\mathcal{B}_b(\XX)$. As $\mathcal{B}(\XX)$ is countably generated, $\Ltwo$ is a separable Hilbert space, and we endow $\Linf$ with the topology induced by $\Ltwo$.
Let $d$ be the metric on $\mathcal{P}(\XX)$ fixed before Assumption \ref{ass:cont}, and let $\cM$ be the $d$-closure of $\bigcup_{t=0}^{T-1}\bigcup_{x\in\XX}C_t(x)$.
Next, we fix a sequence $(\mathcal{A}_n)_{n\in\NN}$ of finite partitions of $\XX$ into Borel sets, such that $\mathcal{A}_{n+1}$ refines $\mathcal{A}_n$ and $\bigcup_n\mathcal{A}_n$ generates $\mathcal{B}(\XX)$, and we define, for $\bar\gamma\in\Linf$, $y\in\bR$ and $z\in\XX$,
\begin{align}
& \ev_n(\bar\gamma,z):=\frac{1}{\mu(A)}\int_A\bar\gamma\,d\mu\,\,\,\text{if }z\in A\in\mathcal{A}_n\,\,\,(\text{with }0/0:=0),\qquad \ev(\bar\gamma,z):=\limsup_{n\rightarrow\infty}\,\ev_n(\bar\gamma,z),\nonumber\\
& \rho(y,\bar\gamma,z):=\ev(\bar\gamma,z)\,\mathbf{1}_{\{y+\ev(\bar\gamma,z)\in\bR\}}.
\label{eq.rho.def}
\end{align}
We use the function $\rho(y,\bar\gamma,\cdot)$, which satisfies the last constraint in \eqref{eq.Gt.def}, in place of the class $\bar\gamma$ (see Lemma \ref{lem:borel.model}.(b) below). For $t=0,\ldots,T-1$, we denote
\begin{align}
\Gamma_t:=\big\{(x,y,\bar\gamma,\QQ)\in\XX\times\bR\times\Linf\times\cM:\,\,\rho(y,\bar\gamma,\cdot)\in\mathcal{G}_t(x,y),\,\,\QQ\in\mathcal{K}^{\rho(y,\bar\gamma,\cdot),t,x}\big\},
\label{eq.Gamma.def}
\end{align}
and we denote by $\Gamma_t(x,y)$ the section of $\Gamma_t$ at $(x,y)$.

\begin{lemma}\label{lem:borel.model}
Let Assumptions \ref{ass:cont}, \ref{ass:comp} and \ref{ass:utility.invert} hold. Then, the following holds.
\begin{itemize}
\item[(a)] $(\cM,d)$ is a complete separable metric space, $\QQ\ll\mu$ for every $\QQ\in\cM$, and every Borel measurable map from a Borel space into $(\cM,d)$ is a Borel measurable stochastic kernel on $\XX$.
\item[(b)] $\Linf$ is a Borel subset of $\Ltwo$, and the function $\rho:\bR\times\Linf\times\XX\rightarrow\RR$ is Borel measurable. For all $(y,\bar\gamma)\in\bR\times\Linf$, the function $\rho(y,\bar\gamma,\cdot)$ is bounded in absolute value by $\|\bar\gamma\|_{\Linf}$ and satisfies $y+\rho(y,\bar\gamma,z)\in\bR$ for all $z\in\XX$. Moreover, $\rho(y,[\gamma],\cdot)=\gamma$ holds $\mu$-a.e., for all $y\in\bR$ and $\gamma\in\mathcal{B}_b(\XX)$ such that $y+\gamma(z)\in\bR$ for all $z\in\XX$.
\item[(c)] Every $\Gamma_t$ is a Borel subset of $\XX\times\bR\times\Linf\times\cM$. If $(x,y)\in\XX\times\bR$, $\gamma\in\mathcal{G}_t(x,y)$ and $\QQ\in\mathcal{K}^{\gamma,t,x}$, then $([\gamma],\QQ)\in\Gamma_t(x,y)$. In particular, $(0,\QQ)\in\Gamma_t(x,y)$ for every $\QQ\in C_t(x)$.
\end{itemize}
\end{lemma}

\vskip 0.15cm\noindent{\em Proof of Lemma \ref{lem:borel.model}:\/}\par
\emph{(a)} By Assumptions \ref{ass:cont} and \ref{ass:comp}, $\cM$ is a closed and separable subset of a complete metric space, and the map $\QQ\mapsto\QQ(A)$ is $d$-continuous, for every $A\in\mathcal{B}(\XX)$. Hence, the set $\{\QQ\in\mathcal{P}(\XX):\,\QQ\ll\mu\}=\bigcap_{A\in\mathcal{B}(\XX):\,\mu(A)=0}\{\QQ:\,\QQ(A)=0\}$ is $d$-closed, and it contains every $C_t(x)$ by Lemma \ref{lem:dom}; thus, it contains $\cM$. Moreover, if $\kappa$ is a Borel measurable map from a Borel space into $(\cM,d)$, then $\kappa(\cdot)(A)$ is Borel measurable for every $A\in\mathcal{B}(\XX)$; hence, $\kappa$ is a Borel measurable stochastic kernel, by \cite[Proposition 7.26]{BS}.

\smallskip

\noindent\emph{(b)} For every $r\geq0$, the set $\{\bar\gamma\in\Ltwo:\,\|\bar\gamma\|_{\Linf}\leq r\}$ is closed in $\Ltwo$; hence, $\Linf$ is a Borel subset of $\Ltwo$. Every $\ev_n$ is Borel measurable on $\Linf\times\XX$, as a finite sum of products of continuous functions of $\bar\gamma$ and Borel functions of $z$, and $|\ev_n(\bar\gamma,\cdot)|\leq\|\bar\gamma\|_{\Linf}$. Hence, $\ev$ and $\rho$ are Borel measurable (recall that $\bR$ is an interval), and $|\rho(y,\bar\gamma,\cdot)|\leq|\ev(\bar\gamma,\cdot)|\leq\|\bar\gamma\|_{\Linf}$. By \eqref{eq.rho.def}, $y+\rho(y,\bar\gamma,z)$ is equal either to $y+\ev(\bar\gamma,z)\in\bR$ or to $y\in\bR$. Finally, $\ev_n(\bar\gamma,\cdot)$ is a version of the conditional expectation of $\bar\gamma$ given $\sigma(\mathcal{A}_n)$ under $\mu$; hence, $\ev(\bar\gamma,\cdot)$ is a representative of $\bar\gamma$, by the martingale convergence theorem (this is Doob's construction of jointly measurable Radon--Nikodym densities; cf.\ \cite[Theorem V.58]{DM}, \cite[Lemma 4.7]{BN}). Thus, if $\gamma$ is as in the last statement of (b), then $\ev([\gamma],\cdot)=\gamma$ and $y+\ev([\gamma],\cdot)\in\bR$ hold $\mu$-a.e., which yields $\rho(y,[\gamma],\cdot)=\gamma$ $\mu$-a.e.

\smallskip

\noindent\emph{(c)} By (a), (b) and \cite[Proposition 7.29]{BS}, the function
\begin{align*}
& \Phi(y,\bar\gamma,\QQ):=\int_\XX\rho(y,\bar\gamma,z)\,\QQ(dz),\quad (y,\bar\gamma,\QQ)\in\bR\times\Linf\times\cM
\end{align*}
is Borel measurable, and it is continuous in $\QQ$, by Assumption \ref{ass:cont}. By Assumption \ref{ass:comp}, the correspondence $(x,y,\bar\gamma)\mapsto C_t(x)$ from $\XX\times\bR\times\Linf$ into $\cM$ is weakly measurable, with non-empty compact values. Hence, the Measurable Maximum Theorem (\cite[Theorem 18.19]{AB}) shows that the function $m_t(x,y,\bar\gamma):=\max_{\QQ'\in C_t(x)}\Phi(y,\bar\gamma,\QQ')$ is Borel measurable on $\XX\times\bR\times\Linf$, and \cite[Theorem 18.6]{AB} shows that the graph of $C_t$ is a Borel subset of $\XX\times\cM$. By \eqref{eq.Gt.def} and (b), $\Gamma_t$ is the set of all $(x,y,\bar\gamma,\QQ)\in\XX\times\bR\times\Linf\times\cM$ such that $\QQ\in C_t(x)$ and $m_t(x,y,\bar\gamma)=\Phi(y,\bar\gamma,\QQ)=0$; hence, it is Borel. Next, let $(x,y)$, $\gamma$ and $\QQ$ be as in the second statement of (c). By (a) and (b), $\rho(y,[\gamma],\cdot)=\gamma$ holds $\QQ'$-a.s., for every $\QQ'\in\cM$. Therefore, $m_t(x,y,[\gamma])=\max_{\QQ'\in C_t(x)}\int_\XX\gamma\,d\QQ'=0$ and $\Phi(y,[\gamma],\QQ)=\int_\XX\gamma\,d\QQ=0$, i.e., $([\gamma],\QQ)\in\Gamma_t(x,y)$. The last statement of (c) follows, as $0\in\mathcal{G}_t(x,y)$ and $\mathcal{K}^{0,t,x}=C_t(x)$.
\qed

\medskip

Next, we proceed with the proof of Proposition \ref{thm:DPP}.
First, we show that it suffices to consider the case $\bar\ell\equiv0$. Fix $t\in\{0,\ldots,T\}$, $(x,y)\in\XX\times\bR$ and $(\gamma,K)\in\mathbb{A}(t,x,y)$, and denote $\PP:=\PP^K_{t,x}$ and $Y:=Y^{y,\gamma,t}$. For every $s$, the kernel $K_s$ is the conditional distribution of $X_{s+1}$ given $(X_t,\ldots,X_s)$ under $\PP$, and $\int_\XX\gamma_s(z)\,K_s(dz)=0$ holds $\PP$-a.s. Since $\gamma$ is bounded, $Y$ is a bounded $\PP$-martingale, and $\EE^\PP\,\bar\ell(Y_T)=\bar\ell(y)$. Thus, $\EE^\PP\,\bUp(X_T,Y_T)=\EE^\PP\big[\bUp(X_T,Y_T)-\bar\ell(Y_T)\big]+\bar\ell(y)$, i.e., replacing $\bUp$ by $\bUp-\bar\ell$ changes $V^p$ into $V^p-\bar\ell$. Moreover, $\int_\XX\bar\ell(y+\gamma(z))\,\QQ(dz)=\bar\ell(y)$ for all pairs $(\gamma,\QQ)$ appearing in \eqref{eq.principal.DPP.1}--\eqref{eq.principal.DPP.2}, since $\langle\gamma,\QQ\rangle=0$ for such pairs. Hence, the statements of the proposition for $\bUp$ and $V^p$ follow from the same statements for $\bUp-\bar\ell$ and $V^p-\bar\ell$. As $\bUp-\bar\ell$ satisfies the assumptions of the proposition with $\bar\ell\equiv0$, we assume, without loss of generality, that $\bar\ell\equiv0$.
By Assumptions \ref{ass:utility.invert} and \ref{ass:DPP}, the function $\bUp$ is Borel measurable on $\XX\times\bR$, and $c:=\sup\bUp\leq0$. In particular, $V^p\leq c$, by the definition of $V^p$.

\smallskip

\noindent\emph{Step 1: the dynamic programming operator.} Let $t\in\{0,\ldots,T-1\}$, and let $J:\XX\times\bR\rightarrow[-\infty,\infty)$ be upper semianalytic and bounded from above. We denote
\begin{align}
& (\cT_tJ)(x,y):=\sup_{\gamma\in\mathcal{G}_t(x,y)}\,\,\sup_{\QQ\in\mathcal{K}^{\gamma,t,x}}\int_\XX J\big(z,y+\gamma(z)\big)\,\QQ(dz),\quad (x,y)\in\XX\times\bR,
\label{eq.T.def}\\
& \Lambda_J(y,\bar\gamma,\QQ):=\int_\XX J\big(z,y+\rho(y,\bar\gamma,z)\big)\,\QQ(dz),\quad (y,\bar\gamma,\QQ)\in\bR\times\Linf\times\cM,\nonumber
\end{align}
where the integrands are universally measurable in $z$, by \cite[Proposition 7.44]{BS}. Let $(x,y)\in\XX\times\bR$. If $(\bar\gamma,\QQ)\in\Gamma_t(x,y)$, then, by \eqref{eq.Gamma.def}, $(\rho(y,\bar\gamma,\cdot),\QQ)$ is one of the pairs $(\gamma,\QQ)$ appearing in \eqref{eq.T.def}, and the associated integral in \eqref{eq.T.def} is $\Lambda_J(y,\bar\gamma,\QQ)$. Conversely, if $(\gamma,\QQ)$ is one of the pairs appearing in \eqref{eq.T.def}, then $([\gamma],\QQ)\in\Gamma_t(x,y)$ and $\Lambda_J(y,[\gamma],\QQ)=\int_\XX J(z,y+\gamma(z))\,\QQ(dz)$, by Lemma \ref{lem:borel.model}, as $\rho(y,[\gamma],\cdot)=\gamma$ holds $\QQ$-a.s. Therefore,
\begin{align}
& (\cT_tJ)(x,y)=\sup_{(\bar\gamma,\QQ)\in\Gamma_t(x,y)}\Lambda_J(y,\bar\gamma,\QQ),\quad (x,y)\in\XX\times\bR,
\label{eq.T.Gamma}
\end{align}
and the supremum in \eqref{eq.T.def} is attained if and only if the supremum in \eqref{eq.T.Gamma} is attained.
Next, by Lemma \ref{lem:borel.model}.(a),(b), $(y,\bar\gamma,\QQ)\mapsto\QQ$ is a Borel measurable stochastic kernel, and the map $(y,\bar\gamma,\QQ,z)\mapsto(z,y+\rho(y,\bar\gamma,z))$ is Borel measurable, with values in $\XX\times\bR$. Hence, the function $-\Lambda_J$ is lower semianalytic, by \cite[Lemma 7.30(3) and Proposition 7.48]{BS}, and it takes values in $[-\sup J,\infty]$. Since $\Gamma_t$ is a Borel set with non-empty sections $\Gamma_t(x,y)$ (Lemma \ref{lem:borel.model}.(c)), we can apply \cite[Propositions 7.47 and 7.50(b)]{BS} to the function $(x,y,\bar\gamma,\QQ)\mapsto-\Lambda_J(y,\bar\gamma,\QQ)$ on $\Gamma_t$. In view of \eqref{eq.T.Gamma}, this yields the following two properties.
\begin{itemize}
\item[(A)] The function $\cT_tJ$ is upper semianalytic on $\XX\times\bR$, and it is bounded from above by $\sup J$.
\item[(B)] For every $\eps>0$, there exists a universally measurable map $\hat\varphi:\XX\times\bR\rightarrow\Linf\times\cM$ such that, for all $(x,y)\in\XX\times\bR$, we have $\hat\varphi(x,y)\in\Gamma_t(x,y)$ and $\Lambda_J(y,\hat\varphi(x,y))\geq(\cT_tJ)(x,y)-\eps$, and such that $\Lambda_J(y,\hat\varphi(x,y))=(\cT_tJ)(x,y)$ at every $(x,y)$ at which the supremum in \eqref{eq.T.Gamma} is attained.
\end{itemize}
Property (A) shows that the backward recursion
\begin{align}
& W(T,\cdot,\cdot):=\bUp,\qquad W(t,\cdot,\cdot):=\cT_tW(t+1,\cdot,\cdot),\quad t=T-1,\ldots,0,
\label{eq.W.def}
\end{align}
is well defined, and that every $W(t,\cdot,\cdot)$ is upper semianalytic and bounded from above by $c$ (cf.\ \cite[p.~196]{BS}). Notice that \eqref{eq.W.def} is precisely the system \eqref{eq.principal.DPP.0}--\eqref{eq.principal.DPP.1}, with $W$ in place of $V^p$, and that $V^p(T,\cdot,\cdot)=\bUp$ by the definition of $V^p$. Notice also that the right hand sides of \eqref{eq.principal.DPP.1} and \eqref{eq.principal.DPP.2} coincide: the functions $\gamma\in\mathcal{B}_b(\XX)$ satisfying the constraints of the outer supremum in \eqref{eq.principal.DPP.2} are the elements of $\mathcal{G}_t(x,y)$, for which the inner supremum in \eqref{eq.principal.DPP.2} is taken over $\mathcal{K}^{\gamma,t,x}$, and the functions with $\max_{\QQ\in C_t(x)}\langle\gamma,\QQ\rangle<0$ and $y+\gamma(\XX)\subset\bR$, for which it is taken over the empty set and equals $-\infty$. Thus, to prove part (i), it remains to show that $V^p=W$.

\smallskip

\noindent\emph{Step 2: the upper bound.} Fix $t\in\{0,\ldots,T-1\}$, $(x,y)\in\XX\times\bR$ and $(\gamma,K)\in\mathbb{A}(t,x,y)$, and denote $\PP:=\PP^K_{t,x}$ and $Y:=Y^{y,\gamma,t}$. Let $s\in\{t,\ldots,T-1\}$. Since $\gamma_s\in\mathcal{G}_s(X_s,Y_s)$ everywhere and $K_s\in\mathcal{K}^{\gamma_s,s,X_s}$ holds $\PP$-a.s., the definition of $W(s,\cdot,\cdot)=\cT_sW(s+1,\cdot,\cdot)$ yields
\begin{align}
& \int_\XX W\big(s+1,z,Y_s+\gamma_s(z)\big)\,K_s(dz)\leq W(s,X_s,Y_s)\quad\PP\text{-a.s.}
\label{eq.supermart}
\end{align}
Recall that $K_s$ is a Borel measurable stochastic kernel (Lemma \ref{lem:borel.model}.(a)), which is the conditional distribution of $X_{s+1}$ given $(X_t,\ldots,X_s)$ under $\PP$, and that $Y_{s+1}=Y_s+\gamma_s(X_{s+1})$. Then, both sides of \eqref{eq.supermart} are universally measurable functions of $(X_t,\ldots,X_s)$, by \cite[Propositions 7.44 and 7.46]{BS}, and the expectation of the left hand side of \eqref{eq.supermart} under $\PP$ is equal to $\EE^\PP\,W(s+1,X_{s+1},Y_{s+1})$, by \cite[Proposition 7.45]{BS}. Thus, taking the expectations in \eqref{eq.supermart}, for $s=T-1,\ldots,t$, we obtain
\begin{align}
& \EE^{\PP}\,\bUp(X_T,Y_T)=\EE^{\PP}\,W(T,X_T,Y_T)\leq\EE^{\PP}\,W(T-1,X_{T-1},Y_{T-1})\leq\cdots\leq W(t,x,y),
\label{eq.chain}
\end{align}
and all the inequalities in \eqref{eq.chain} are equalities if \eqref{eq.supermart} holds with equality for all $s=t,\ldots,T-1$. As $(\gamma,K)\in\mathbb{A}(t,x,y)$ is arbitrary, we conclude that $V^p\leq W$.

\smallskip

\noindent\emph{Step 3: the lower bound and the optimal control.} Fix $t\in\{0,\ldots,T-1\}$, $(x,y)\in\XX\times\bR$ and $\eps>0$. For $s=t,\ldots,T-1$, let $\hat\varphi_s$ be the map given by property (B) of Step 1, applied at the time $s$ to $J=W(s+1,\cdot,\cdot)$, and let $\sigma_s:\XX\rightarrow\cM$ be a Borel measurable map satisfying $\sigma_s(x')\in C_s(x')$ for all $x'\in\XX$ (it exists by the Kuratowski--Ryll-Nardzewski theorem, \cite[Theorem 18.13]{AB}; see also Lemma \ref{le:le0}). The controls in $\mathbb{A}(t,x,y)$ are bounded and Borel measurable, and they satisfy their constraints everywhere. Therefore, as in \cite[pp.~17--18]{BS}, we replace the maps $\hat\varphi_s$ by Borel measurable maps $\varphi_s=(\bar\gamma_s,\kappa_s):\XX\times\bR\rightarrow\Linf\times\cM$ such that, for some $n_s\in\NN$,
\begin{align}
& \varphi_s(x',y')\in\Gamma_s(x',y'),\quad\|\bar\gamma_s(x',y')\|_{\Linf}\leq n_s,\quad\forall\,(x',y')\in\XX\times\bR,
\label{eq.phi.prop}
\end{align}
and we consider the associated Markovian control $(\gamma,K)$ for the problem started at time $t$, with $X_t=x$:
\begin{align}
& g_s(x',y',z):=\rho\big(y',\bar\gamma_s(x',y'),z\big),\quad (x',y',z)\in\XX\times\bR\times\XX,\nonumber\\
& Y_t:=y,\quad\gamma_s:=g_s(X_s,Y_s,\cdot),\quad K_s:=\kappa_s(X_s,Y_s),\quad Y_{s+1}:=Y_s+\gamma_s(X_{s+1}).
\label{eq.Markov.control.s}
\end{align}
The functions $g_s$ are Borel measurable and satisfy $|g_s|\leq n_s$, by Lemma \ref{lem:borel.model}.(b) and \eqref{eq.phi.prop}, and \eqref{eq.Gamma.def} and \eqref{eq.phi.prop} yield
\begin{align}
& g_s(x',y',\cdot)\in\mathcal{G}_s(x',y'),\qquad\kappa_s(x',y')\in\mathcal{K}^{g_s(x',y',\cdot),s,x'},\qquad\forall\,(x',y')\in\XX\times\bR.
\label{eq.g.kappa.s}
\end{align}
We construct $\varphi_s$ recursively, for $s=t,\ldots,T-1$. Assume that $\varphi_r$ has been constructed for all $r<s$. Then, \eqref{eq.Markov.control.s} defines $\gamma_r$ and $K_r$, for $r<s$, and $Y_s$, which is a Borel measurable function of $(X_t,\ldots,X_s)$, with values in $\bR$ by \eqref{eq.g.kappa.s}. We denote by $\nu_s$ the law of $(X_s,Y_s)$ under $\PP^{K'}_{t,x}$, where $K'$ is any control such that $K'_r=K_r$ for all $r<s$ (e.g., $K'_r:=\sigma_r(X_r)$ for $r\geq s$). By the definition of $\PP^{K'}_{t,x}$, this law does not depend on the choice of $K'$; it is a probability measure on $\XX\times\bR$, and $\nu_t=\delta_{(x,y)}$. There exists a Borel measurable map $\varphi'_s=(\bar\gamma'_s,\kappa'_s):\XX\times\bR\rightarrow\Linf\times\cM$ which coincides with $\hat\varphi_s$ $\nu_s$-a.e. (see fact (F) in \cite[p.~17]{BS}). The set $G_s:=\{(x',y')\in\XX\times\bR:\,\varphi'_s(x',y')\in\Gamma_s(x',y')\}$ is Borel, by Lemma \ref{lem:borel.model}.(c), and $\nu_s(G_s)=1$.

Next, we choose $n_s$. Let $\gamma'_r:=\gamma_r$ and $K'_r:=K_r$ for $r<s$, and let $\gamma'_r:=0$ and $K'_r:=\sigma_r(X_r)$ for $r\geq s$. By \eqref{eq.phi.prop} and \eqref{eq.g.kappa.s}, we have $(\gamma',K')\in\mathbb{A}(t,x,y)$ and $Y^{y,\gamma',t}_r=Y_s$ for all $r\geq s$, where $Y_s$ is bounded. We denote $R_s(x',y'):=\Lambda_{W(s+1,\cdot,\cdot)}\big(y',0,\sigma_s(x')\big)$, which is a universally measurable function of $(x',y')\in\XX\times\bR$, with values in $[-\infty,0]$ (recall that $W\leq c\leq0$). Then, the last assumption of the proposition (with $\zeta:=Y_s$) and \eqref{eq.chain}, applied to $(\gamma',K')$, yield
\begin{align*}
& -\infty<\EE^{\PP^{K'}_{t,x}}\,\bUp(X_T,Y_s)\leq\EE^{\PP^{K'}_{t,x}}\,W(s+1,X_{s+1},Y_s)=\int_{\XX\times\bR}R_s\,d\nu_s,
\end{align*}
where the last equality is obtained as in Step 2 (recall that $\rho(y',0,\cdot)=0$). The sets $\{\|\bar\gamma'_s\|_{\Linf}>n\}\subset\XX\times\bR$ are Borel (see the proof of Lemma \ref{lem:borel.model}.(b)), and they decrease to the empty set as $n\rightarrow\infty$. Hence, as $R_s$ is $\nu_s$-integrable, there exists $n_s\in\NN$ such that
\begin{align*}
& \int_{\{\|\bar\gamma'_s\|_{\Linf}>n_s\}}R_s\,d\nu_s\geq-\eps.
\end{align*}
We denote $H_s:=\{(x',y')\in G_s:\,\|\bar\gamma'_s(x',y')\|_{\Linf}\leq n_s\}$, and we define $\varphi_s:=\varphi'_s$ on $H_s$, and $\varphi_s(x',y'):=(0,\sigma_s(x'))$ for $(x',y')\notin H_s$. Then, \eqref{eq.phi.prop} holds, by Lemma \ref{lem:borel.model}.(c), and $\varphi_s=\hat\varphi_s$ holds $\nu_s$-a.e. on $H_s$.

By \eqref{eq.phi.prop} and \eqref{eq.g.kappa.s}, the control $(\gamma,K)$ constructed above satisfies $(\gamma,K)\in\mathbb{A}(t,x,y)$ and $Y=Y^{y,\gamma,t}$. We denote $\PP:=\PP^K_{t,x}$ and let $s\in\{t,\ldots,T-1\}$. By the definition of $\nu_s$, it is the law of $(X_s,Y_s)$ under $\PP$; hence, $\varphi_s(X_s,Y_s)=\hat\varphi_s(X_s,Y_s)$ holds $\PP$-a.s. on the event $\{(X_s,Y_s)\in H_s\}$. Then, the definition of $\Lambda_J$ and property (B) of Step 1 yield that, on this event,
\begin{align}
& \int_\XX W\big(s+1,z,Y_s+\gamma_s(z)\big)\,K_s(dz)=\Lambda_{W(s+1,\cdot,\cdot)}\big(Y_s,\varphi_s(X_s,Y_s)\big)\geq W(s,X_s,Y_s)-\eps\quad\PP\text{-a.s.},
\label{eq.eps.path}
\end{align}
and the inequality in \eqref{eq.eps.path} is an equality provided the supremum in \eqref{eq.T.def}, with $J=W(s+1,\cdot,\cdot)$ and with $s$ in place of $t$, is attained at every point of $\XX\times\bR$. On the complement of this event, the left hand side of \eqref{eq.eps.path} is equal to $R_s(X_s,Y_s)$. Taking the expectations, as in Step 2, and using $W\leq0$, $\nu_s(G_s)=1$ and the choice of $n_s$, we obtain $\EE^\PP\,W(s+1,X_{s+1},Y_{s+1})\geq\EE^\PP\,W(s,X_s,Y_s)-2\eps$ for $s=t,\ldots,T-1$, and, in turn,
\begin{align*}
& V^p(t,x,y)\geq\EE^\PP\,\bUp(X_T,Y_T)=\EE^\PP\,W(T,X_T,Y_T)\geq W(t,x,y)-2\,(T-t)\,\eps.
\end{align*}
As $\eps>0$ is arbitrary, we conclude that $V^p\geq W$. Together with Steps 1 and 2, this proves part (i).

To prove part (ii), we apply the above construction with $t=0$, $x=X_0$ and the given $y$, and with $n_s:=\infty$ for all $s$, so that $H_s=G_s$. It yields the Borel measurable functions $g_s$ and $\kappa_s$ satisfying \eqref{eq.g.kappa.adm} (see \eqref{eq.g.kappa.s}), and the control \eqref{eq.Markov.control.s}, which is the control \eqref{eq.Markov.control}. Since $W=V^p$, the assumption of part (ii) means that the supremum in \eqref{eq.T.def}, with $J=W(s+1,\cdot,\cdot)$ and with $s$ in place of $t$, is attained at every point of $\XX\times\bR$, for all $s=0,\ldots,T-1$. Hence, \eqref{eq.eps.path} holds with equality, $\PP$-a.s., i.e., $\PP$-a.s., the pair $(\gamma_s,K_s)$ attains the supremum in \eqref{eq.principal.DPP.1} with $(s,X_s,Y_s)$ in place of $(t,x,y)$. If $\gamma$ is bounded, then $(\gamma,K)\in\mathbb{A}(0,X_0,y)=\mathbb{A}(y)$, \eqref{eq.supermart} holds with equality for all $s$, and Step 2 yields $\EE^\PP\,\bUp(X_T,Y_T)=W(0,X_0,y)=V^p(0,X_0,y)$, i.e., $(\gamma,K)$ is optimal for the problem \eqref{eq.thm.main.opt}. Similarly, if Borel measurable functions $g_s$ and $\kappa_s$ satisfy \eqref{eq.g.kappa.adm} and attain the suprema in \eqref{eq.principal.DPP.1}, as in the last statement of part (ii), then the associated control \eqref{eq.Markov.control} satisfies \eqref{eq.supermart} with equality for all $s$ (recall that $W=V^p$), and Step 2 yields its optimality, provided $\gamma$ is bounded. Finally, assume that, for all $t$ and $x$, the union of the supports of all measures in $C_t(x)$ is a finite set. Then, by induction over $s$, the measure $\nu_s$ is concentrated on a finite set, and we can choose $n_s\in\NN$ such that $\nu_s(H_s)=1$. With this choice, the above arguments apply without changes, and $\gamma$ is bounded, as $|g_s|\leq n_s$.
\qed

\subsection{Proof of Proposition \ref{prop:attain}}
\label{subse:appendixA.pf2}

As shown at the beginning of the proof of Proposition \ref{thm:DPP}, replacing $\bUp$ by $\bUp-\bar\ell$ changes $V^p$ into $V^p-\bar\ell$ and does not affect the attainment of the suprema in \eqref{eq.principal.DPP.1}--\eqref{eq.principal.DPP.2}. Hence, we assume, without loss of generality, that $\bar\ell\equiv0$.
We denote by $\mathcal{J}$ the set of all functions $J:\XX\times\bR\rightarrow[-\infty,\infty)$ which are bounded from above and such that, for every $z\in\XX$, the function $J(z,\cdot)$ is upper semicontinuous on $\bR$ and, if $\overline{r}\notin\bR$, satisfies $J(z,y)\rightarrow-\infty$ as $y\uparrow\overline{r}$. We fix $t\in\{0,\ldots,T-1\}$, $x\in\XX$ and $J\in\mathcal{J}$, and we denote $C:=C_t(x)$, $S:=S_t(x)$, $c:=\max(\sup J,0)$ and $\eps:=\min\{\QQ(\{z\}):\,\QQ\in C,\,z\in S\}$. We have $\eps>0$, since $C$ is compact and since, for $z\in S$, the function $\QQ\mapsto\QQ(\{z\})$ is continuous (by Assumption \ref{ass:cont}) and strictly positive on $C$. Notice also that $\langle\gamma,\QQ\rangle=\sum_{z\in S}\gamma(z)\,\QQ(\{z\})$, for all $\gamma\in\mathcal{B}_b(\XX)$ and $\QQ\in C$. We say that a pair $(\gamma,\QQ)$ is feasible at $y\in\bR$ if $\gamma\in\mathcal{G}_t(x,y)$ and $\QQ\in\mathcal{K}^{\gamma,t,x}$, i.e., if $\gamma\in\mathcal{B}_b(\XX)$, $\QQ\in C$, $\langle\gamma,\QQ'\rangle\leq0=\langle\gamma,\QQ\rangle$ for all $\QQ'\in C$, and $y+\gamma(z)\in\bR$ for all $z\in\XX$. For such a pair, we denote
\begin{align*}
& F(y,\gamma,\QQ):=\sum_{z\in S}\QQ(\{z\})\,J\big(z,y+\gamma(z)\big),
\end{align*}
and we denote by $(\cT_tJ)(x,y)$ the supremum of $F(y,\gamma,\QQ)$ over all pairs $(\gamma,\QQ)$ that are feasible at $y$. Since $\QQ(S)=1$ for all $\QQ\in C$, the number $F(y,\gamma,\QQ)$ is the integral appearing in \eqref{eq.T.def}, so that this definition of $\cT_tJ$ is consistent with \eqref{eq.T.def} (where $J$ is upper semianalytic).

\smallskip

\noindent\emph{Step 1.} We claim that, if $y_n\rightarrow y$ in $\bR$ and if $(\gamma_n,\QQ_n)$ is feasible at $y_n$, for every $n$, with $\inf_nF(y_n,\gamma_n,\QQ_n)>-\infty$, then there exists a pair $(\gamma,\QQ)$ which is feasible at $y$ and satisfies $F(y,\gamma,\QQ)\geq\limsup_nF(y_n,\gamma_n,\QQ_n)$.

To prove this claim, we pass to a subsequence along which $F(y_n,\gamma_n,\QQ_n)$ converges to its upper limit. The values of $\gamma_n$ outside of $S$ affect neither $F(y_n,\gamma_n,\QQ_n)$ nor $\langle\gamma_n,\QQ'\rangle$, for $\QQ'\in C$; hence, as $y_n\in\bR$, we may assume that $\gamma_n=0$ outside of $S$. Let $z_n\in S$ be such that $m_n:=\gamma_n(z_n)=\max_{z\in S}\gamma_n(z)$. Since $\langle\gamma_n,\QQ_n\rangle=0$, we have $m_n\geq0$ and $\QQ_n(\{z\})\,\gamma_n(z)\geq-m_n$, for all $z\in S$. Using also $J\leq c$ and $\QQ_n(\{z\})\geq\eps$, we obtain
\begin{align}
& -m_n/\eps\leq\gamma_n(z)\leq m_n,\quad z\in S,\qquad\qquad F(y_n,\gamma_n,\QQ_n)\leq c+\QQ_n(\{z_n\})\,J(z_n,y_n+m_n).
\label{eq.att.bd}
\end{align}
If $\overline{r}\notin\bR$, then $b:=\sup_n(y_n+m_n)<\overline{r}$: otherwise, $y_n+m_n\rightarrow\overline{r}$ along a subsequence, and the right hand side of the second inequality in \eqref{eq.att.bd} tends to $-\infty$ along this subsequence, by the definition of $\mathcal{J}$ (recall that $z_n\in S$, that $S$ is finite and that $\QQ_n(\{z_n\})\geq\eps$), which contradicts our assumption. Hence, in all cases (recall that $y_n+m_n\leq\overline{r}$ if $\overline{r}\in\bR$), the sequence $(m_n)$ is bounded, and so is $(\gamma_n)$, by \eqref{eq.att.bd}. As $C$ is compact, passing to a further subsequence, we obtain $\gamma_n\rightarrow\gamma$ pointwise, where $\gamma\in\mathcal{B}_b(\XX)$ vanishes outside of $S$, and $\QQ_n\rightarrow\QQ\in C$, so that $\QQ_n(\{z\})\rightarrow\QQ(\{z\})$ for all $z\in S$. Then, $\langle\gamma,\QQ'\rangle=\lim_n\langle\gamma_n,\QQ'\rangle\leq0$ for all $\QQ'\in C$, and $\langle\gamma,\QQ\rangle=\lim_n\langle\gamma_n,\QQ_n\rangle=0$. Moreover, for $z\in S$, the number $y+\gamma(z)$ is the limit of $y_n+\gamma_n(z)\in\bR$, and it does not exceed $b<\overline{r}$ if $\overline{r}\notin\bR$; hence, by (b), $y+\gamma(z)\in\bR$. For $z\notin S$, we have $y+\gamma(z)=y\in\bR$. Thus, $(\gamma,\QQ)$ is feasible at $y$. Finally, for $z\in S$, the upper semicontinuity of $J(z,\cdot)$ and the convergence $\QQ_n(\{z\})\rightarrow\QQ(\{z\})>0$ yield $\limsup_n\QQ_n(\{z\})\,J(z,y_n+\gamma_n(z))\leq\QQ(\{z\})\,J(z,y+\gamma(z))$, and summing up these inequalities over $z\in S$ proves the claim.

\smallskip

\noindent\emph{Step 2.} We deduce the following properties of $\cT_tJ$.
(i) \emph{The supremum $(\cT_tJ)(x,y)$ is attained, for every $y\in\bR$.} Indeed, the pair $(0,\QQ)$ is feasible at $y$, for any $\QQ\in C$. If $(\cT_tJ)(x,y)=-\infty$, then every feasible pair attains the supremum; otherwise, it suffices to apply Step 1 to $y_n:=y$ and to a maximizing sequence $(\gamma_n,\QQ_n)$.
(ii) \emph{The function $(\cT_tJ)(x,\cdot)$ is upper semicontinuous on $\bR$.} Indeed, if $y_n\rightarrow y$ in $\bR$ and $(\cT_tJ)(x,y_n)\rightarrow L>-\infty$, then, by (i), there exist $(\gamma_n,\QQ_n)$ feasible at $y_n$ with $F(y_n,\gamma_n,\QQ_n)=(\cT_tJ)(x,y_n)$, and Step 1 yields $(\cT_tJ)(x,y)\geq L$.
(iii) \emph{If $\overline{r}\notin\bR$, then $(\cT_tJ)(x,y)\rightarrow-\infty$ as $y\uparrow\overline{r}$.} Indeed, by the definition of $\mathcal{J}$, the function $\phi(y):=\max_{z\in S}\sup\{J(z,y'):\,y'\in\bR,\,y'\geq y\}$ tends to $-\infty$ as $y\uparrow\overline{r}$. If $(\gamma,\QQ)$ is feasible at $y$, then $\langle\gamma,\QQ\rangle=0$ yields $z\in S$ with $\gamma(z)\geq0$, and, as in \eqref{eq.att.bd}, we obtain $F(y,\gamma,\QQ)\leq c+\QQ(\{z\})\,J(z,y+\gamma(z))\leq c+\eps\,\phi(y)$, whenever $\phi(y)\leq0$. Hence, $(\cT_tJ)(x,y)\leq c+\eps\,\phi(y)$ for all $y$ close to $\overline{r}$.

\noindent Since $x\in\XX$ is arbitrary and $\cT_tJ\leq\sup J$, the properties (ii) and (iii) show that $\cT_tJ\in\mathcal{J}$.

\smallskip

\noindent\emph{Step 3.} By (a), for all $t$, $x$ and $K$, the process $(X_s)_{s=t}^T$ takes values in a finite set, $\PP^K_{t,x}$-a.s.; hence, the last assumption of Proposition \ref{thm:DPP} is satisfied. By (c) and Assumption \ref{ass:DPP}, we have $V^p(T,\cdot,\cdot)=\bUp\in\mathcal{J}$, and, by Proposition \ref{thm:DPP}.(i), $V^p(t,\cdot,\cdot)=\cT_tV^p(t+1,\cdot,\cdot)$ for $t=0,\ldots,T-1$. Hence, Step 2 and the backward induction over $t$ show that $V^p(t,\cdot,\cdot)\in\mathcal{J}$ for all $t$, and that the supremum in \eqref{eq.principal.DPP.1}, which defines $(\cT_tV^p(t+1,\cdot,\cdot))(x,y)$, is attained for all $t$ and $(x,y)$.
\qed

\section{Appendix B}
\subsection{Proof of Proposition \ref{thm:multidim.comparison}}
\label{app:multidim.comparison.proof}

Recall the constants $\lambda$ and $\Lambda$, fixed in the proof of
Lemma~\ref{lem:multidim.growth}, and the sets
$\mathcal J(x,Z)$ of Section~\ref{subse:multidim.hamiltonian.continuity}.
Every $(\beta,A)\in\mathcal J(x,Z)$ satisfies
$|\beta|\le\|\mu\|_\infty$ and $\lambda I_d\le A\le\Lambda I_d$.
For such $(\beta,A)$, define
\begin{equation}\label{eq.multidim.L.def}
S_Z(A):=\begin{pmatrix}I_d\\ Z^\top\end{pmatrix}A^{1/2},
\qquad
L_{\beta,A,Z}(M,\pi):=\beta^\top\pi_x+
\tfrac12\mathrm{Tr}\bigl[S_Z(A)^\top M S_Z(A)\bigr].
\end{equation}
Expanding the trace in this expression gives
\[
\bar{\mathcal H}(M,\pi,x)=
\sup_{\substack{Z\in\RR^d\\(\beta,A)\in\mathcal J(x,Z)}}
L_{\beta,A,Z}(M,\pi).
\]

\smallskip

\noindent\emph{Step 1. The normalized generator.}
The diffusion coefficient $S_Z(A)$ grows linearly in $Z$. To obtain
estimates uniform in $Z$, we normalize the entire controlled expression,
including the time derivative. For $x\in\RR^d$, $\tau\in\RR$,
$\pi\in\RR^{d+1}$ and $M\in\mathbb S^{d+1}$, set
\begin{equation}\label{eq.multidim.normalized.generator}
F(x,\tau,\pi,M):=
\sup_{\substack{Z\in\RR^d\\(\beta,A)\in\mathcal J(x,Z)}}
\frac{\tau+L_{\beta,A,Z}(M,\pi)}{1+|Z|^2},
\end{equation}
and consider the equation
\begin{equation}\label{eq.multidim.normalized.hjb}
F(x,\partial_t V,\nabla V,\nabla^2 V)=0
\qquad\text{on }\mathcal D_0.
\end{equation}
Steps~2--5 prove the first assertion of the proposition and the properties
of $F$ needed for the comparison argument. Steps~6 and~7 prove
parts~(i) and~(ii).

\smallskip

\noindent\emph{Step 2. Matching of the coefficients.}
Fix a compact $K\subset\RR^d$, $x,x'\in K$ and $Z\in\RR^d$. By
\eqref{eq.multidim.lipschitz.projected}, each
$(\beta,A)\in\mathcal J(x,Z)$ admits a pair
$(\beta',A')\in\mathcal J(x',Z)$ with
\[
|\beta-\beta'|+\|A-A'\|_F\le L_K|x-x'|.
\]
For $D=A^{1/2}-(A')^{1/2}$, the identity
$A-A'=A^{1/2}D+D(A')^{1/2}$ and the Frobenius inner product with
$D$ yield $2\sqrt{\lambda}\|D\|_F\le\|A-A'\|_F$. In particular,
\begin{equation}\label{eq.multidim.comparison.diffusion}
\|S_Z(A)-S_Z(A')\|_F^2\le C_K(1+|Z|^2)|x-x'|^2,
\qquad
\|S_Z(A)\|_F^2\le\Lambda(d+|Z|^2).
\end{equation}

\smallskip

\noindent\emph{Step 3. Regularity of the Hamiltonian.}
For fixed $Z$, the supremum of $L_{\beta,A,Z}(M,\pi)$ over
$\mathcal J(x,Z)$ is locally Lipschitz in $(M,\pi,x)$ by the
estimates of Step~2, uniformly for $Z$ in bounded sets.
Taking the supremum over $Z$ gives lower semicontinuity of
$\bar{\mathcal H}$. On any compact subset of $\mathcal O_-$,
boundedness and ellipticity give
\[
L_{\beta,A,Z}(M,\pi)\le C+C|Z|-c|Z|^2
\]
for some $c>0$. The choice $Z=0$ gives a uniform lower bound on
the supremum. We may thus restrict $Z$ to a fixed ball on this
compact set, which proves local Lipschitz continuity and
\eqref{eq.multidim.hamiltonian.envelopes.equal}.
If $M_{yy}>0$, the quadratic term is bounded below by
$\lambda M_{yy}|Z|^2/2$, while the remaining terms grow at most
linearly in $|Z|$. Hence $\bar{\mathcal H}=+\infty$ there. Approaching
$M_{yy}=0$ from above gives the assertion about $\bar{\mathcal H}^{*}$.
This proves the first assertion of the proposition.

\smallskip

\noindent\emph{Step 4. Properties of $F$.}
We claim that $F$ is finite and locally Lipschitz in all its variables,
that it is convex in $(\tau,\pi,M)$ and nondecreasing in $\tau$ and $M$,
and that, for every $(x,\tau,\pi,M)$,
\begin{align}
F(x,\tau,\pi,M)\ge0
&\ \Longleftrightarrow\
\tau+\bar{\mathcal H}^{*}(M,\pi,x)\ge0,
\label{eq.multidim.normalized.sub}\\
F(x,\tau,\pi,M)\le0
&\ \Longleftrightarrow\
\tau+\bar{\mathcal H}_{*}(M,\pi,x)\le0.
\label{eq.multidim.normalized.super}
\end{align}
In particular, the relaxed viscosity subsolutions and supersolutions of
\eqref{eq.ex.multidim.targetHJB} coincide with those of
\eqref{eq.multidim.normalized.hjb}.

To prove the claim, let $K$, $x$, $x'$, $Z$ and the matched pairs be as
in Step~2.
The bounds in \eqref{eq.multidim.comparison.diffusion} and the
matching of the drifts imply
\begin{align*}
&\frac{\big|(\tau+L_{\beta,A,Z}(M,\pi))
       -(\tau'+L_{\beta',A',Z}(M',\pi'))\big|}{1+|Z|^2}\\
&\qquad\le C_K\bigl(|\tau-\tau'|+|\pi-\pi'|+\|M-M'\|_F
          +(|\pi|+\|M\|_F)|x-x'|\bigr).
\end{align*}
Taking suprema and interchanging the two points proves the claimed
regularity. Convexity and monotonicity follow from
\eqref{eq.multidim.normalized.generator}.
Since the denominator is positive, $F\le0$ precisely when every
numerator is nonpositive. This proves
\eqref{eq.multidim.normalized.super} by Step~3.

For $M_{yy}<0$, the quotients are bounded above by a strictly
negative constant for all sufficiently large $|Z|$. On the remaining
ball the denominator is bounded above and below by positive constants.
Thus $F\ge0$ is equivalent to $\tau+\bar{\mathcal H}\ge0$ there.
For $M_{yy}\ge0$, the quotients are bounded below by
$-C(1+|Z|)/(1+|Z|^2)$, so $F\ge0$. By Step~3 the relaxed subsolution
inequality is automatic in this case as well. This proves
\eqref{eq.multidim.normalized.sub}, including the case $M_{yy}=0$.

\smallskip

\noindent\emph{Step 5. The estimate for comparison.}
We claim that, for every compact $K\subset\RR^d$, there exists
$C_K<\infty$ with the following property. Let $x,x'\in K$, $\alpha>0$,
$\pi_x=\alpha(x-x')$ and $M,N\in\mathbb S^{d+1}$ satisfy
\begin{equation}\label{eq.multidim.comparison.matrix}
\begin{pmatrix}M&0\\0&-N\end{pmatrix}
\le 3\alpha\begin{pmatrix}I&-I\\-I&I\end{pmatrix},
\qquad I=I_{d+1}.
\end{equation}
Then, uniformly in $\tau$ and $\pi_y$,
\begin{equation}\label{eq.multidim.comparison.estimate}
F(x,\tau,\pi,M)-F(x',\tau,\pi,N)
\le C_K\alpha|x-x'|^2.
\end{equation}
Indeed, test \eqref{eq.multidim.comparison.matrix} on the corresponding
columns of $S_Z(A)$ and $S_Z(A')$ and sum over the columns. For
each pair matched as in Step~2 we obtain
\begin{align*}
\frac{L_{\beta,A,Z}(M,\pi)-L_{\beta',A',Z}(N,\pi)}{1+|Z|^2}
&\le
\frac{(\beta-\beta')^\top\pi_x
 +\tfrac32\alpha\|S_Z(A)-S_Z(A')\|_F^2}{1+|Z|^2}\\
&\le C_K\alpha|x-x'|^2.
\end{align*}
The time derivatives cancel since both controls use the same $Z$.
Taking the supremum at $x$ proves \eqref{eq.multidim.comparison.estimate}.

\smallskip

\noindent\emph{Step 6. Comparison: proof of part~(i).}
In this step and the next, we work with
\eqref{eq.multidim.normalized.hjb}, which is justified by Step~4. We use
the convention $F\ge0$ at upper tests and $F\le0$ at lower tests, with
contacts relative to $\mathcal D_0$ at $t=0$.

Replacing $g$ by $g+C_a$ and $C_b$ by $C_b+C_a$, we may assume
$C_a=0$. Since $g$ is concave and nonaffine, it admits two supporting
lines with distinct slopes. Taking their minimum gives an affine
function $\ell$ and a constant $c>0$ such that
\begin{equation}\label{eq.multidim.comparison.envelope}
g(y)\le\ell(y)-2c\sqrt{1+y^2},\qquad y\in\RR.
\end{equation}
Indeed, take the slope of $\ell$ to be the average of the two slopes,
choose $4c$ smaller than their absolute difference and enlarge the
intercept. Define
\[
\Phi(t,x,y):=\ell(y)-c\sqrt{1+y^2}
                  +e^{k(T-t)}(1+|x|^4).
\]
We have $\Phi\ge g$, $\nabla^2_{xy}\Phi=0$ and
$\partial_{yy}\Phi=-c(1+y^2)^{-3/2}$. Boundedness of the coefficients
gives an upper bound $C e^{k(T-t)}(1+|x|^4)$ for the terms involving
only spatial derivatives in $x$, with $C$ independent of $k$.
Choosing $k\ge C+1$, we obtain, for every $Z$ and
$(\beta,A)\in\mathcal J(x,Z)$,
\begin{equation}\label{eq.multidim.comparison.strict}
\partial_t\Phi+L_{\beta,A,Z}(\nabla^2\Phi,\nabla\Phi)
\le -1-\frac{c\lambda}{2(1+y^2)^{3/2}}|Z|^2.
\end{equation}

For $\delta\in(0,1)$, set $b_\delta=(1-\delta)b+\delta\Phi$.
If $\psi$ touches $b_\delta$ from below, then
$(\psi-\delta\Phi)/(1-\delta)$ touches $b$ from below at the same
point. Applying the supersolution inequality for each triple and
using \eqref{eq.multidim.comparison.strict} gives, for $|y|\le R$,
\begin{equation}\label{eq.multidim.comparison.margin}
F(x,\partial_t\psi,\nabla\psi,\nabla^2\psi)
\le-\delta m_R,\qquad
m_R:=\min\left\{1,\frac{c\lambda}{2(1+R^2)^{3/2}}\right\}>0 .
\end{equation}
Since $\Phi\ge g\ge a$, the terminal ordering $a(T,\cdot)\le b(T,\cdot)$
implies $a(T,\cdot)\le b_\delta(T,\cdot)$. Moreover,
\[
a-b_\delta\le(1-\delta)C_b(1+|x|^2)
 -\delta\bigl(c\sqrt{1+y^2}+1+|x|^4\bigr).
\]
If $\sup_{\mathcal D}(a-b_\delta)>0$, choose $R$ so large that
$a-b_\delta<0$ whenever $|(x,y)|\ge R$. Write
$Q_R=[0,T]\times\overline B_R(0)$, where the ball is in $\RR^{d+1}$.
For $\alpha>0$, choose a maximizer $(q_\alpha,q'_\alpha)$ of
\[
a(q)-b_\delta(q')-\frac{\alpha}{2}|q-q'|^2
\qquad\text{on }Q_R\times Q_R .
\]
Comparison with diagonal points, compactness and semicontinuity give
$\alpha|q_\alpha-q'_\alpha|^2\to0$ as $\alpha\to\infty$.
Every limit point is of the form $(\widehat q,\widehat q)$, where
$\widehat q$ maximizes $a-b_\delta$ and this maximum is positive.
Consequently both points have time coordinates less than $T$ and
spatial coordinates in $B_R(0)$ for all sufficiently large $\alpha$.

Apply the theorem of sums in the variables $q=(t,x,y)$ and
$q'=(t',x',y')$, using relative jets if either time is zero.%
\footnote{See \cite[Theorem~3.2]{CIL}. For Perron's method see
\cite[Section~4]{CIL}.}
The closed superjet of $a$ and the closed subjet of $b_\delta$
so obtained have the same first derivative
$(\tau,\pi)=\alpha(q_\alpha-q'_\alpha)$. The spatial blocks
$M,N$ of their second derivatives satisfy
\eqref{eq.multidim.comparison.matrix}. By continuity of $F$, the
viscosity inequalities hold on these closed jets. Writing $x,x'$
for the $x$-coordinates of the maximizers, we obtain from
\eqref{eq.multidim.comparison.margin} and
\eqref{eq.multidim.comparison.estimate} that
\[
0<\delta m_R
\le F(x,\tau,\pi,M)-F(x',\tau,\pi,N)
\le C_R\alpha|x-x'|^2\longrightarrow0.
\]
This contradiction proves $a\le b_\delta$. Letting
$\delta\downarrow0$ gives \eqref{eq.multidim.comparison}.

\smallskip

\noindent\emph{Step 7. Solvability: proof of part~(ii).}
Uniqueness follows from part~(i). For existence, we first construct
global barriers. Write $s=T-t$, and let $C\ge0$ be a constant $C_w$
for which $w=\bUp$ satisfies the bounds in the definition of
$\mathfrak G_g$. For $C_0\ge C$ and $k$ large,
\[
\underline w(t,x,y):=g(y)-C_0e^{ks}(1+|x|^2),
\qquad \overline w(t,x,y):=g(y)+C
\]
are a subsolution and a supersolution, respectively. Indeed, for
$\underline w$ restrict an upper test to fixed $y$ and use $Z=0$.
The choice $k(1+|x|^2)\ge 2\|\mu\|_\infty|x|+d\Lambda$ suffices.
For $\overline w$, a supporting line of $g+C$ at the contact point
dominates the lower test with equality there. The line is independent
of $(t,x)$ and has zero Hessian, giving the supersolution inequality.
By the choice of $C$,
$\underline w(T,\cdot)\le\bUp\le\overline w(T,\cdot)$.

Fix $(x_0,y_0)$, put $h_0=\bUp(x_0,y_0)$ and let $\varepsilon>0$.
For a lower barrier, consider on the closed unit ball about $(x_0,y_0)$
the function
\[
h_0-\varepsilon-K\bigl(|x-x_0|^2+|y-y_0|^2\bigr)-Bs .
\]
By continuity we can choose $K>0$ so that its terminal value lies
below $\bUp$ and the function lies strictly below $\underline w$
on the lateral boundary for all $B\ge0$. Then take $B$ large
enough to give the subsolution inequality with $Z=0$ on the ball.
Taking the maximum with $\underline w$ inside the ball and using
$\underline w$ outside gives a global subsolution $w^-$.
It differs from $\underline w$ only on a compact set. Hence part~(i)
applies to $w^-$ and $\overline w$, giving $w^-\le\overline w$
and $w^-\in\mathfrak G_g$.

For an upper barrier let $\ell_0$ be a supporting line of
$\bUp(x_0,\cdot)$ at $y_0$ and take $\ell,c$ from
\eqref{eq.multidim.comparison.envelope} for the original $g$.
For $\ell_\theta=(1-\theta)\ell_0+\theta(\ell+C)$, $0<\theta<1$,
we have
\[
\ell_\theta\ge\bUp(x_0,\cdot),\qquad
\ell_\theta(y)-g(y)\ge
2\theta c\sqrt{1+y^2}-(1-\theta)C(1+|x_0|^2).
\]
Choose $\theta$ small enough that $\ell_\theta(y_0)\le h_0+\varepsilon$.
Outside a compact interval in $y$, $\ell_\theta$ dominates $g+C$.
On that interval, continuity gives
$\bUp(x,y)\le\ell_\theta(y)+\varepsilon$ uniformly for $x$ near
$x_0$. Using $\bUp\le g+C$ for the remaining $x$, we obtain $K>0$
such that
\begin{equation}\label{eq.multidim.terminal.affine}
\bUp(x,y)\le\ell_\theta(y)+\varepsilon+K|x-x_0|^2
\qquad\text{for all }(x,y).
\end{equation}
Choose $D,k>0$ such that
$D+k|x-x_0|^2\ge 2\|\mu\|_\infty|x-x_0|+d\Lambda$ for all $x$.
Then
\[
w^+(t,x,y):=\ell_\theta(y)+\varepsilon
              +K e^{ks}\bigl(|x-x_0|^2+D s\bigr)
\]
satisfies the supersolution inequality for each triple and dominates
$\bUp$ at $T$. The bound on $\ell_\theta-g$ gives $w^+\ge g-C'$
for a constant $C'$, as required in part~(i).

Let $W$ be the pointwise supremum of all upper semicontinuous subsolutions
in $\mathfrak G_g$ with terminal value at most $\bUp$. This family
contains $\underline w$ and $w^-$. Comparison with $w^+$ and $\overline w$
bounds $W$ from above. Thus the semicontinuous envelopes
$W^*$ and $W_*$ belong to $\mathfrak G_g$, and
\[
h_0-\varepsilon\le W_*(T,x_0,y_0)
\le W^*(T,x_0,y_0)\le h_0+2\varepsilon .
\]
Letting $\varepsilon\downarrow0$ gives the terminal equality.
By stability of subsolutions for the continuous equation
\eqref{eq.multidim.normalized.hjb}, $W^*$ is a subsolution.
It belongs to the defining family, so $W=W^*$.

If a lower test of $W_*$ violated the supersolution inequality,
we could make the contact strict and lift the test slightly on a
small relative ball disjoint from $\{t=T\}$. By continuity of $F$
the lifted test remains a strict subsolution there. It lies below
$W_*$ near the spherical boundary and exceeds $W$ somewhere in
the ball by the definition of $W_*$. Taking its maximum with $W$
inside the ball and leaving $W$ unchanged outside produces a larger
subsolution. Since the change is bounded and local, the new function
still belongs to $\mathfrak G_g$. This contradicts
maximality. Hence $W_*$ is a supersolution. Applying part~(i) to $W^*$ and
$W_*$ proves $W^*=W_*$, and $V:=W$ is the required solution.
\qed

\subsection{Proof of Proposition \ref{thm:multidim.smooth.construction}}
\label{app:multidim.smooth.construction.proof}

Throughout the proof, $\varepsilon\in(0,1]$ and
$T_\varepsilon:=T+\varepsilon^2$. By
Assumption~\ref{ass:multidim.growth}.\textup{(a)}, $\bUp\in\mathfrak G_g$,
and we fix a constant $C_g$ for which $w=\bUp$ satisfies the bounds in
the definition of $\mathfrak G_g$ with $C_w=C_g$. By
Assumption~\ref{ass:multidim.growth} and
Proposition~\ref{thm:multidim.comparison}.\textup{(ii)}, the unique
continuous viscosity solution $V\in\mathfrak G_g$ is well defined.
It remains to construct the functions $W_n$.

\emph{Step 1. The shaken equations.}
For $x,Z\in\RR^d$, set
\[
\mathcal J^\varepsilon(x,Z):=
\overline{\bigcup_{|e|\le\varepsilon}\mathcal J(x+e,Z)}.
\]
These sets are nonempty and compact, every
$(\beta,A)\in\mathcal J^\varepsilon(x,Z)$ satisfies
$|\beta|\le\|\mu\|_\infty$ and $\lambda I_d\le A\le\Lambda I_d$, and
\begin{equation}\label{eq.multidim.construction.inclusion}
\mathcal J(x_0,Z)\subset\mathcal J^\varepsilon(x,Z)
\qquad\text{whenever }|x-x_0|\le\varepsilon.
\end{equation}
Moreover, for a compact $K\subset\RR^d$, let $K_1$ be the closed unit
neighborhood of $K$. Applying \eqref{eq.multidim.lipschitz.projected}
on $K_1$ to the points $x+e$ and $x'+e$, and then taking the union over
$|e|\le\varepsilon$ and the closure, we obtain
\begin{equation}\label{eq.multidim.construction.lipschitz}
d_H\bigl(\mathcal J^\varepsilon(x,Z),\mathcal J^\varepsilon(x',Z)\bigr)
\le L_{K_1}|x-x'|,\qquad x,x'\in K,\ Z\in\RR^d.
\end{equation}
We denote by $\bar{\mathcal H}^\varepsilon$ and $F^\varepsilon$ the
functions defined as $\bar{\mathcal H}$ and $F$, with
$\mathcal J^\varepsilon$ in place of $\mathcal J$. Since
$L_{\beta,A,Z}(M,\pi)$, defined in \eqref{eq.multidim.L.def}, is continuous
in $(\beta,A)$, we have
\begin{equation}\label{eq.multidim.construction.sup}
\bar{\mathcal H}^\varepsilon(M,\pi,x)
=\sup_{|e|\le\varepsilon}\bar{\mathcal H}(M,\pi,x+e),
\qquad
F^\varepsilon(x,\tau,\pi,M)
=\sup_{|e|\le\varepsilon}F(x+e,\tau,\pi,M).
\end{equation}
The proof of Proposition~\ref{thm:multidim.comparison} uses the sets
$\mathcal J(x,Z)$ only through their nonemptiness and compactness, the
above bounds on $(\beta,A)$, and
\eqref{eq.multidim.lipschitz.projected}, and it does not depend on the
length of the time interval. Hence, by
\eqref{eq.multidim.construction.lipschitz}, this proposition holds,
with the same proof and with constants independent of $\varepsilon$,
for the equation
\begin{equation}\label{eq.multidim.construction.shaken}
\partial_tw+\bar{\mathcal H}^\varepsilon(\nabla^2w,\nabla w,x)=0
\qquad\text{on }[0,T_\varepsilon)\times\RR^d\times\RR,
\end{equation}
with the terminal time $T_\varepsilon$ in place of $T$. In particular,
\eqref{eq.multidim.construction.shaken} has a unique continuous
viscosity solution $V^\varepsilon$, with
$V^\varepsilon(T_\varepsilon,\cdot)=\bUp$, in the growth class
associated with $g$, and the global barriers $\underline w$ and
$\overline w$ in the proof of
Proposition~\ref{thm:multidim.comparison}.\textup{(ii)} yield a constant
$C_1$, independent of $\varepsilon$, such that
\begin{equation}\label{eq.multidim.construction.bounds}
g(y)-C_1(1+|x|^2)\le V^\varepsilon(t,x,y)\le g(y)+C_g
\qquad\text{on }[0,T_\varepsilon]\times\RR^d\times\RR.
\end{equation}

\emph{Step 2. A uniform estimate near the terminal time.}
We claim that there exists a constant $C_2$, independent of
$\varepsilon$, such that
\begin{equation}\label{eq.multidim.construction.terminal}
V^\varepsilon(t,x,y)\ge\bUp(x,y)-C_2\sqrt{T_\varepsilon-t}
\qquad\text{whenever }0\le T_\varepsilon-t\le1.
\end{equation}
Let $\chi\ge0$ be a smooth function on $\RR^d$, supported in the unit
ball, with $\int\chi=1$, and set $c_\chi:=\int|\nabla\chi|$. For
$\vartheta\in(0,1]$, define
$\chi_\vartheta(e):=\vartheta^{-d}\chi(e/\vartheta)$ and
\[
u_\vartheta(x,y):=\int_{\RR^d}\bUp(x-e,y)\,\chi_\vartheta(e)\,de.
\]
By the first inequality in \eqref{eq.multidim.construction.U}, the
function $u_\vartheta$ is continuous, $|u_\vartheta-\bUp|\le
k_U\vartheta$, and $u_\vartheta(\cdot,y)$ is smooth, with
$|\nabla_xu_\vartheta|\le k_U$ and
$\|\nabla^2_xu_\vartheta\|\le k_Uc_\chi/\vartheta$. Set
\[
w_\vartheta(t,x,y):=u_\vartheta(x,y)-k_U\vartheta
-B_\vartheta(T_\varepsilon-t),
\qquad
B_\vartheta:=\|\mu\|_\infty k_U+\frac{d\Lambda k_Uc_\chi}{2\vartheta}.
\]
Let $\psi\in C^{1,2}$ touch $w_\vartheta$ from above at
$q_0=(t_0,x_0,y_0)$, with $t_0<T_\varepsilon$. Since
$w_\vartheta(\cdot,\cdot,y_0)$ is of class $C^{1,2}$, we have
$\partial_t\psi\ge B_\vartheta$, $\nabla_x\psi=\nabla_xu_\vartheta$ and
$\nabla^2_x\psi\ge\nabla^2_xu_\vartheta$ at $q_0$. Therefore, for any
$(\beta,A)\in\mathcal J^\varepsilon(x_0,0)$,
\begin{align*}
\partial_t\psi(q_0)
+L_{\beta,A,0}\bigl(\nabla^2\psi(q_0),\nabla\psi(q_0)\bigr)
&=\partial_t\psi(q_0)+\beta^\top\nabla_x\psi(q_0)
+\frac12\mathrm{Tr}\bigl[A\,\nabla^2_x\psi(q_0)\bigr]\\
&\ge B_\vartheta-\|\mu\|_\infty k_U
-\frac{d\Lambda k_Uc_\chi}{2\vartheta}=0.
\end{align*}
Thus, $w_\vartheta$ is a viscosity subsolution of
\eqref{eq.multidim.construction.shaken}. Moreover,
$w_\vartheta\le\bUp\le g+C_g$ and
$w_\vartheta(T_\varepsilon,\cdot)\le\bUp$. By
\eqref{eq.multidim.construction.bounds} and the comparison principle
for \eqref{eq.multidim.construction.shaken}, we obtain
$w_\vartheta\le V^\varepsilon$, i.e.,
\[
V^\varepsilon(t,x,y)\ge\bUp(x,y)-2k_U\vartheta
-B_\vartheta(T_\varepsilon-t).
\]
Choosing $\vartheta=\sqrt{T_\varepsilon-t}$, we obtain
\eqref{eq.multidim.construction.terminal} with
$C_2:=k_U(2+\|\mu\|_\infty+d\Lambda c_\chi/2)$.

\emph{Step 3. Regularization.}
Let $\rho\ge0$ be a smooth function on $\RR\times\RR^d\times\RR$, with
$\int\rho=1$, which is supported in
$[\tfrac13,\tfrac23]\times\{|e|\le\tfrac12\}\times[-1,1]$ and satisfies
$\rho(s,e,r)=\rho(s,e,-r)$. Set
$\rho_\varepsilon(s,e,r):=\varepsilon^{-(d+3)}
\rho(s/\varepsilon^2,e/\varepsilon,r/\varepsilon)$ and
\begin{equation}\label{eq.multidim.construction.mollified}
\widetilde W^\varepsilon(t,x,y):=
\int V^\varepsilon(t+s,x-e,y-r)\,\rho_\varepsilon(s,e,r)\,ds\,de\,dr.
\end{equation}
The right-hand side is well defined and smooth for
$t\in(-\varepsilon^2/3,T+\varepsilon^2/3)$. In particular,
$\widetilde W^\varepsilon\in C^\infty(\mathcal D)$. We claim that, for
all $(t,x,y)\in\mathcal D$, $Z\in\RR^d$ and
$(\beta,A)\in\mathcal J(x,Z)$,
\begin{equation}\label{eq.multidim.construction.frozen}
\partial_t\widetilde W^\varepsilon
+L_{\beta,A,Z}\bigl(\nabla^2\widetilde W^\varepsilon,
\nabla\widetilde W^\varepsilon\bigr)\le0
\qquad\text{at }(t,x,y).
\end{equation}
To prove this, we fix $x_0$, $Z$ and $(\beta,A)\in\mathcal J(x_0,Z)$,
write $S:=S_Z(A)$, and consider the linear operator with constant
coefficients
\[
\mathcal Lw:=\partial_tw+\beta^\top\nabla_xw
+\frac12\mathrm{Tr}\bigl[S^\top\nabla^2w\,S\bigr],
\]
so that $\mathcal Lw=\partial_tw+L_{\beta,A,Z}(\nabla^2w,\nabla w)$.
Let $\mathcal O:=(0,T_\varepsilon)\times\{x:\,|x-x_0|<\varepsilon\}
\times\RR$. By \eqref{eq.multidim.construction.inclusion},
$(\beta,A)\in\mathcal J^\varepsilon(x,Z)$ for every $x$ with
$|x-x_0|<\varepsilon$. Since $V^\varepsilon$ is a viscosity
supersolution of \eqref{eq.multidim.construction.shaken} and
$\bar{\mathcal H}^\varepsilon_*=\bar{\mathcal H}^\varepsilon$, we have
$\mathcal L\psi(q)\le0$ whenever $\psi\in C^{1,2}$ touches
$V^\varepsilon$ from below at $q\in\mathcal O$. In other words,
$V^\varepsilon$ is a continuous viscosity supersolution in $\mathcal O$
of the linear degenerate elliptic equation $-\mathcal Lw=0$ in the
variables $(t,x,y)$. Therefore, it is also a supersolution of this
equation in the sense of distributions,\footnote{See
\cite[Theorem~1]{Ishii95}, applied to $-V^\varepsilon$.} i.e.,
\begin{equation}\label{eq.multidim.construction.distribution}
\int_{\mathcal O}V^\varepsilon\,\mathcal L^*\varsigma\,dq\le0
\quad\text{for all nonnegative }\varsigma\in C^\infty_c(\mathcal O),
\qquad
\mathcal L^*\varsigma:=-\partial_t\varsigma
-\beta^\top\nabla_x\varsigma
+\frac12\mathrm{Tr}\bigl[S^\top\nabla^2\varsigma\,S\bigr].
\end{equation}
Fix $t\in[0,T]$ and $y\in\RR$. Changing the variables in
\eqref{eq.multidim.construction.mollified}, we obtain
\[
\widetilde W^\varepsilon(\tilde t,\tilde x,\tilde y)
=\int V^\varepsilon(t',x',y')\,
\rho_\varepsilon(t'-\tilde t,\tilde x-x',\tilde y-y')\,dt'\,dx'\,dy'.
\]
The function
$\varsigma(t',x',y'):=\rho_\varepsilon(t'-t,x_0-x',y-y')$ is smooth,
nonnegative and supported in
$[t+\varepsilon^2/3,t+2\varepsilon^2/3]\times
\{|x'-x_0|\le\varepsilon/2\}\times[y-\varepsilon,y+\varepsilon]
\subset\mathcal O$. We differentiate under the integral sign and
notice that the first-order derivatives of the kernel in
$(\tilde t,\tilde x)$ are the negatives of its derivatives in
$(t',x')$, whereas its second-order derivatives in
$(\tilde x,\tilde y)$ and in $(x',y')$ coincide. Then,
\eqref{eq.multidim.construction.distribution} yields
\[
\mathcal L\widetilde W^\varepsilon(t,x_0,y)
=\int_{\mathcal O}V^\varepsilon\,\mathcal L^*\varsigma\,dq\le0,
\]
which is \eqref{eq.multidim.construction.frozen} at $(t,x_0,y)$.

Finally, recall that
\[
L_{\beta,A,Z}(M,\pi)=\beta^\top\pi_x
+\frac12\mathrm{Tr}[AM_{xx}]+M_{xy}^\top AZ+\frac12M_{yy}Z^\top AZ.
\]
Applying \eqref{eq.multidim.construction.frozen} with $Z=s\nu$,
$|\nu|=1$, and with any $(\beta_s,A_s)\in\mathcal J(x,s\nu)$, dividing
by $s^2$, letting $s\to\infty$ and using $\nu^\top A_s\nu\ge\lambda$,
we obtain
\begin{equation}\label{eq.multidim.construction.concave}
\partial_{yy}\widetilde W^\varepsilon\le0
\qquad\text{on }\mathcal D.
\end{equation}

\emph{Step 4. Convergence.}
We claim that $\widetilde W^\varepsilon\to V$ locally uniformly on
$\mathcal D$, as $\varepsilon\downarrow0$. For $q\in\mathcal D$, define
\[
\overline V(q):=\limsup_{\varepsilon\downarrow0,\ q'\to q}
V^\varepsilon(q'),
\qquad
\underline V(q):=\liminf_{\varepsilon\downarrow0,\ q'\to q}
V^\varepsilon(q'),
\]
where $q'$ ranges over $[0,T_\varepsilon]\times\RR^d\times\RR$. By
\eqref{eq.multidim.construction.bounds}, these functions are finite,
$\overline V$ is upper semicontinuous, $\underline V$ is lower
semicontinuous, and $\underline V,\overline V\in\mathfrak G_g$. By
Step~4 of the proof of Proposition~\ref{thm:multidim.comparison},
applied to \eqref{eq.multidim.construction.shaken}, $V^\varepsilon$ is
a viscosity solution of
$F^\varepsilon(x,\partial_tw,\nabla w,\nabla^2w)=0$. Since $F$ is
continuous, \eqref{eq.multidim.construction.sup} shows that
$F^\varepsilon\to F$ locally uniformly. Hence, by the stability of
viscosity solutions,\footnote{See \cite[Section~6]{CIL}.}
$\overline V$ is a viscosity subsolution and $\underline V$ is a
viscosity supersolution of \eqref{eq.multidim.normalized.hjb}, i.e., of
\eqref{eq.ex.multidim.targetHJB}, on $\mathcal D_0$.

Next, we consider the terminal values. Fix $(x_0,y_0)$. The estimate
\eqref{eq.multidim.construction.terminal} and the continuity of $\bUp$
give $\underline V(T,x_0,y_0)\ge\bUp(x_0,y_0)$. For the upper bound, fix
$a>0$ and let $w^+$ be the function constructed in the proof of
Proposition~\ref{thm:multidim.comparison}.\textup{(ii)}, with $a$ in place
of the parameter $\varepsilon$ used therein and with
$s=T_\varepsilon-t$. It satisfies the supersolution inequality for
every triple $(Z,\beta,A)$ such that $|\beta|\le\|\mu\|_\infty$ and
$\lambda I_d\le A\le\Lambda I_d$, it dominates $\bUp$ at
$t=T_\varepsilon$, and it is bounded from below by $g-C'$. Hence,
$V^\varepsilon\le w^+$ by comparison, and, letting
$\varepsilon\downarrow0$, we obtain
$\overline V(T,x_0,y_0)\le\ell_\theta(y_0)+a\le\bUp(x_0,y_0)+2a$. As
$a>0$ is arbitrary, we conclude that
\[
\overline V(T,\cdot)\le\bUp\le\underline V(T,\cdot).
\]
Applying Proposition~\ref{thm:multidim.comparison}.\textup{(i)} to the pairs
$(\overline V,V)$ and $(V,\underline V)$, we obtain
$\overline V\le V\le\underline V$ and, hence,
$\overline V=\underline V=V$ on $\mathcal D$. Since $V$ is continuous,
a compactness argument shows that, for every compact
$K\subset\mathcal D$,
\[
\sup\bigl\{|V^\varepsilon(q')-V(q)|:\ q\in K,\
q'\in[0,T_\varepsilon]\times\RR^d\times\RR,\
|q'-q|\le2\varepsilon\bigr\}\longrightarrow0,
\qquad\varepsilon\downarrow0.
\]
As $\rho_\varepsilon$ is supported in
$\{|(s,e,r)|\le2\varepsilon\}$, this proves the claim.

\emph{Step 5. Conclusion.}
Let $\ell$, $c$ and $\Phi$ be as in the proof of
Proposition~\ref{thm:multidim.comparison}.\textup{(i)}, for the function $g$
of Assumption~\ref{ass:multidim.growth}:
\eqref{eq.multidim.comparison.envelope} holds, and
$\Phi(t,x,y)=\ell(y)-c\sqrt{1+y^2}+e^{k(T-t)}(1+|x|^4)$ satisfies
\eqref{eq.multidim.comparison.strict}. In particular,
\begin{equation}\label{eq.multidim.construction.Phi}
\Phi\ge g\quad\text{on }\mathcal D,
\qquad
\partial_{yy}\Phi=-c\,(1+y^2)^{-3/2}<0.
\end{equation}
Set $\varepsilon_n=\delta_n:=1/(n+1)$ and
\[
W_n:=(1-\delta_n)\,\widetilde W^{\varepsilon_n}+\delta_n\,\Phi
\ \in C^\infty(\mathcal D).
\]

\emph{Curvature.} By \eqref{eq.multidim.construction.concave} and
\eqref{eq.multidim.construction.Phi},
$\partial_{yy}W_n\le-\delta_nc\,(1+y^2)^{-3/2}<0$ on $\mathcal D$,
which is \eqref{eq.multidim.smooth.curvature}.

\emph{Equation.} Let $(t,x,y)\in\mathcal D$, $Z\in\RR^d$ and
$(\beta,A)\in\mathcal J(x,Z)$. By
\eqref{eq.multidim.construction.frozen},
\eqref{eq.multidim.comparison.strict} and the linearity of
$L_{\beta,A,Z}$,
\[
\partial_tW_n+L_{\beta,A,Z}(\nabla^2W_n,\nabla W_n)\le-\delta_n.
\]
Taking the supremum over $Z$ and $(\beta,A)\in\mathcal J(x,Z)$, we
obtain
$\partial_tW_n+\bar{\mathcal H}(\nabla^2W_n,\nabla W_n,x)\le-\delta_n<0$,
which is stronger than \eqref{eq.multidim.smooth.pde}.

\emph{Terminal condition.} Let $(s,e,r)$ be in the support of
$\rho_\varepsilon$. Then
$T_\varepsilon-(T+s)\in[\varepsilon^2/3,2\varepsilon^2/3]$, and
\eqref{eq.multidim.construction.terminal} and
\eqref{eq.multidim.construction.U} yield
\[
V^\varepsilon(T+s,x-e,y-r)\ge\bUp(x-e,y-r)-C_2\varepsilon
\ge\bUp(x,y-r)-\Bigl(C_2+\frac{k_U}2\Bigr)\varepsilon.
\]
Integrating against $\rho_\varepsilon$, which is even in $r$, and
using the second inequality in \eqref{eq.multidim.construction.U},
we obtain
\begin{align*}
\widetilde W^\varepsilon(T,x,y)
&\ge\int\frac{\bUp(x,y-r)+\bUp(x,y+r)}2\,
\rho_\varepsilon(s,e,r)\,ds\,de\,dr
-\Bigl(C_2+\frac{k_U}2\Bigr)\varepsilon\\
&\ge\bUp(x,y)-\theta_\varepsilon,
\qquad
\theta_\varepsilon:=\frac{\omega(\varepsilon)}2
+\Bigl(C_2+\frac{k_U}2\Bigr)\varepsilon.
\end{align*}
On the other hand, \eqref{eq.multidim.construction.Phi} and
the choice of $C_g$ give
$\Phi(T,\cdot)\ge g\ge\bUp-C_g$. Therefore,
\eqref{eq.multidim.smooth.terminal} holds with
\[
\eta_n:=\theta_{\varepsilon_n}+\delta_nC_g\downarrow0.
\]

\emph{Growth.} Since $\Phi\ge g$, we have
$g-W_n\le(1-\delta_n)(g-\widetilde W^{\varepsilon_n})$. By
\eqref{eq.multidim.construction.bounds}, the evenness of
$\rho_\varepsilon$ in $r$ and \eqref{eq.multidim.construction.g},
\begin{align*}
\widetilde W^\varepsilon(t,x,y)
&\ge\int\Bigl(\frac{g(y-r)+g(y+r)}2
-C_1\bigl(1+|x-e|^2\bigr)\Bigr)
\rho_\varepsilon(s,e,r)\,ds\,de\,dr\\
&\ge g(y)-\frac{\kappa_g}2-2C_1(1+|x|^2)
\end{align*}
on $\mathcal D$. Thus, \eqref{eq.multidim.smooth.growth} holds with
$C_W:=\kappa_g/2+2C_1$.

\emph{Convergence.} By Step 4 and since $\delta_n\to0$, we have
$W_n\to V$ locally uniformly on $\mathcal D$, which is
\eqref{eq.multidim.smooth.limit}.
\qed

\section{Appendix C}
\subsection{Proof of Proposition \ref{prop.lattice}}
\label{subse:appendixC.pf1}
First, we prove the following auxiliary lemma.
\begin{lemma}\label{lem.facts}
(i) For every $u\in\mathbf U$ and $i\in\mathbb Z$,
\begin{equation}\label{eq.onestep}
    \sum_{k}e^{\mp ax_{i+k}}p^{k}(u)=e^{\mp ax_i}\Big[\tfrac13+\tfrac23\cosh h\mp2\kappa u\sinh h\Big].
\end{equation}
In particular $\sum_ke^{-ax_{i+k}}p^{k}(u)$ is strictly decreasing in $u$, equal to $e^{-ax_i}c^{+}$ at
$u=-1$ and to $e^{-ax_i}c^{-}$ at $u=+1$, while $\sum_ke^{ax_{i+k}}p^{k}(u)$ is strictly increasing in $u$,
equal to $e^{ax_i}c^{-}$ at $u=-1$.
(ii) Under \eqref{eq.assume}, $c^{+}>c^{-}>1$.
\end{lemma}
\begin{proof}
(i) is a direct computation from the definition of $p^{k}$, using $2\kappa=\Delta x/3$.
(ii) $c^{+}-c^{-}=\frac{2\Delta x}{3}\sinh h>0$. Next,
$c^{-}>1\iff\frac23(\cosh h-1)>\frac{\Delta x}3\sinh h\iff4\sinh^{2}\frac h2>2\Delta x\sinh\frac h2\cosh\frac h2\iff\tanh\frac h2>\frac{\Delta x}2$.
Since $\operatorname{artanh}z=\sum_{n\ge0}z^{2n+1}/(2n+1)<\sum_{n\ge0}z^{2n+1}=z/(1-z^{2})$ for $0<z<1$, and
$\frac{\Delta x}{2}<1$,
\begin{equation*}
    \operatorname{artanh}\frac{\Delta x}2<\frac{\Delta x/2}{1-\Delta x^{2}/4}=\frac{\Delta x}2\cdot\frac{4}{4-3\Delta t}\le\frac{\Delta x}2\,a=\frac h2 ,
\end{equation*}
where the last inequality is \eqref{eq.assume}. Hence $\frac{\Delta x}2<\tanh\frac h2$. 
\qed
\end{proof}

\smallskip

It is easy to deduce from \eqref{eq.rec}, via the substitution $w_k:=y+\gamma_k-\hat H(\gamma)$, that
\begin{equation}\label{eq.recw}
    V^{p}(t,x_i,y)=\sup_{w\in\mathcal W(y)}\ \sup_{u\in\arg\max_{u'}\sum_kw_kp^{k}(u')}\ \sum_{k}V^{p}(t+1,x_{i+k},w_k)\,p^{k}(u),
\end{equation}
where
\begin{equation}\label{eq.W}
    \mathcal W(y):=\Big\{w\in\RR^{3}:\ \max_{u\in\mathbf U}\sum_{k}w_kp^{k}(u)=y\Big\},
\end{equation}
and, for any $w\in\mathcal W(y)$, 
\begin{align*}
&\arg\max_{u'}\sum_kw_kp^{k}(u')=
\left\{
\begin{array}{ll}
{\{\sgn(w_1-w_{-1})\}} & {\text{if } w_1\ne w_{-1},}\\
{\mathbf U} & {\text{if } w_1=w_{-1}}.
\end{array}
\right.
\end{align*}
In addition, for any maximizer $(w,u)$ in \eqref{eq.recw}, we have that $(Z,\Gamma,u)$, with
\begin{equation}\label{eq.inverse}
    Z=\frac{w_1-w_{-1}}{2\Delta x},\qquad \Gamma=\frac{y-w_0}{\Delta t}-|Z|,
\end{equation}
attain the suprema in \eqref{eq.rec}.

\medskip

Next, we proceed with the proof of Proposition \ref{prop.lattice}.

We use the backward induction in $t$. At $t=N$, \eqref{eq.V} is the terminal condition. Assume \eqref{eq.V} at
$t+1$ and fix $x_i$. For $j\in\mathbb Z$, set
\begin{equation*}
    A_j:=e^{ax_j}(c^{+})^{-(N-t-1)},\qquad B_j:=e^{ax_j}(c^{-})^{-(N-t-1)},\qquad
    \varphi_j(w):=\begin{cases}A_j,&w\ge0,\\ B_j,&w<0,\end{cases}
\end{equation*}
so that $V^{p}(t+1,x_j,w)=-w^{2}\varphi_j(w)-w$. Both $A_j$ and $B_j$ are increasing in $j$. By
Lemma \ref{lem.facts}.(i),
\begin{equation}\label{eq.sums}
    \sum_k\frac{p^{k}(u)}{A_{i+k}}=\frac{\frac13+\frac23\cosh h-2\kappa u\sinh h}{A_i},\qquad
    \sum_k\frac{p^{k}(u)}{B_{i+k}}=\frac{\frac13+\frac23\cosh h-2\kappa u\sinh h}{B_i}.
\end{equation}
By \eqref{eq.recw}, since $\sum_kw_kp^{k}(u)=y$ for all admissible $(w,u)$,
\begin{equation}\label{eq.cost}
    V^{p}(t,x_i,y)=-y-\inf_{(w,u)}C(w,u),\qquad C(w,u):=\sum_{k}w_k^{2}\,\varphi_{i+k}(w_k)\,p^{k}(u),
\end{equation}
the infimum being over all \emph{admissible} pairs: $w\in\RR^{3}$ and $u\in\mathbf U$, with
$\sum_kw_kp^{k}(u)=y$, $u=+1$ if $w_1>w_{-1}$, and $u=-1$ if $w_1<w_{-1}$.
Write $S:=\{k:\ w_k<0\}$ and $S^{c}:=\{k:\ w_k\ge0\}$; since $\varphi_{i+k}(w_k)=B_{i+k}$ on $S$ and
$=A_{i+k}$ on $S^{c}$,
\begin{equation}\label{eq.split}
    C(w,u)\ \ge\ \sum_{k\in S}w_k^{2}B_{i+k}p^{k}(u)\qquad\text{and}\qquad C(w,u)\ \ge\ \sum_{k\in S^{c}}w_k^{2}A_{i+k}p^{k}(u).
\end{equation}

\emph{Case $y=0$.} $C(w,u)\ge0$ for all admissible $(w,u)$, with equality iff $w=0$. Hence, $V^{p}(t,x_i,0)=0$, in agreement with \eqref{eq.V}.

\emph{Case $y>0$.} Let $(w,u)$ be admissible. Since $\sum_{k\in S}w_kp^{k}(u)\le0$, we have
$\sum_{k\in S^{c}}w_kp^{k}(u)\ge y>0$, so $S^{c}\ne\emptyset$ and, by Cauchy--Schwarz and \eqref{eq.sums},
\begin{multline*}
    C(w,u)\ \ge\ \sum_{k\in S^{c}}w_k^{2}A_{i+k}p^{k}(u)\ \ge\ \frac{\big(\sum_{k\in S^{c}}w_kp^{k}(u)\big)^{2}}{\sum_{k\in S^{c}}p^{k}(u)/A_{i+k}}
    \ \ge\ \frac{y^{2}}{\sum_{k}p^{k}(u)/A_{i+k}}\\
    =\frac{y^{2}A_i}{\frac13+\frac23\cosh h-2\kappa u\sinh h}\ \ge\ \frac{y^{2}A_i}{c^{+}} .
\end{multline*}
Equality throughout the above display holds if and only if $u=-1$, $S=\emptyset$,
and $w_k\propto1/A_{i+k}$. The latter implies that the only minimizer of $C(w,u)$ is given by $u=-1$ and $w_k=y\,e^{-ak\Delta x}/c^{+}$, as the multiplicative constant is fixed by $\sum_kw_kp^{k}(-1)=y$ and \eqref{eq.sums}, and this $w$ has $w_1<w_{-1}$, making $(w,-1)$ admissible. Hence $\inf_{w,u} C(w,u)=y^{2}A_i/c^{+}=y^{2}e^{ax_i}(c^{+})^{-(N-t)}$, which is
\eqref{eq.V}, and the optimizer is unique and equals \eqref{eq.opt} (the formulas for $(Z^{*},\Gamma^{*})$
follow from \eqref{eq.inverse} with $w_1-w_{-1}=-2y\sinh h/c^{+}$ and $w_0=y/c^{+}$).

\emph{Case $y<0$.} Let $(w,u)$ be admissible. Now $S\ne\emptyset$ and
$\sum_{k\in S}w_kp^{k}(u)=y-\sum_{k\in S^{c}}w_kp^{k}(u)\le y<0$, so that
\begin{equation}\label{eq.Sbound}
    \Big(\sum_{k\in S}w_kp^{k}(u)\Big)^{2}\ \ge\ y^{2}.
\end{equation}
Let us show that $C(w,u)\ge y^{2}B_i/c^{-}$, with equality holding if and only if $(w,u)$ is given by $(Z^*,\Gamma^*,u^*)$ satisfying \eqref{eq.opt} ($w$ is associated with $(Z^*,\Gamma^*)$ via \eqref{eq.inverse} and its inverse).

(i) Assume that $u=+1$ (which implies $w_1\geq w_{-1}$ due to admissibility of $(w,u)$). By \eqref{eq.split}, Cauchy--Schwarz on $S$, \eqref{eq.Sbound} and \eqref{eq.sums},
\begin{equation*}
    C(w,1)\ \ge\ \sum_{k\in S}w_k^{2}B_{i+k}p^{k}(+1)\ \ge\ \frac{y^{2}}{\sum_{k\in S}p^{k}(+1)/B_{i+k}}\ \ge\ \frac{y^{2}}{\sum_{k}p^{k}(+1)/B_{i+k}}=\frac{y^{2}B_i}{c^{-}} .
\end{equation*}
Equality holds throughout the above display if and only if $S=\{-1,0,1\}$ and $w_k\propto1/B_{i+k}$. As before, we deduce from the latter that $w_k=y\,e^{-ak\Delta x}/c^{-}$, which satisfies $w_1>w_{-1}$, making the pair $(w,1)$ admissible (recall that $y<0$) and yielding $C(w,1)=y^{2}B_i/c^{-}$.

(ii) Assume that $w_1\le w_{-1}$ (which implies $u=-1$, or $w_1=w_{-1}$ and $u\in\mathbf U$). We first notice that, if $w_{-1}\ge0$, then $S\subset\{0,1\}$ and, by \eqref{eq.split}, Cauchy--Schwarz on $S$ and \eqref{eq.Sbound},
\begin{equation*}
    C(w,u)\ \ge\ \frac{y^{2}}{\sum_{k\in S}p^{k}(u)/B_{i+k}}\ \ge\ \frac{y^{2}}{(p^{0}(u)+p^{1}(u))/B_i}=\frac{y^{2}B_i}{\frac23+\kappa u}\ >\ y^{2}B_i \ (>y^{2}B_i/c^{-}\text{ by
Lemma \ref{lem.facts}.(ii)}),
\end{equation*}
where we also used $B_{i+1}>B_i$ and $\kappa<\frac13$.

If $w_{-1}<0$, then $w_1\le w_{-1}<0$ and $S\supset\{-1,1\}$. Then, we set $y':=\sum_{k\in S}w_kp^{k}(u)\le y$ and
consider the strictly convex function $F(w'):=\sum_{k\in S}(w_k')^{2}B_{i+k}p^{k}(u)$ on the affine set
$\{\sum_{k\in S}w_k' p^{k}(u)=y'\}$. Its unique minimizer satisfies $w_k'\propto1/B_{i+k}$, with a negative multiplicative constant
(as $y'<0$). The latter yields $w_{-1}'<w_1'$ because $B_{i-1}<B_{i+1}$. Hence, on the convex subset
\begin{align*}
&L_=:=\{w_1'\le w_{-1}'\}\cap\{\sum_{k\in S}w_k' p^{k}(u)=y'\} 
\end{align*}
the minimum of $F$ is attained at a point $w^*$ satisfying $\{w_1^*=w_{-1}^*\}$. Writing $w_1^*=w_{-1}^*=:v<0$ and using 
\begin{align*}
&w_0^*\bone_{0\in S}\,p^0(u) + v\bone_{-1\in S}\,p^{-1}(u) + v\bone_{1\in S}\,p^1(u) = y',\\
&B_{i-1}p^{-1}(u)+B_{i+1}p^{1}(u)=B_id_u\ge B_i(c^{-}-\frac13),\\
&d_u:=\tfrac23\cosh h+2\kappa u\sinh h\ \ge\ d_{-1}=c^{-}-\tfrac13\ >\ \tfrac23,
\end{align*}
which follows from \eqref{eq.onestep}, we deduce the following:
\begin{itemize}
\item if $S=\{-1,1\}$: $\frac23v=y'\le y$, implying $v\le\frac32y$ and
\begin{align*}
C(w,u)\ge F(w^*)\ge v^{2}B_i(c^{-}-\frac13)\ge\frac94y^{2}B_i(c^{-}-\frac13)>\frac94\cdot\frac23\,y^{2}B_i>y^{2}B_i,
\end{align*}
where we used \eqref{eq.split} and $c^{-}>1$;
\item If $S=\{-1,0,1\}$, then $y'=y$ and, for $w'\in L_{=}$, we have $\frac23v+\frac13w_0'=y$. The latter implies $w_0'=3y-2v$, so
that
\begin{equation*}
    \min_{w'\in L_{=}}F(w')=B_i\,\min_{v\in\RR}\Big[d_u\,v^{2}+\tfrac13(3y-2v)^{2}\Big].
\end{equation*}
The latter objective is a strictly convex quadratic in $v$ with derivative $2d_uv-\frac43(3y-2v)$, which vanishes
at $v^{*}=6y/(3d_u+4)$. Then, $3y-2v^{*}=9yd_u/(3d_u+4)$ and
\begin{equation*}
    d_u(v^{*})^{2}+\tfrac13(3y-2v^{*})^{2}=\frac{36y^{2}d_u+27y^{2}d_u^{2}}{(3d_u+4)^{2}}=\frac{9y^{2}d_u}{3d_u+4}.
\end{equation*}
The map $d\mapsto9d/(3d+4)$ is increasing, so, by the monotonicity of $u\mapsto d_u$, with $d_{-1}=c^{-}-\frac13$, we obtain:
\begin{equation*}
    C(w,u)\ \ge\ \min_{w'\in L_{=}}F(w')\ \ge\ B_i\,\frac{9y^{2}(c^{-}-\frac13)}{3c^{-}+3}=y^{2}B_i\,\frac{3c^{-}-1}{c^{-}+1}\ >\ y^{2}B_i ,
\end{equation*}
with the last inequality being due to $c^{-}>1$.
\end{itemize}
In both sub-cases $C(w,u)>y^{2}B_i>y^{2}B_i/c^{-}$, which completes case (ii).

\smallskip

Collecting (i) and (ii): $\inf_{w,u} C(w,u)=y^{2}B_i/c^{-}=y^{2}e^{ax_i}(c^{-})^{-(N-t)}$, which is \eqref{eq.V}, and the
infimum is attained only in case (i) at $w_k=y\,e^{-ak\Delta x}/c^{-}$, $u=+1$. The formulas for
$(Z^{*},\Gamma^{*})$ in \eqref{eq.opt} follow from \eqref{eq.inverse} with $w_1-w_{-1}=-2y\sinh h/c^{-}$
and $w_0=y/c^{-}$, and $Z^{*}>0$, so that $u^{*}=\sgn Z^{*}=+1=-\sgn y$.

Finally, \eqref{eq.Ypath}: in both cases, the feedback function $\bar\gamma^*(x_i,\cdot)$, defined in \eqref{eq.1dEx.prop1.opt.gamma}, attains the supremum in \eqref{eq.rec}, which, together with Proposition \ref{thm:DPP}.(ii) and the boundedness of $(\gamma^*_t)$, implies that $(\gamma^*_t)$ is an optimal control for the associated problem. It remains to notice that $Y^{y,\gamma^*}_{t+1}=Y^{y,\gamma^*}_te^{-a(X_{t+1}-X_t)}/c$, so that $Y^{y,\gamma^*}_{t}=ye^{-a\,X_t}c^{-t}$.
\qed

\subsection{Proof of Lemma \ref{prop.cont}}
\label{subse:appendixC.pf2}
For any admissible $Z$ and any $U\in\mathcal{U}$, with $U_t\in \mathcal{A}(Z_t)$ $\PP^{U}\otimes dt$-a.e., we have $dY^Z=\sqrt2Z\,dB^U$, where $B^U$ is a Brownian motion under $\PP^U$. Denoting $E_t:=e^{aX_t}$, we apply It\^o's formula to obtain
\begin{align*}
d(E_t(Y^Z_t)^{2})=E_t\big[a^{2}(Y^Z_t)^{2}+aU_t(Y^{Z}_t)^2+4aY^Z_tZ_t+2Z_t^2\big]dt+dM^U_t,
\end{align*} 
where $M^U$ is a martingale under $\PP^U$.

Minimizing $\big[a^{2}Y^{2}+auY^{2}+4aYZ+2Z^{2}\big]$ over $(Z,u)$, with $u\in\mathcal A(Z)$, we obtain: 
\begin{itemize}
\item for $Z=0$, the infimum equals $(a^{2}-a)Y^{2}$, attained at $u=-1$; 
\item for $Z\ne0$ and $u=s:=\sgn Z$, the infimum equals $(-a^{2}+as)Y^{2}$, attained at $Z=-aY$, if $sY<0$, and the infimum equals $(a^{2}+as)Y^{2}$, not attained but approached as $Z\to0$, if $sY>0$. 
\end{itemize}
Since $a>1$, the overall minimum is $-(a^{2}+a)Y^{2}$ for $Y>0$, and $-(a^{2}-a)Y^{2}$ for $Y<0$, which is equal to $-\eta(Y)Y^{2}$ and attained exactly at $Z=-aY$, $u=\sgn(Z)=-\sgn Y$.

Next, for any admissible $(Z,U)$, we apply It\^o's formula to $V(t,X_t,Y^Z_t)$, where 
\begin{align*}
V(t,x,y)=-e^{-\eta(y)(T-t)}e^{ax}y^{2}-y. 
\end{align*}
Although the above function has a discontinuous second-order derivative in $y$, it can be approximated by a sequence of sufficiently smooth functions $\{V^n\}$, so that $\{|\partial_t V^n|,|\nabla V^n|,|\nabla^2 V^n|\}$ are locally bounded, uniformly over $n$, and $V^n(t,x,y)=V(t,x,y)$ for all $(t,x)$ and all $y$ with $|y|\geq1/n$. 
Applying It\^o's formula to $V^n(t,X_t,Y^Z_t)$, we pass to the limit in each term as $n\rightarrow\infty$. The only potentially problematic term is estimated as follows:
\begin{align*}
&\left|\int_0^t (\partial^2_{yy}V^n(s,X_s,Y^Z_s)-\partial^2_{yy}V(s,X_s,Y^Z_s))\,Z^2_s\,ds\right|\\
&\leq C\int_0^t \bone_{|Y^Z_s|\leq 1/n}\,Z^2_s\,ds
\rightarrow \frac{C}{2}\int_0^t\mathbf 1_{\{Y^Z_s=0\}}d\langle Y^Z\rangle_s = 0,
\end{align*}
$\PP^U$-a.s., as $n\rightarrow\infty$.

Once the application of It\^o's formula to $V(t,X_t,Y^Z_t)$ is justified, we obtain by a direct computation that
\begin{align*}
&dV(t,X_t,Y^Z_t) = -e^{-\eta(Y^Z_t)(T-t)}E_t\big[\eta(Y^Z_t)(Y^{Z}_t)^2+a^{2}(Y^Z_t)^{2}+aU_t(Y^{Z}_t)^2+4aY^Z_tZ_t+2Z_t^2\big]\,dt
+ d\tilde{M}^U_t,
\end{align*}
where $\tilde{M}^U$ is a martingale under $\PP^U$.

From the first part of the proof, we see that $(V(t,X_t,Y^Z_t))$ is a $\PP^U$-supermartingale for any admissible $(Z,U)$, and it is a $\PP^{U^*}$-martingale for $(Z^*,U^*)$. Then, the standard martingale optimality principle yields the optimality of $(Z^*,U^*)$.
\qed

\subsection{Proof of Proposition \ref{prop.lattice5}}
\label{subse:appendixC.pf3}
First, we prove the following auxiliary lemma.

\begin{lemma}\label{lem.facts5}
(i) For every $i\in\mathbb Z$ and $u\in\mathbf U$, $\sum_ke^{-ax_{i+k}}p^{k}(u)=e^{-ax_i}\psi(u)$, where
\begin{equation}\label{eq.psi}
    \psi(-1)=\tilde c,\qquad \psi(u)=\tfrac13+\tfrac23\cosh h-2\kappa u\sinh h\quad(u\in\{0,1\}).
\end{equation}
(ii) $\psi(u)<c^{+}<\tilde c$ for every $u\in\{0,1\}$; in particular $\max_{u\in\mathbf U}\psi(u)=\tilde c$ is
attained only at $u=-1$.
(iii) $\tilde c=1+(a^{2}+a)\Delta t+O(\Delta t^{2})$ as $\Delta t\to0$.
\end{lemma}
\begin{proof}
(i) is a direct computation. (ii) By \eqref{eq.c}, $\psi(1)<\psi(0)<c^{+}$, and, using $\cosh2h=2\cosh^{2}h-1$, $\sinh2h=2\sinh h\cosh h$,
\begin{equation*}
    \tilde c-c^{+}=\tfrac13(\cosh h-1)^{2}+2\kappa\sinh h\,(\cosh h-1)>0 .
\end{equation*}
(iii) $\tfrac16\cosh2h=\tfrac16+\tfrac{h^{2}}3+O(h^{4})$ and $\kappa\sinh2h=2\kappa h+O(h^{4})$, with
$h^{2}/3=a^{2}\Delta t$ and $2\kappa h=\frac{\Delta x}{3}a\Delta x=a\Delta t$. 
\qed
\end{proof}

\smallskip

It is easy to deduce from \eqref{eq.rec5}, via the substitution $w_k:=y+\gamma_k-\hat H(\gamma)$, that
\begin{equation}\label{eq.recw5}
    V^{p}(t,x_i,y)=\sup_{w\in\mathcal W(y)}\ \sup_{u\in\arg\max_{u'}\sum_kw_kp^{k}(u')}\ \sum_{k=-2}^{2}V^{p}(t+1,x_{i+k},w_k)\,p^{k}(u),
\end{equation}
where 
\begin{equation}\label{eq.W5}
    \mathcal W(y):=\Big\{w\in\RR^{5}:\ \max_{u\in\mathbf U}\sum_{k}w_kp^{k}(u)=y\Big\},
\end{equation}
and
\begin{equation}\label{eq.agent5}
    \sum_kw_kp^{k}(u)=\begin{cases}
    \tfrac13(w_{-1}+w_0+w_1)+\kappa u(w_1-w_{-1})=w_0+\Delta t\,(Z^1u+\Gamma^1),& u\in\{0,1\},\\[3pt]
    \tfrac56w_0+\tfrac1{12}(w_{-2}+w_2)+\tfrac\kappa2(w_{-2}-w_2)=w_0+\Delta t\,(\Gamma^2-Z^2),& u=-1.
    \end{cases}
\end{equation}

In addition, for any maximizer $(w,u)$ in \eqref{eq.recw5}, we have that $(Z,\Gamma,u)$, with
\begin{equation}\label{eq.inverse5}
    Z^1=\frac{w_1-w_{-1}}{2\Delta x},\quad Z^2=\frac{w_2-w_{-2}}{4\Delta x},\quad
    \Gamma^1=\frac{w_{-1}+w_1-2w_0}{3\Delta t},\quad \Gamma^2=\frac{w_{-2}+w_2-2w_0}{12\Delta t},
\end{equation}
attain the suprema in \eqref{eq.rec5}.

\medskip

Next, we proceed with the proof of Proposition \ref{prop.lattice5}.
We use the backward induction in $t$. At $t=N$, \eqref{eq.V5} is the terminal condition. Assume \eqref{eq.V5} at
$t+1$, fix $x_i$, and set $A_j:=e^{ax_j}\tilde c^{\,-(N-t-1)}$ for $j\in\mathbb Z$, so that
$V^{p}(t+1,x_j,w)=-w^{2}A_j-w$ for \emph{all} $w\in\RR$. 

We say that a pair $(w,u)$ is admissible if $w\in\mathcal W(y)$ and $u\in\arg\max_{u'}\sum_kw_kp^{k}(u')$. Then, for any admissible $(w,u)$, we have $\sum_kw_kp^{k}(u)=y$, and \eqref{eq.recw5} yields
\begin{equation}\label{eq.cost5}
    V^{p}(t,x_i,y)=-y-\inf_{(w,u)}C(w,u),\qquad C(w,u):=\sum_{k=-2}^{2}w_k^{2}A_{i+k}\,p^{k}(u),
\end{equation}
the infimum being over all admissible pairs. For any admissible $(w,u)$, by Cauchy--Schwarz over the support
of $p(u)$ (recall that $p^{k}(u)>0$ on the support) and Lemma \ref{lem.facts5},
\begin{equation}\label{eq.CS5}
    C(w,u)\ \ge\ \frac{\big(\sum_kw_kp^{k}(u)\big)^{2}}{\sum_kp^{k}(u)/A_{i+k}}
    =\frac{y^{2}A_i}{\sum_ke^{-ak\Delta x}p^{k}(u)}=\frac{y^{2}A_i}{\psi(u)}\ \ge\ \frac{y^{2}A_i}{\tilde c}.
\end{equation}
Equality holds throughout the above display if and only if $u=-1$ (by Lemma \ref{lem.facts5}.(ii)) and
$w_k\propto1/A_{i+k}$ on the support $\{-2,0,2\}$ of $p(-1)$. Since the multiplicative constant is fixed by
$\sum_kw_kp^{k}(-1)=y$, we deduce from Lemma \ref{lem.facts5}.(i) that
\begin{equation}\label{eq.w5}
    w_k=\frac{y\,e^{-ak\Delta x}}{\tilde c},\qquad k\in\{-2,0,2\}.
\end{equation}
It remains to determine for which $w_{\pm1}$ the resulting $(w,-1)$ is admissible.
By \eqref{eq.agent5}, $-1\in\arg\max_{u'}\sum_kw_kp^{k}(u')$ if and only if
\begin{equation}\label{eq.IC5}
    y=\sum_kw_kp^{k}(-1)\ \ge\ \max_{u'\in\{0,1\}}\sum_kw_kp^{k}(u')=\tfrac13(w_{-1}+w_0+w_1)+\kappa\max\{w_1-w_{-1},0\} ,
\end{equation}
and \eqref{eq.IC5} can always be satisfied (e.g.\ by taking $w_{\pm1}$ sufficiently negative). Hence
\[
\inf_{(w,u)}C(w,u)=y^{2}A_i/\tilde c=y^{2}e^{ax_i}\tilde c^{\,-(N-t)}, 
\]
which proves \eqref{eq.V5}. 

As shown above, the minimizers of $C$ are exactly the pairs $(w,-1)$ with $w$ determined by \eqref{eq.w5} and \eqref{eq.IC5}.
Computing $(Z^2,\Gamma^2)$ from $w_{-2},w_0,w_2$ via \eqref{eq.inverse5}, we verify \eqref{eq.opt5}. Using \eqref{eq.inverse5}, we also deduce that \eqref{eq.IC5} is equivalent to $\max\{Z^1,0\}+\Gamma^1\le\Gamma^2-Z^2$, which verifies \eqref{eq.opt5.choice}.

Finally, \eqref{eq.Ypath5}: the feedback function $\bar\gamma^*(x_i,\cdot)$, defined in
\eqref{eq.1dEx.prop2.opt.gamma}, attains the supremum in \eqref{eq.rec5}, which, together with Proposition \ref{thm:DPP}.(ii) and the boundedness of $(\gamma^*_t)$, implies that $(\gamma^*_t)$ is an optimal control for the associated problem, with the agent's control $u^{*}\equiv-1$. Note that the probability measure chosen by the agent makes the moves of $X$ by $\pm\Delta x$ have probability zero. And a move $X_{t+1}-X_t=k\Delta x$ with $k\in\{-2,0,2\}$, by \eqref{eq.w5}, gives: $Y^{y,\gamma^*}_{t+1}=Y^{y,\gamma^*}_t\,e^{-a(X_{t+1}-X_t)}/\tilde c$, so that $Y^{y,\gamma^*}_{t}=y\,e^{-aX_t}\tilde c^{\,-t}$.
\qed

\bibliographystyle{ieeetr} 
\bibliography{OC_DPP_references}

\end{document}